\PassOptionsToPackage{unicode}{hyperref}
\PassOptionsToPackage{hyphens}{url}
\PassOptionsToPackage{dvipsnames,svgnames,x11names}{xcolor}
\documentclass[
  12pt]{article}

\usepackage{amsmath,amssymb}
\usepackage{iftex}
\ifPDFTeX
  \usepackage[T1]{fontenc}
  \usepackage[utf8]{inputenc}
  \usepackage{textcomp} % provide euro and other symbols
\else % if luatex or xetex
  \usepackage{unicode-math}
  \defaultfontfeatures{Scale=MatchLowercase}
  \defaultfontfeatures[\rmfamily]{Ligatures=TeX,Scale=1}
\fi
\usepackage{lmodern}
\ifPDFTeX\else  
\fi
\IfFileExists{upquote.sty}{\usepackage{upquote}}{}
\IfFileExists{microtype.sty}{% use microtype if available
  \usepackage[]{microtype}
  \UseMicrotypeSet[protrusion]{basicmath} % disable protrusion for tt fonts
}{}
\makeatletter
\@ifundefined{KOMAClassName}{% if non-KOMA class
  \IfFileExists{parskip.sty}{%
    \usepackage{parskip}
  }{% else
    \setlength{\parindent}{0pt}
    \setlength{\parskip}{6pt plus 2pt minus 1pt}}
}{% if KOMA class
  \KOMAoptions{parskip=half}}
\makeatother
\usepackage{xcolor}
\makeatletter
\ifx\paragraph\undefined\else
  \let\oldparagraph\paragraph
  \renewcommand{\paragraph}{
    \@ifstar
      \xxxParagraphStar
      \xxxParagraphNoStar
  }
  \newcommand{\xxxParagraphStar}[1]{\oldparagraph*{#1}\mbox{}}
  \newcommand{\xxxParagraphNoStar}[1]{\oldparagraph{#1}\mbox{}}
\fi
\ifx\subparagraph\undefined\else
  \let\oldsubparagraph\subparagraph
  \renewcommand{\subparagraph}{
    \@ifstar
      \xxxSubParagraphStar
      \xxxSubParagraphNoStar
  }
  \newcommand{\xxxSubParagraphStar}[1]{\oldsubparagraph*{#1}\mbox{}}
  \newcommand{\xxxSubParagraphNoStar}[1]{\oldsubparagraph{#1}\mbox{}}
\fi
\makeatother

\usepackage{longtable,booktabs,array}
\usepackage{calc} % for calculating minipage widths
\usepackage{etoolbox}
\makeatletter
\patchcmd\longtable{\par}{\if@noskipsec\mbox{}\fi\par}{}{}
\makeatother
\IfFileExists{footnotehyper.sty}{\usepackage{footnotehyper}}{\usepackage{footnote}}
\makesavenoteenv{longtable}
\usepackage{graphicx}
\makeatletter
\def\maxwidth{\ifdim\Gin@nat@width>\linewidth\linewidth\else\Gin@nat@width\fi}
\def\maxheight{\ifdim\Gin@nat@height>\textheight\textheight\else\Gin@nat@height\fi}
\makeatother
\setkeys{Gin}{width=\maxwidth,height=\maxheight,keepaspectratio}
\makeatletter
\def\fps@figure{htbp}
\makeatother

\makeatletter
\@ifpackageloaded{caption}{}{\usepackage{caption}}
\AtBeginDocument{%
\ifdefined\contentsname
  \renewcommand*\contentsname{Table of contents}
\else
  \newcommand\contentsname{Table of contents}
\fi
\ifdefined\listfigurename
  \renewcommand*\listfigurename{List of Figures}
\else
  \newcommand\listfigurename{List of Figures}
\fi
\ifdefined\listtablename
  \renewcommand*\listtablename{List of Tables}
\else
  \newcommand\listtablename{List of Tables}
\fi
\ifdefined\figurename
  \renewcommand*\figurename{Figure}
\else
  \newcommand\figurename{Figure}
\fi
\ifdefined\tablename
  \renewcommand*\tablename{Table}
\else
  \newcommand\tablename{Table}
\fi
}
\@ifpackageloaded{float}{}{\usepackage{float}}
\floatstyle{ruled}
\@ifundefined{c@chapter}{\newfloat{codelisting}{h}{lop}}{\newfloat{codelisting}{h}{lop}[chapter]}
\floatname{codelisting}{Listing}

\makeatother
\makeatletter
\@ifpackageloaded{caption}{}{\usepackage{caption}}
\@ifpackageloaded{subcaption}{}{\usepackage{subcaption}}
\makeatother

\ifLuaTeX
  \usepackage{selnolig}  % disable illegal ligatures
\fi
\usepackage[]{natbib}
\usepackage{bookmark}

\IfFileExists{xurl.sty}{\usepackage{xurl}}{} % add URL line breaks if available
\hypersetup{
  pdftitle={Title},
  pdfauthor={Author 1; Author 2},
  pdfkeywords={3 to 6 keywords, that do not appear in the title},
  colorlinks=true,
  linkcolor={blue},
  filecolor={Maroon},
  citecolor={Blue},
  urlcolor={Blue},
  pdfcreator={LaTeX via pandoc}}

\usepackage{amsmath,amssymb,amsthm}
\usepackage{mathtools}
\usepackage{bm}

\usepackage{graphicx}
\usepackage{booktabs,array}
\usepackage{bbm}

\newtheorem{theorem}{Theorem}

\newtheorem{assumption}{Assumption}
\theoremstyle{remark}
\newtheorem{remark}{Remark}

\newcommand{\bfX}{\bm{X}}
\newcommand{\bfV}{\bm{V}}
\newcommand{\bfZ}{\bm{Z}}
\newcommand{\bfW}{\bm{W}}
\newcommand{\bfe}{\bm{e}}
\newcommand{\bfm}{\bm{m}}
\newcommand{\bfx}{\bm{x}}
\newcommand{\bfz}{\bm{z}}
\newcommand{\calN}{\mathcal{N}}
\newcommand{\calO}{\mathcal{O}}
\newcommand{\calP}{\mathcal{P}}
\newcommand{\calZ}{\mathcal{Z}}
\newcommand{\bbR}{\mathbb{R}}
\newcommand{\bbP}{\mathbb{P}}
\newcommand{\bbE}{\mathbb{E}}
\newcommand{\obs}{\mathrm{obs}}

\newcommand{\rmd}{\mathrm{d}}
\newcommand{\bbone}{\mathbbm{1}}

\newcommand{\anon}{1}

\if0\anon
  \newcommand{\tsos}{X}
\else
  \newcommand{\tsos}{TSOS}
\fi

\begin{document}

\def\spacingset#1{\renewcommand{\baselinestretch}%
{#1}\small\normalsize} \spacingset{1}

%%%%%%%%%%%%%%%%%%%%%%%%%%%%%%%%%%%%%%%%%%%%%%%%%%%%%%%%%%%%%%%%%%%%%%%%%%%%%%

\if1\anon
{
  \title{\bf Addressing Selection Bias in Stepped Wedge Designs: Application to a Pragmatic Trial for Managing Posttraumatic Stress Disorder}
  \author{Hao Wang$^{1,2}$, Laura Forastiere$^{1,2}$, Bhramar Mukherjee$^{1,3,4}$,\\ Douglas F. Zatzick$^{5}$, Patrick Heagerty$^{6}$, and Fan Li$^{1,2,\ast}$\vspace{0.2cm}\\
    \normalsize $^1$Department of Biostatistics, Yale School of Public Health, CT, USA\\
    \normalsize $^2$Center for Methods in Implementation and Prevention Science,\\ \normalsize Yale School of Public Health, CT, USA\\
    \normalsize $^3$Department of Chronic Disease Epidemiology,\\ 
    \normalsize Yale School of Public Health, New Haven, CT, USA\\
    \normalsize $^4$Department of Statistics and Data Science, Yale University, New Haven, CT, USA\\
    \normalsize $^5$Department of Psychiatry and Behavioral Sciences, University of Washington, WA, USA\\
    \normalsize $^6$Department of Biostatistics University of Washington, Seattle, WA, USA\\
    \normalsize ${}^\ast$fan.f.li@yale.edu}
  \date{\vspace{-0.4cm}\today}
  \maketitle
  \vspace{-1cm}
} \fi

\if0\anon
{
  \bigskip
  \bigskip
  \bigskip
  \begin{center}
    {\LARGE\bf Addressing Selection Bias in Stepped Wedge Designs: Application to a Pragmatic Trial for Managing Posttraumatic Stress Disorder}
\end{center}
  \medskip
} \fi

\bigskip
\begin{abstract}
    In stepped wedge cluster randomized trials, individuals are often enrolled after their cluster's treatment condition is known, and data are available only for the recruited sample. In the \tsos{} pragmatic trial, implementation of the intervention could influence which patients were recruited, introducing selection bias even under cluster randomization. To address this issue, we view selective recruitment as an intercurrent event and use principal stratification to define short-term and long-term recruited average treatment effects among the always-recruited. We identify these estimands under the monotonicity and ignorable recruitment assumptions and estimate them using mixed-model analysis of covariance. We establish valid inference even when the random-effects structure and the residual distribution are misspecified. We also apply small-sample corrections and use multiple imputation for missing data. In \tsos{}, an analysis that ignores selection bias suggests that the collaborative care intervention may have worsened symptoms of posttraumatic stress disorder. After accounting for selection bias, our analysis provides no evidence of harm among the always-recruited and instead suggests a potential benefit with longer exposure. We further perform formal sensitivity analyses to investigate the robustness of our causal conclusions under violations of the two identification assumptions specific to recruitment.
\end{abstract}

\noindent%

\spacingset{1.8} % DON'T change the spacing!
\allowdisplaybreaks[4]
\predisplaypenalty=0
\makeatletter
\patchcmd{\@afterheading}{\clubpenalty\@M}{\clubpenalty\@clubpenalty}{}{}
\makeatother
\section{Introduction}\label{sec:intro}

\subsection{\tsos{} Pragmatic Trial and Motivating Question}\label{sec:intro_one}

% introduce the \tsos{} trial
Physical injury poses a substantial public health burden in the United States, and its consequences often extend beyond the immediate need for medical and surgical care. Survivors frequently experience posttraumatic stress disorder (PTSD) symptoms and related mental health conditions that can impair daily functioning and long-term recovery. Although early interventions %offer opportunities to
may reduce this burden, evidence on their effectiveness across diverse trauma care settings was limited when the \tsos{} trial began (\citealp{TSOS_design}). This pragmatic stepped wedge cluster randomized trial (SW-CRT) evaluated whether a collaborative care intervention reduced PTSD symptoms among injury survivors hospitalized at 25 level I trauma centers in the United States. The intervention combined proactive case management with evidence-based medication and psychotherapy to support patients during the transition from inpatient to outpatient and community care. Each center initially recruited patients under enhanced usual care, switched to collaborative care at one of four randomly assigned times, and continued to recruit new patients under collaborative care for the remainder of the trial. Of the 635 patients enrolled, 370 were recruited during control periods and 265 during intervention periods. All patients had elevated posttraumatic distress, defined as a baseline score of at least 35 on the PTSD Checklist-Civilian Version (PCL-C). The primary outcome was PTSD symptom severity measured by the PCL-C at 3, 6, and 12 months after the index injury admission. Higher scores indicate more severe symptoms.

\begin{figure}[t]
    \centering
    \includegraphics[width=\linewidth]{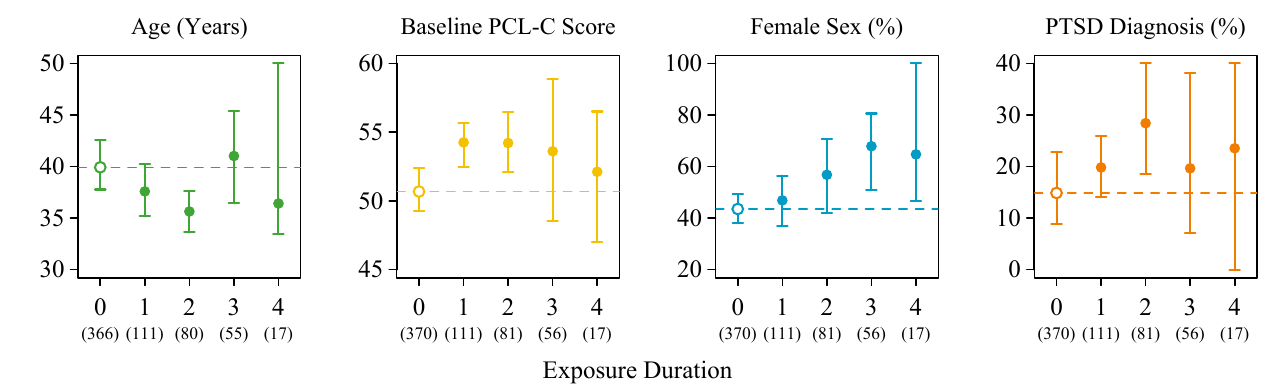}
    \caption{Baseline covariates of \tsos{} patients by exposure duration ($d=0$ for control, $d>0$ for the $d$th intervention period). Error bars show 95\% cluster bootstrap percentile intervals ($5{,}000$ resamples of trauma centers within each randomized sequence). For each covariate and exposure duration, $(\cdot)$ denotes the number of patients with non-missing values.} \label{fig:selection_bias}
\end{figure}

% introduce selection bias in the \tsos{} trial
In the \tsos{} trial, a pragmatic study embedded in routine trauma care, the intervention was randomized at the trauma center level before patient recruitment began. Although recruiters were aware of their center's treatment condition in each period, they were instructed not to disclose this information to patients until after completion of the baseline survey. Nevertheless, implementation of the intervention may have influenced which patients were recruited. For example, the qualitative implementation assessment in \tsos{} suggested that training and ongoing coaching helped staff identify and recruit patients with elevated PTSD symptoms, particularly at sites with fair or poor implementation \citep{TSOS_design}. Such changes in recruitment can lead to systematic differences in baseline covariates between patients recruited during control and intervention periods despite the cluster randomization. We refer to the bias that may arise from these changes as \emph{recruitment-induced selection bias}. In the \tsos{} trial, patients recruited during the intervention periods were younger, more often female, and had higher baseline PTSD symptom scores than those recruited during the control periods. As a further complication, Figure~\ref{fig:selection_bias} suggests that these baseline imbalances vary with exposure duration (the number of periods since a trauma center began providing collaborative care). Although \citet{TSOS_design} acknowledged the baseline imbalances as a limitation, the primary analysis did not explicitly account for the possibility that intervention implementation influenced patient recruitment. Such selective recruitment can compromise the causal interpretation of intervention effects. Addressing this issue requires both a clearly defined causal estimand and an analysis that accounts for treatment-dependent recruitment. In light of the recent CRT-Estimands framework \citep{kahan2026crt}, we view selective recruitment as an intercurrent event and adopt a principal stratification strategy \citep{Frangakis2002} to define our causal estimand. Specifically, we focus on patients who would be recruited under both treatment histories being compared, thereby defining the intervention effect within a common patient population. We refer to this subgroup as the \emph{always-recruited} and the causal effect as the \emph{recruited average treatment effect} (RATE).

% clarify challenges to analyze the \tsos{} trial
Several important complications arise in estimating the RATE. First, the stepped wedge design requires defining principal strata in terms of treatment histories instead of a single binary assignment. In particular, the composition of the always-recruited subgroup may depend on both the calendar period (when patients are recruited) and exposure duration. This calls for new estimand formulations and identification results. Second, the identification assumptions involving cross-world counterfactuals cannot be verified using the observed data alone, and tailored sensitivity analyses are needed to interpret the study results. Third, even among the always-recruited, some patients may not complete every outcome assessment. In \tsos{}, PCL-C scores were missing for $19.7\%$, $22.7\%$, and $24.7\%$ of the $635$ recruited patients at $3$, $6$, and $12$ months, respectively. Hence, proper missing data methods must be integrated into the principal stratification framework for valid causal inference about the RATE.

\subsection{Related Literature and Our Contributions}\label{sec:intro2}

% history of the selection bias in CRTs and SW-CRTs literature
The risk of recruitment-induced selection bias has long been recognized as a fundamental challenge in CRTs, where clusters are typically randomized before individuals are recruited. In an early review of $36$ CRTs, \cite{Puffer2003} identified a risk of selection bias in 39\% of the trials. A striking example comes from a primary care feasibility study \citep{Farrin2005}, where practices assigned to active management recruited approximately $2.5$ times as many patients as control practices. Patients in the intervention arm also presented with milder back pain. In subsequent reviews, \cite{Bolzern2018} found a significant baseline age imbalance between treatment arms across trials, and \cite{Easter2021} identified risks associated with the timing of recruitment in a majority of the trials. Recommended strategies for reducing selection bias include identifying all individuals before randomization and blinding recruiters to cluster assignment \citep{Eldridge2009}. However, these strategies are not always feasible in SW-CRTs. For example, in \tsos{}, patients became eligible only upon admission to participating centers after randomization. Of the $64$ SW-CRTs recently reviewed by \cite{Yakimova2025}, $29$ trials used objective recruitment criteria, consent waivers, or retrospective medical records when it was infeasible to identify all participants before randomization. Unblinded recruitment was also reported in $21$ trials, leaving the recruited samples susceptible to selection bias.

% literature on 1) selection bias in CRTs and 2) time-varying treatment effect in SW-CRTs
Methods to address selection bias have received continued attention in CRTs, but are exclusively restricted to the simplest parallel-arm setting. \cite{Leyrat2013} examined propensity score adjustment for baseline imbalances induced by treatment-dependent recruitment, without explicitly defining the target causal estimand. Using principal stratification, \cite{Li2024} derived point and interval identification results for causal effects when treatment eligibility depends on cluster assignment. When data are available only for recruited individuals, \cite{Li2022} further showed that the average treatment effect for the overall population is generally not identifiable, motivating methods that target the RATE. Specifically, under the principal stratification framework, \cite{Schochet2024} proposed inverse probability weighted generalized estimating equations to estimate the RATE when individuals can choose their cluster. Under ignorable recruitment, \cite{Papadogeorgou2025} proposed a weighting-based identification strategy and sensitivity analysis assuming that the cluster memberships are fixed attributes. These methods are only applicable to simpler parallel-arm CRTs and cannot be directly applied to SW-CRTs, where recruitment can naturally depend on the treatment history and the causal estimands are more complicated due to their inherent dependence on the exposure duration \citep{Wang2024}.

% contribution
In this article, we address recruitment-induced selection bias in \tsos{} by formulating a principal stratification framework for SW-CRTs. We define the short- and long-term RATE for pairs of treatment histories and establish their identification results under monotonicity and ignorable recruitment. We then estimate the RATE with linear mixed models commonly used in SW-CRTs to clarify how familiar regression tools can be modified to enable a valid causal interpretation in \tsos{} (\citealp{Hussey2007, Li2021}). For statistical inference, we propose a model-robust variance estimator that accounts for uncertainty in both the fitted coefficients and the estimated covariate mean of the always-recruited, integrating small-sample corrections tailored to each RATE comparison. We prove that the validity of the variance estimator requires only a correctly specified mean structure in the working model, including the covariate terms used to adjust for selection bias, even if the random-effects structure or residual distribution is misspecified. To account for missing PCL-C scores in \tsos{}, we combine RATE estimates and variances across imputations using Rubin's rules \citep{Rubin1987} and assess whether the confidence intervals maintain nominal coverage in simulations with missing outcomes, missing covariates, or both. Finally, we develop tailored sensitivity analyses for these identification assumptions in \tsos{} and investigate how the RATE estimates may change under assumption departure.

\section{Notation, Estimands, and Structural Assumptions}\label{sec:set-up}

We consider a cross-sectional SW-CRT with $I$ clusters indexed by $i \in [I]$ and $J$ equally spaced periods indexed by $j \in [J]$, where $[n] \coloneqq \{1, \ldots, n\}$ for any positive integer $n$. The source population of cluster $i$ in period $j$ consists of $N_{ij}$ individuals indexed by $k \in [N_{ij}]$ \citep{Wang2024}, where $N_{ij}$ may vary randomly across clusters and periods. In \tsos{}, the clusters are the $25$ trauma centers, and the source population of each center in each period consists of the eligible hospitalized injury survivors who could be screened for enrollment. Let $Z_{ij} \in \{0,1\}$ denote the treatment indicator for cluster $i$ in period $j$, where $Z_{ij} = 1$ if trauma center $i$ has switched to the collaborative care by period $j$ and $Z_{ij} = 0$ if it remains under the enhanced usual care. The treatment history of cluster $i$ up to period $j$ is $\overline{\bfZ}_{ij} = (Z_{i1}, \ldots, Z_{ij})^\prime$, with support $\calZ_j \subseteq \{\overline{\bfz}_j \in \{0,1\}^j : z_1 \leq \cdots \leq z_j\}$. The binary variable $R_{ijk}^{\obs}$ indicates whether individual $k$ in cluster $i$ is recruited during period $j$, and the corresponding outcome $Y_{ijk}^{\obs}$ is observed only when $R_{ijk}^{\obs} = 1$. In \tsos{}, we analyze the PCL-C symptom scores measured at $3$, $6$, and $12$ months after the index injury admission as separate outcomes. The baseline covariate vector $\bfX_{ijk} = (\bfV_{ijk}^\prime, \bfV_i^{c\prime})^\prime \in \bbR^{d_X}$ includes individual-level covariates $\bfV_{ijk} \in \bbR^{d_V}$ and cluster-level covariates $\bfV_i^c \in \bbR^{d_c}$ shared by all individuals in cluster $i$, where $d_X = d_V + d_c$. The observed data $\calO_i$ for cluster $i$ consist of $Z_{ij}$ for each period $j\in[J]$ and $(\bfX_{ijk}, Y_{ijk}^{\obs})$ for each individual with $R_{ijk}^{\obs}=1$.

Under the potential outcomes framework \citep{Rubin1974}, we write the treatment assignment matrix for all clusters and periods as $\overline{\bfZ} = (\overline{\bfZ}_{1J}, \ldots, \overline{\bfZ}_{IJ})^\prime \in \{0,1\}^{I \times J}$. For individual $k$ in cluster $i$ during period $j$, let $R_{ijk}(\overline{\bfZ})$ and $Y_{ijk}(\overline{\bfZ})$ denote the potential recruitment indicator and potential outcome under $\overline{\bfZ}$, respectively.

\begin{assumption}[Cluster-level SUTVA]\label{asp:sutva}
    For any two treatment matrices $\overline{\bfZ}$ and $\overline{\bfZ}^{*}$, if $\overline{\bfZ}_{iJ} = \overline{\bfZ}_{iJ}^{*}$, then $R_{ijk}(\overline{\bfZ}) = R_{ijk}(\overline{\bfZ}^{*})$ and $Y_{ijk}(\overline{\bfZ}) = Y_{ijk}(\overline{\bfZ}^{*})$ for all $j \in [J]$ and $k \in [N_{ij}]$.
\end{assumption}

\begin{assumption}[No anticipation]\label{asp:no_anticipation}
    For any period $j \in [J]$ and any two treatment sequences $\overline{\bfz}_J, \overline{\bfz}_J^{*} \in \calZ_J$, if $\overline{\bfz}_j = \overline{\bfz}_j^{*}$, then $R_{ijk}(\overline{\bfz}_J) = R_{ijk}(\overline{\bfz}_J^{*})$ and $Y_{ijk}(\overline{\bfz}_J) = Y_{ijk}(\overline{\bfz}_J^{*})$ for all $k \in [N_{ij}]$.
\end{assumption}

Under Assumption~\ref{asp:sutva}, the potential recruitment indicator and outcome for each individual depend only on the treatment history of their own cluster, ruling out between-cluster interference. This assumption is plausible in \tsos{} because the trauma centers are geographically separated and experienced no staff turnover during the study. Assumption~\ref{asp:no_anticipation} rules out effects of future treatment assignments on current recruitment or outcomes \citep{Wang2026}. In \tsos{}, each center initiated the intervention with an onsite training workshop only at treatment crossover, making it impossible for the workshop to affect recruitment or outcomes before crossover. Under both assumptions, we write $R_{ijk}(\overline{\bfz}_j)$ and $Y_{ijk}(\overline{\bfz}_j)$ for any $\overline{\bfz}_j \in \calZ_j$.

Under the principal stratification framework \citep{Frangakis2002}, we define subgroups of individuals based on joint values of their potential recruitment indicators. Specifically, for a fixed period $j \in [J]$, let $\overline{\bfz}_j, \overline{\bfz}_j^\prime \in \calZ_j$ denote the treated and reference histories, respectively, with $\overline{\bfz}_j \succeq \overline{\bfz}_j^\prime$ componentwise. Each individual's principal stratum is then given by
\begin{align*}
    S_{ijk}(\overline{\bfz}_j, \overline{\bfz}_j^\prime) = (R_{ijk}(\overline{\bfz}_j), R_{ijk}(\overline{\bfz}_j^\prime)) \in \{0,1\}^2,
\end{align*}
which partitions the source population into four subpopulations. The \emph{always-recruited} ($\texttt{ar}$, $(1,1)$) consists of those who would be recruited under both treatment histories, the \emph{compliers} ($\texttt{co}$, $(1,0)$) only under the treated history, the \emph{defiers} ($\texttt{de}$, $(0,1)$) only under the reference history, and the \emph{never-recruited} ($\texttt{nr}$, $(0,0)$) under neither history. A central property of the principal strata is that membership is determined by the pair of potential recruitment indicators and is not impacted by treatment, and therefore, can be treated as a pre-treatment covariate \citep{Frangakis2002}. Our primary estimand of interest is the RATE, defined as the time-dependent principal causal effect:
\begin{align}
    \text{RATE}(\overline{\bfz}_j, \overline{\bfz}_j^\prime) = \bbE\{Y_{ijk}(\overline{\bfz}_j) - Y_{ijk}(\overline{\bfz}_j^\prime) \mid S_{ijk}(\overline{\bfz}_j, \overline{\bfz}_j^\prime) = \texttt{ar}\}. \label{eq:rate}
\end{align}
In words, the RATE is the average effect of the treated versus the reference history on the period-$j$ outcome among the always-recruited.

\begin{remark}\label{rmk:estimands}
\emph{The general estimands definition \eqref{eq:rate} admits two specific versions of the RATE that are particularly relevant to SW-CRTs. Let $\overline{\bm{0}}_j, \overline{\bm{1}}_j \in \{0,1\}^j$ denote the full control and full treatment histories up to period $j$, respectively, and let $\overline{\bfe}_{\ell:j} = (\overline{\bm{0}}_{\ell-1}^\prime, \overline{\bm{1}}_{j-\ell+1}^\prime)^\prime$ denote control before period $\ell$ followed by treatment from period $\ell$ to $j$. The short-term RATE for treatment initiation ($\overline{\bfz}_j = \overline{\bfe}_{j:j}$) versus control ($\overline{\bfz}_j^\prime = \overline{\bm{0}}_j$) in period $j$ is given by
\begin{align*}
	\text{RATE}(\overline{\bfe}_{j:j}, \overline{\bm{0}}_j) = \bbE\{Y_{ijk}(\overline{\bfe}_{j:j}) - Y_{ijk}(\overline{\bm{0}}_j) \mid S_{ijk}(\overline{\bfe}_{j:j}, \overline{\bm{0}}_j) = \texttt{ar}\}.
\end{align*}
More generally, to examine the effect of exposure duration, the long-term RATE in period $j$ for duration $d$ (where $j > d$) instead sets $\overline{\bfz}_j = \overline{\bfe}_{j-d+1:j}$ and $\overline{\bfz}_j^\prime = \overline{\bm{0}}_j$ such that
\begin{align*}
	\text{RATE}(\overline{\bfe}_{j-d+1:j}, \overline{\bm{0}}_j) = \bbE\{Y_{ijk}(\overline{\bfe}_{j-d+1:j}) - Y_{ijk}(\overline{\bm{0}}_j) \mid S_{ijk}(\overline{\bfe}_{j-d+1:j}, \overline{\bm{0}}_j) = \texttt{ar}\}.
\end{align*}
This compares $d$ consecutive periods of treatment exposure to the full control history among the always-recruited. The short-term RATE is the special case of $d = 1$. }
\end{remark}

\begin{assumption}[Consistency]\label{asp:consistency}
    For any period $j \in [J]$, any $\overline{\bfz}_j \in \calZ_j$, and any $k \in [N_{ij}]$, $R_{ijk}(\overline{\bfz}_j) = R_{ijk}^{\obs}$ if $\overline{\bfZ}_{ij} = \overline{\bfz}_j$, and $Y_{ijk}(\overline{\bfz}_j) = Y_{ijk}^{\obs}$ if $\overline{\bfZ}_{ij} = \overline{\bfz}_j$ and $R_{ijk}^{\obs} = 1$.
\end{assumption}

Assumption~\ref{asp:consistency} links the potential outcomes to their observed counterparts and implicitly requires well-defined treatment conditions with no hidden variations. This assumption is plausible in \tsos{} because the collaborative care followed a common protocol across trauma centers, supported by a standardized training workshop and regular supervisory sessions.

\begin{assumption}[Super-population sampling]\label{asp:superpop}
    Let $\overline{\bfW}_i = \{Y_{ijk}(\overline{\bfz}_j), R_{ijk}(\overline{\bfz}_j), \bfX_{ijk}, Z_{ij}, N_{ij} : j \in [J], k \in [N_{ij}], \overline{\bfz}_j \in \calZ_j\}$ denote the complete-data object for cluster $i$. It is assumed that $\{\overline{\bfW}_1, \ldots, \overline{\bfW}_I\}$ are independent and identically distributed (i.i.d.) draws from a super-population distribution $\calP$ with finite second moments. Further, within each cluster $i$ and period $j \in [J]$, the individual-level data vectors $\{Y_{ijk}(\overline{\bfz}_j), R_{ijk}(\overline{\bfz}_j), \bfX_{ijk} : \overline{\bfz}_j \in \calZ_j\}$ for $k \in [N_{ij}]$ are identically distributed given the source population size $N_{ij}$. Finally, for each period $j\in[J]$ and treatment history $\overline{\bfz}_j\in\calZ_j$, assume that $N_{ij}\perp\{\bfX_{ijk},Y_{ijk}(\overline{\bfz}_j)\}\mid R_{ijk}(\overline{\bfz}_j)=1$.
\end{assumption}

Assumption \ref{asp:superpop} provides a super-population framework for our theoretical analysis and consists of three parts. First, clusters are conceptualized as i.i.d. draws from a notional super-population. In \tsos{}, this population consists of level I trauma centers in the United States comparable to the $25$ participating centers. Under this framework, we develop our large-sample theory by allowing the number of clusters to increase while the numbers of sequences and periods remain fixed. This reflects a practical expansion of a stepped wedge trial: once the study duration and rollout schedule are fixed at the planning stage, additional resources allow investigators to enroll more clusters within the existing sequence structure \citep{zhang2025randomization}. We also assess the finite-sample performance of the proposed methods in simulations, including settings resembling \tsos{}. Second, individuals within each cluster-period are identically distributed conditional on the source population size $N_{ij}$. These are common assumptions in SW-CRTs \citep{Wang2024,yang2026sensitivity} that ensure the cluster-average treatment effect for the always-recruited reduces to the individual-level expectation in \eqref{eq:rate} (Proposition~S2 in the Supplementary Material).

Third, we assume that the source population size is noninformative. Specifically, among individuals who would be recruited under a given treatment history, the joint distribution of baseline covariates and the potential outcome under that history is assumed not to depend on $N_{ij}$. Here, the probability distribution is induced by first drawing a cluster from the super-population and then selecting an individual uniformly from its period-specific source population. In \tsos{}, for example, this condition requires the joint distribution of baseline covariates and follow-up PCL-C scores among patients who would be recruited under enhanced usual care to be the same across trauma centers with different source population sizes under this history. Because all centers used the same two-step screen to identify hospitalized injury survivors with elevated PTSD symptoms \citep{TSOS_design}, these patients could have similar baseline covariate distributions across centers. Nevertheless, this condition is substantial and may be violated if, for example, differences in referral patterns or patient care lead to systematically higher baseline or follow-up PCL-C scores at larger centers than at smaller centers. The restriction applies separately within each period and treatment history, allowing the joint distribution to vary across periods and treatment histories. Further, recruitment probabilities and expected recruitment counts may depend on $N_{ij}$. Since the mean outcome among recruited individuals may still depend on the number recruited per cluster-period, noninformative source population size does not rule out informative cluster size \citep{Kahan2024}.

\begin{assumption}[Staggered randomization]\label{asp:randomization}
    The treatment indicators satisfy $Z_{ij} \geq Z_{i,j-1}$ for all $i \in [I]$ and $j \in \{2, \ldots, J\}$. Further, $\{Z_{ij} : j \in [J]\}$ is independent of all other random variables in $\overline{\bfW}_i$, and $\bbP(\overline{\bfZ}_{iJ} = \overline{\bfz}_J) = \pi(\overline{\bfz}_J) \in (0,1)$ for each $\overline{\bfz}_J \in \calZ_J$, with $\sum_{\overline{\bfz}_J \in \calZ_J} \pi(\overline{\bfz}_J) = 1$.
\end{assumption}

\begin{assumption}[Monotonicity]\label{asp:monotonicity}
    For any period $j \in [J]$, any two treatment histories $\overline{\bfz}_j, \overline{\bfz}_j^\prime \in \calZ_j$ with $\overline{\bfz}_j \succeq \overline{\bfz}_j^\prime$, and any $k \in [N_{ij}]$, $R_{ijk}(\overline{\bfz}_j) \geq R_{ijk}(\overline{\bfz}_j^\prime)$.
\end{assumption}

Assumption~\ref{asp:randomization} holds by design in \tsos{}. Assumption~\ref{asp:monotonicity} excludes defiers, which is plausible in \tsos{} for two reasons. First, patients willing to enroll under enhanced usual care were unlikely to decline enrollment under collaborative care, given that recruiters were instructed to withhold treatment assignment until after the baseline interview. Second, training at the start of the intervention and subsequent supervision addressed recruitment issues, making a decline in recruitment capacity unlikely \citep{TSOS_design}. Nevertheless, we assess sensitivity to this unverifiable assumption in Section~\ref{sec:SA-Mono}. Under Assumption~\ref{asp:monotonicity}, reference-history recruits are always-recruited, while treated-history recruits are a mixture of always-recruited and compliers. The next assumption identifies the mean outcome under the treated history for the always-recruited stratum at each covariate value from this mixture.

\begin{assumption}[Ignorable recruitment]\label{asp:ignorable_recruit_obs}
    For any period $j \in [J]$, any two treatment histories $\overline{\bfz}_j, \overline{\bfz}_j^\prime \in \calZ_j$ with $\overline{\bfz}_j \succeq \overline{\bfz}_j^\prime$, and any $\overline{\bfZ}_{ij} \in \{\overline{\bfz}_j, \overline{\bfz}_j^\prime\}$,
    \begin{align*}
        \bbP(R_{ijk}^{\obs} = 1 \mid Y_{ijk}(\overline{\bfz}_j), \bfX_{ijk}, \overline{\bfZ}_{ij}) = \bbP(R_{ijk}^{\obs} = 1 \mid \bfX_{ijk}, \overline{\bfZ}_{ij}).
    \end{align*}
\end{assumption}

\begin{assumption}[Recruitment positivity]\label{asp:positivity}
    For any period $j \in [J]$ and any two treatment histories $\overline{\bfz}_j, \overline{\bfz}_j^\prime \in \calZ_j$ with $\overline{\bfz}_j \succeq \overline{\bfz}_j^\prime$, $\bbP(R_{ijk}^{\obs} = 1 \mid \overline{\bfZ}_{ij} = \overline{\bfz}, \bfX_{ijk} = \bfx) > 0$ for all $\overline{\bfz} \in \{\overline{\bfz}_j, \overline{\bfz}_j^\prime\}$ and all $\bfx$ in the support of $\bfX_{ijk}$.
\end{assumption}

Assumption~\ref{asp:ignorable_recruit_obs} requires that, given the baseline covariates and the treatment history of the cluster, recruitment does not further depend on the potential outcome under the treated history. %, i.e., no unmeasured variables impact both recruitment and the outcome beyond $\bfX_{ijk}$.
In single-period, two-arm CRTs, \cite{Papadogeorgou2025} imposed a similar independence assumption for both potential outcomes. A weaker assumption suffices here because, under Assumption~\ref{asp:monotonicity}, patients recruited under the reference history are always-recruited, so their observed mean outcome identifies the corresponding mean potential outcome. In \tsos{}, age, sex, PTSD diagnosis, and baseline PCL-C score were collected during screening and capture observed differences between the recruited samples. Because the observed data alone cannot prove whether $\bfX_{ijk}$ accounts for all factors associated with recruitment and the potential outcome under the treated history, we provide a formal sensitivity assessment to violations of ignorable recruitment in Section~\ref{sec:SA-IR}. Finally, Assumption~\ref{asp:positivity} requires a positive probability of recruitment under each history at every covariate value in the support of $\bfX_{ijk}$.

\section{Estimating Recruited Average Treatment Effects}\label{sec:identification}

\subsection{Nonparametric Identification}\label{sec:est_identification}

We first show that the RATE can be nonparametrically identified from the observed data.
\begin{theorem}\label{thm:identification_ir}
    Under Assumptions~\ref{asp:sutva}-\ref{asp:positivity}, for any pair of treatment histories $\overline{\bfz}_j, \overline{\bfz}_j^\prime \in \calZ_j$ with $\overline{\bfz}_j \succeq \overline{\bfz}_j^\prime$, the RATE is point identified as
    \begin{align}\label{eq:rate_id_ir}
        \textrm{RATE}(\overline{\bfz}_j, \overline{\bfz}_j^\prime) &= \int \bbE(Y_{ijk}^{\obs} \mid \bfX_{ijk} = \bfx, R_{ijk}^{\obs} = 1, \overline{\bfZ}_{ij} = \overline{\bfz}_j)  f(\bfx \mid R_{ijk}^{\obs} = 1, \overline{\bfZ}_{ij} = \overline{\bfz}_j^\prime) \rmd\bfx \nonumber \\
        &\quad - \bbE(Y_{ijk}^{\obs} \mid R_{ijk}^{\obs} = 1, \overline{\bfZ}_{ij} = \overline{\bfz}_j^\prime),
    \end{align}
    where $f(\bfx \mid \cdot)$ denotes the conditional density of $\bfX_{ijk}$.
\end{theorem}

Theorem~\ref{thm:identification_ir} identifies the RATE using covariate and outcome data only from patients recruited in period $j$ (see Section~S3 of the Supplementary Material for the proof). Under Assumption~\ref{asp:monotonicity}, patients recruited under the reference history are always-recruited, so the second term in \eqref{eq:rate_id_ir} identifies their mean potential outcome. Patients recruited under the treated history may also include compliers, but under Assumption~\ref{asp:ignorable_recruit_obs}, their conditional mean outcome at each covariate value equals that of the always-recruited under the treated history. The first term in \eqref{eq:rate_id_ir} therefore identifies the treated-history mean among the always-recruited by averaging this conditional mean over the covariate distribution of patients recruited under the reference history. If $R_{ijk}(\overline{\bfz}_j) = R_{ijk}(\overline{\bfz}_j^\prime)$ for every individual, there is no recruitment-induced selection bias. The first term then reduces to $\bbE(Y_{ijk}^{\obs} \mid R_{ijk}^{\obs} = 1, \overline{\bfZ}_{ij} = \overline{\bfz}_j)$, and the RATE is the unadjusted difference in mean outcomes between patients recruited under the two histories in period $j$.

\subsection{Mixed-Model ANCOVA Estimators}\label{sec:est_models}

To quantify the RATE in \eqref{eq:rate_id_ir}, we specify a parametric working model for the two outcome means. For the covariate distribution, we use the empirical distribution of $\bfX_{ijk}$ among patients recruited under the reference history in period $j$ and denote the corresponding sample mean by $\overline{\bfX}_{0j}$. Following the convention for analyzing SW-CRTs \citep{Li2021}, we consider the following three mixed-model analysis of covariance (ANCOVA) specifications for the observed outcomes of recruited patients ($R_{ijk}^{\obs} = 1$):
\begin{align}
    \text{Unadjusted:} \quad Y_{ijk}^{\obs} &= \beta_{0j} + \sum_{d=1}^{J-1} \beta_d  \bbone(D_{ij} = d) + \alpha_i + \gamma_{ij} + \epsilon_{ijk}, \label{eq:m1} \displaybreak[0]\\
    \text{ANCOVA1:} \quad Y_{ijk}^{\obs} &= \beta_{0j} + \sum_{d=1}^{J-1} \beta_d  \bbone(D_{ij} = d) + \bfX_{ijk}^\top \bm{\beta}_x + \alpha_i + \gamma_{ij} + \epsilon_{ijk}, \label{eq:m2} \displaybreak[0]\\
    \text{ANCOVA2:} \quad Y_{ijk}^{\obs} &= \resizebox{0.7\linewidth}{!}{$\beta_{0j} + \sum_{d=1}^{J-1} \beta_d  \bbone(D_{ij} = d) + \bfX_{ijk}^\top \bm{\beta}_x + \sum_{d=1}^{J-1} \bbone(D_{ij} = d)  \bfX_{ijk}^\top \bm{\beta}_{x,d} + \alpha_i + \gamma_{ij} + \epsilon_{ijk}, \label{eq:m3}$}
\end{align}
where $D_{ij}$ is the exposure duration of cluster $i$ in period $j$. The period intercepts $\beta_{0j}$ capture secular trends, and the duration indicators allow the treatment effect to depend on the exposure duration. ANCOVA1 adds the covariate main effects to adjust for the baseline covariates, and ANCOVA2 further adds the duration-by-covariate interactions to allow the treatment effect to vary with the covariates. In all three models, $\alpha_i \sim \calN(0, \tau^2)$ is the cluster random effect, $\gamma_{ij} \sim \calN(0, \kappa^2)$ is the cluster-period random effect, and $\epsilon_{ijk} \sim \calN(0, \sigma^2)$ is the residual error, all mutually independent. This specification induces the nested exchangeable working correlation structure, and removing $\gamma_{ij}$ yields the simple exchangeable structure \citep{Hussey2007}. We estimate all parameters by maximum likelihood and denote the estimated coefficients under \eqref{eq:m3} as $(\widehat\beta_{0j}, \widehat\beta_d, \widehat{\bm{\beta}}_x, \widehat{\bm{\beta}}_{x,d})$.

We obtain the g-formula estimator of the RATE by substituting the two estimated outcome means and the empirical covariate distribution into \eqref{eq:rate_id_ir}. Under the fitted ANCOVA2 model in \eqref{eq:m3}, the estimated outcome mean for treatment history $\overline{\bfe}_{j-d+1:j}$ and covariate vector $\bfx$ is $\widehat\beta_{0j} + \widehat\beta_d + \bfx^\top(\widehat{\bm{\beta}}_x + \widehat{\bm{\beta}}_{x,d})$, and averaging this expression over the covariates of the patients recruited under the reference history in period $j$ yields $\widehat\beta_{0j} + \widehat\beta_d + \overline{\bfX}_{0j}^\top(\widehat{\bm{\beta}}_x + \widehat{\bm{\beta}}_{x,d})$ as the first term of \eqref{eq:rate_id_ir}. Similarly, the average under the reference history yields $\widehat\beta_{0j} + \overline{\bfX}_{0j}^\top\widehat{\bm{\beta}}_x$ as the second term. Taking the difference between the two terms, the g-formula estimator is
\begin{align}\label{eq:gformula_est}
    \widehat{\textrm{RATE}}(\overline{\bfe}_{j-d+1:j}, \overline{\bm{0}}_j) = \widehat\beta_d + \overline{\bfX}_{0j}^\top \widehat{\bm{\beta}}_{x,d}.
\end{align}
A single fit of~\eqref{eq:m3} yields g-formula estimates of the RATE for all combinations of period $j$ and exposure duration $d$ with patients recruited under both histories in the same period.

\begin{remark}\label{remark:centering}
    \emph{For a target period $j^\ast$, replacing $\bfX_{ijk}$ with $\bfX_{ijk} - \overline{\bfX}_{0j^\ast}$ for all $j\in[J]$ in~\eqref{eq:m3} simply reparameterizes the working model. The estimated coefficient for exposure duration $d$ then equals the g-formula estimate, $\widehat\beta_d + \overline{\bfX}_{0j^\ast}^\top \widehat{\bm{\beta}}_{x,d}$. However, standard software treats $\overline{\bfX}_{0j^\ast}$ as fixed when estimating the variance of this coefficient, which may lead to invalid inference. We address this issue in Section~\ref{sec:est_variance}.}
\end{remark}

\begin{table}[t]
    \centering
    \caption{Summary of estimators of $\textrm{RATE}(\overline{\bfe}_{j-d+1:j}, \overline{\bm{0}}_j)$ and their consistency conditions.}\label{tab:estimators}
    \resizebox{0.9\linewidth}{!}{\begin{tabular}{llll}
        \toprule
        Method & Working model & Estimator & Consistent for the RATE when \\
        \midrule
        Unadjusted & \eqref{eq:m1} & $\widehat\beta_d$ & recruitment unaffected by treatment \\
        ANCOVA1 & \eqref{eq:m2} & $\widehat\beta_d$ & no duration-by-covariate effect modification \\
        Overall-mean & \eqref{eq:m3} & $\widehat\beta_d + \overline{\bfX}_{\mathrm{all}}^\top \widehat{\bm{\beta}}_{x,d}$ & no duration-by-covariate effect modification \\
        g-formula & \eqref{eq:m3} & $\widehat\beta_d + \overline{\bfX}_{0j}^\top \widehat{\bm{\beta}}_{x,d}$ & no additional restriction \\
        \bottomrule
    \end{tabular}}
\end{table}

We next introduce two sources of bias arising from treatment-dependent recruitment and explain how the g-formula estimator in~\eqref{eq:gformula_est} addresses them. The first arises from systematic differences in baseline covariates between patients recruited under the treated and reference histories in the same period. When these covariates are associated with the outcome, the two groups may have different mean outcomes even in the absence of a treatment effect. The second arises when treatment effects vary with baseline covariates and are averaged over a covariate distribution that differs from that of the always-recruited. For comparison, we consider (i) the unadjusted estimator, (ii) the ANCOVA1 estimator, and (iii) the overall-mean estimator. The first two use $\widehat\beta_d$ from the models in~\eqref{eq:m1} and~\eqref{eq:m2}, respectively. The overall-mean estimator adds duration-by-covariate interactions but replaces $\overline{\bfX}_{0j}$ in~\eqref{eq:gformula_est} with the sample covariate mean among all recruited patients, $\overline{\bfX}_{\mathrm{all}}$. Consequently, the unadjusted estimator is subject to both sources of bias, ANCOVA1 and the overall-mean estimator remove only the first, and the g-formula estimator is consistent for the RATE (Table~\ref{tab:estimators}).

\subsection{Model-Robust Variance Estimation}\label{sec:est_variance}

The g-formula estimator in \eqref{eq:gformula_est} depends on both the estimated regression coefficients and the sample covariate mean $\overline{\bfX}_{0j}$. To account for their joint sampling variability, we construct a variance estimator using a system of estimating equations. Specifically, we collect all parameters in \eqref{eq:m3} into the vector $\bm{\theta} = (\beta_{01}, \ldots, \beta_{0J}, \beta_1, \ldots, \beta_{J-1}, \bm{\beta}_x^\top, \bm{\beta}_{x,1}^\top, \ldots, \bm{\beta}_{x,J-1}^\top, \tau^2, \kappa^2, \sigma^2)^\top$, estimated by solving $\sum_{i=1}^I \bm{\psi}(\calO_i; \bm{\theta}) = \bm{0}$, where $\bm{\psi}$ is the Gaussian-likelihood score function of \eqref{eq:m3}. Next, we let $\bfm_j \in \bbR^{d_X}$ denote the population covariate mean of the patients recruited under the reference history in period $j$, estimated by solving $\sum_{i=1}^I \bm{\phi}(\calO_i; \bfm_j) = \bm{0}$ with
\begin{align*}
    \bm{\phi}(\calO_i; \bfm_j) = \sum_{k=1}^{N_{ij}} R_{ijk}^{\obs}  \bbone(D_{ij} = 0) (\bfX_{ijk} - \bfm_j),
\end{align*}
where the solution is given as $\overline{\bfX}_{0j}$. We then define $\bm{\eta} = (\bm{\theta}^\top, \bfm_j^\top)^\top$ and $\bm{\Psi}(\calO_i; \bm{\eta}) = (\bm{\psi}(\calO_i; \bm{\theta})^\top, \bm{\phi}(\calO_i; \bfm_j)^\top)^\top$ such that the estimated coefficients and the standardization mean jointly solve $\sum_{i=1}^I \bm{\Psi}(\calO_i; \bm{\eta}) = \bm{0}$. The sandwich variance estimator for $\widehat{\bm{\eta}}$ is then given as
\begin{align*}
        \widehat{\bfV}_{\bm{\eta}} = \left\{ \sum_{i=1}^I \frac{\partial \bm{\Psi}(\calO_i; \widehat{\bm{\eta}})}{\partial \bm{\eta}} \right\}^{-1} \left\{ \sum_{i=1}^I \bm{\Psi}(\calO_i; \widehat{\bm{\eta}}) \bm{\Psi}(\calO_i; \widehat{\bm{\eta}})^\top \right\} \left[\left\{ \sum_{i=1}^I \frac{\partial \bm{\Psi}(\calO_i; \widehat{\bm{\eta}})}{\partial \bm{\eta}} \right\}^{-1}\right]^\top.
\end{align*}
The g-formula estimator in~\eqref{eq:gformula_est} can be written as $g(\widehat{\bm{\eta}})$, where $g(\bm{\eta}) = \beta_d + \bfm_j^\top \bm{\beta}_{x,d}$. Because $g$ is a smooth function of $\bm{\eta}$, we apply the delta method to obtain the variance estimator $\widehat{V}(j,d) = \nabla g(\widehat{\bm{\eta}})^\top \widehat{\bfV}_{\bm{\eta}} \nabla g(\widehat{\bm{\eta}})$. Here, the components of $\nabla g(\bm{\eta})$ corresponding to $\beta_d$, $\bm{\beta}_{x,d}$, and $\bfm_j$ are $1$, $\bfm_j$, and $\bm{\beta}_{x,d}$, respectively, with all remaining entries equal to zero. To account for the small number of clusters, we apply the bias correction of \citet{Mancl2001} (MD) or \citet{Fay2001} (FG) and construct confidence intervals using $t$ critical values \citep{Li2018}. Estimates of $\beta_d$ and $\bm{\beta}_{x,d}$ are primarily informed by clusters observed at exposure duration $d$, while $\overline{\bfX}_{0j}$ is calculated using only patients recruited under the reference history in period $j$. We therefore determine the degrees of freedom (Dof) for each $(j,d)$ pair using the approximation of \citet{Fay2001}, which accounts for each cluster's contribution to all three estimates. Section~S5.5 of the Supplementary Material describes both the smoothed and unsmoothed versions of this approximation.

\begin{theorem}\label{thm:asymptotics}
    Suppose Assumptions~\ref{asp:sutva}-\ref{asp:positivity}, the regularity conditions and~(S11) in Section~S5 of the Supplementary Material hold, and that the duration indicators, covariate main effects, and duration-by-covariate interactions in the ANCOVA2 model \eqref{eq:m3} are correctly specified. Then, even when the random-effects structure and the residual distribution are misspecified,
    \begin{align*}
        \{\widehat{V}(j,d)\}^{-1/2}\big\{\widehat{\textrm{RATE}}(\overline{\bfe}_{j-d+1:j}, \overline{\bm{0}}_j) - \textrm{RATE}(\overline{\bfe}_{j-d+1:j}, \overline{\bm{0}}_j)\big\} \xrightarrow{d} \calN(0, 1), \quad \text{as} \quad I \to \infty.
    \end{align*}
\end{theorem}

Theorem~\ref{thm:asymptotics} states that valid inference for the RATE can be achieved with correctly specified duration indicators, covariate main effects, and duration-by-covariate interactions, even if the random-effects structure or residual distribution is misspecified. When recruitment is unaffected by treatment, \cite{Wang2024} showed that only the treatment effect structure needs to be correctly specified, because covariate adjustment serves only to improve efficiency. In our setting, we also assume that the covariate terms are correctly specified because we rely on covariate adjustment to remove selection bias arising from treatment-dependent recruitment. We also consider the cluster bootstrap, which resamples clusters within the randomized sequences and refits the working model, recomputing $\overline{\bfX}_{0j}$ within each resample. We examine the finite-sample performance of all variance estimators in Section~\ref{sec:simulation}.

\subsection{Addressing Missing Data}\label{sec:missing_data}

In \tsos{}, we have missing data on both the outcome (PCL-C score at $3$, $6$, and $12$ months) and one baseline covariate (age at enrollment). We assume that the data are \emph{missing at random} (MAR) among recruited patients \citep{Rubin1976}. Specifically, the probability of any joint pattern of missing ages and outcomes across all recruited patients depends only on the data that would be observed under that pattern \citep{Seaman2013}. This assumption allows missingness to be correlated across patients within each trauma center. Nevertheless, MAR could be violated if, even after accounting for the observed data, patients with more severe PTSD symptoms at follow-up were less likely to complete the interview.

For each outcome, we use multilevel fully conditional specification \citep{Wijesuriya2020} to generate $M$ completed datasets. We impute missing PCL-C scores using ANCOVA2 in~\eqref{eq:m3} and missing ages using predictive mean matching \citep{Morris2014}. To account for the stepped wedge design, both imputation models adjust for calendar period and exposure duration and include center and center-period random effects (see Section~S7.2 of the Supplementary Material for more details).

In each completed dataset, we refit ANCOVA2 and recompute $\overline{\bfX}_{0j}$ to estimate the RATE. For each $(j,d)$, we average the g-formula estimates in~\eqref{eq:gformula_est} across imputations. Following Rubin's rules \citep{Rubin1987}, we estimate the variance of this average by $T_{jd}=\overline U_{jd}+(1+M^{-1})B_{jd}$, where $\overline U_{jd}$ is the mean of the variance estimates and $B_{jd}$ is the sample variance of the RATE estimates across imputations. To account for the small number of clusters, we apply the adjustment of \citet{Barnard1999}. For the model-based and cluster bootstrap variances, we set the complete-data Dof $\nu_{c,jd}$ to $I-2$. For the model-robust variance, the smoothed and unsmoothed Dof in Section~\ref{sec:est_variance} may vary with the imputed ages and PCL-C scores. We therefore propose averaging them separately across imputations for each $(j,d)$. We set $\nu_{c,jd}$ to (i) $I-2$, (ii) the average smoothed Dof, or (iii) the average unsmoothed Dof. The adjusted Dof $\nu_{jd}$ then satisfy
\begin{align*}
    \frac{1}{\nu_{jd}}
    &= \frac{1}{M-1}
    \left\{\frac{(1+M^{-1})B_{jd}}{T_{jd}}\right\}^2
    + \frac{\nu_{c,jd}+3}{\nu_{c,jd}(\nu_{c,jd}+1)}
    \frac{T_{jd}}{\overline U_{jd}}.
\end{align*}
We construct the $95\%$ confidence interval for the RATE using the standard error $\sqrt{T_{jd}}$ and the critical value $t_{\nu_{jd},0.975}$. Because Theorem~\ref{thm:asymptotics} is derived assuming no missing data, we empirically assess the coverage of these intervals after multiple imputation in Section~\ref{sec:sim_missing}.

\enlargethispage{\baselineskip}
\section{Simulation Study}\label{sec:simulation}
\vspace{-0.5em}
\subsection{Complete data}\label{sec:sim_complete}
\vspace{-0.5em}

We conduct a simulation study to evaluate the finite-sample performance of the four estimators in Table~\ref{tab:estimators} under simple and nested exchangeable working correlation structures. For simplicity, we assume a source population size of $N_{ij}=200$ for all clusters and periods. We consider three scenarios to illustrate the two sources of bias in Section~\ref{sec:est_models}. In Scenario~A, treatment does not affect recruitment, and its effect on the outcome varies only with exposure duration. In Scenario~B, the probability of recruitment is higher under treatment than under control, and the difference depends on baseline covariates. In Scenario~C, we use the same recruitment model as in Scenario~B and allow these covariates to modify the treatment effect (see Section~S7.1 of the Supplementary Material for more details).

Table~\ref{tab:sim_main} shows the results for $(j,d)=(4,3)$ under the simple exchangeable working correlation structure. In Scenario~A, all four estimators are consistent for the RATE, which is expected from Table~\ref{tab:estimators}. Adjusting for covariate main effects removes the bias of the unadjusted estimator in Scenario~B. When these covariates also modify the treatment effect in Scenario~C, only the g-formula estimator is consistent. Although the overall-mean estimator uses the same fitted ANCOVA2 model, it overestimates the RATE by averaging the treatment effect over all recruited patients. For the g-formula estimator, treating $\overline{\bfX}_{0j}$ as fixed leads to substantial undercoverage in Scenario~C, even under the correctly specified nested exchangeable structure (Table~S6 of the Supplementary Material). In Table~\ref{tab:sim_main}, the model-robust variance improves coverage, although it generally remains below the nominal level with $I-2$ Dof. Overall, the model-robust variance with the MD correction and smoothed Dof achieves nominal coverage under both working correlation structures. Unsmoothed Dof also achieve nominal coverage without correction but tend to be conservative with either the MD or FG correction (Tables~S1--S6 of the Supplementary Material).

\subsection{Missing data}\label{sec:sim_missing}

\begin{table}[t]
\centering
\caption{Bias and empirical coverage (\%) at the nominal 95\% level for $(j,d)=(4,3)$ under the simple exchangeable working correlation structure, based on $2{,}000$ replications per scenario with $I=32$ clusters. Model-robust variances are uncorrected (NC) or adjusted using the Mancl--DeRouen (MD) or Fay--Graubard (FG) correction. S and U denote smoothed and unsmoothed degrees of freedom, respectively.}\label{tab:sim_main}
\resizebox{\textwidth}{!}{
\begin{tabular}{llcccccccccccc}
\toprule
 &  &  & \multicolumn{11}{c}{Coverage (\%)} \\
\cmidrule(lr){4-14}
 &  &  &  & \multicolumn{9}{c}{Model-robust} &  \\
\cmidrule(lr){5-13}
Scenario & Method & Bias & Model-based & NC$_{I-2}$ & MD$_{I-2}$ & FG$_{I-2}$ & NC$_{\mathrm{S}}$ & MD$_{\mathrm{S}}$ & FG$_{\mathrm{S}}$ & NC$_{\mathrm{U}}$ & MD$_{\mathrm{U}}$ & FG$_{\mathrm{U}}$ & Bootstrap \\
\midrule
A & Unadjusted & -0.015 & 93.9 & 93.5 & 95.0 & 94.5 & 93.8 & 95.3 & 94.8 & 95.2 & 96.7 & 96.3 & 93.4 \\
 & ANCOVA1 & -0.003 & 82.0 & 93.1 & 95.0 & 94.4 & 93.5 & 95.3 & 94.7 & 95.2 & 96.9 & 96.6 & 92.5 \\
 & Overall-mean & -0.003 & 82.0 & 93.0 & 95.3 & 94.5 & 93.4 & 95.5 & 94.7 & 95.1 & 96.9 & 96.5 & 92.8 \\
 & g-formula & -0.003 & 82.0 & 93.2 & 95.5 & 94.7 & 93.6 & 95.8 & 94.8 & 95.2 & 96.7 & 96.5 & 93.0 \\
\midrule
B & Unadjusted & 0.512 & 34.1 & 42.1 & 47.4 & 47.1 & 43.0 & 48.6 & 47.9 & 49.0 & 55.9 & 55.4 & 40.6 \\
 & ANCOVA1 & 0.001 & 77.8 & 92.8 & 95.0 & 95.2 & 93.2 & 95.2 & 95.3 & 95.2 & 96.5 & 96.8 & 92.4 \\
 & Overall-mean & 0.001 & 78.0 & 92.8 & 94.8 & 95.0 & 93.3 & 95.1 & 95.2 & 94.9 & 96.5 & 96.7 & 92.3 \\
 & g-formula & 0.001 & 77.6 & 92.6 & 95.0 & 94.8 & 93.1 & 95.3 & 95.2 & 95.0 & 96.4 & 96.7 & 91.8 \\
\midrule
C & Unadjusted & 1.054 & 16.1 & 21.9 & 27.1 & 36.0 & 22.8 & 28.1 & 36.8 & 29.6 & 35.4 & 50.8 & 20.8 \\
 & ANCOVA1 & 0.206 & 47.9 & 86.7 & 89.3 & 92.5 & 87.2 & 89.8 & 93.0 & 90.3 & 92.7 & 96.3 & 86.5 \\
 & Overall-mean & 0.524 & 4.5 & 29.2 & 33.4 & 32.8 & 29.9 & 34.2 & 33.8 & 35.5 & 40.9 & 40.5 & 26.9 \\
 & g-formula & -0.005 & 34.7 & 89.6 & 92.9 & 91.4 & 92.3 & 95.5 & 94.2 & 95.3 & 97.3 & 96.1 & 89.4 \\
\bottomrule
\end{tabular}}
\end{table}

Motivated by the missing PCL-C scores in \tsos{}, we further examine coverage in Scenario~C when the outcome $Y_{ijk}^{\obs}$, the baseline covariate $X_{ijk,3}$, or both are missing at random among recruited patients. We set the expected proportion of missing values to $20\%$ for each incomplete variable. Following Section~\ref{sec:missing_data}, we use multiple imputation to generate $M=50$ completed datasets and apply all four estimators in Table~\ref{tab:estimators} to each. For the sandwich variance estimators, we compare the use of $I-2$ complete-data Dof with the two alternatives based on averaging the smoothed or unsmoothed Dof across imputations (see Section~S7.2 of the Supplementary Material for more details).

Tables~S8--S13 of the Supplementary Material summarize the coverage results after multiple imputation in Scenario~C. For the g-formula estimator, the model-robust variance with the MD correction achieves nominal coverage when $\nu_{c,jd}=I-2$. When we average the smoothed Dof across imputations, coverage is generally at the nominal level with the FG correction and slightly above it with the MD correction. Averaging the unsmoothed Dof consistently yields coverage above the nominal level even without correction.

\section{Application to the \tsos{} Pragmatic Trial}

\subsection{Description of Data and Conventional Analysis}\label{sec:app_data}

We apply our methods to the \tsos{} trial to evaluate the effect of collaborative care on PTSD symptoms among hospitalized injury survivors \citep{TSOS_design}. The trial was conducted from January $2016$ to November $2019$ and enrolled $635$ hospitalized injury survivors with high levels of posttraumatic distress at $25$ level I trauma centers across the United States. Each center was randomized to one of four sequences that determined when it switched from enhanced usual care to the intervention (Table~S7 in the Supplementary Material). Figure~\ref{fig:selection_bias} summarizes the baseline covariates of the recruited patients by their exposure duration of the trauma center at recruitment: at longer durations, the proportion of female patients rises toward two of every three recruits, the average age falls, and both the baseline PCL-C score and the frequency of PTSD diagnoses at the index admission increase. Because these covariates were measured at the index admission, before any study care was delivered, these shifts indicate the potential for recruitment-induced selection bias.

Similar to the primary report of the \tsos{} study, we consider the primary outcome to be the PCL-C symptom score assessed at $3$, $6$, and $12$ months after the index injury admission. While the primary report jointly modeled the repeated PCL-C measures from baseline to $12$ months \citep{TSOS_design}, we analyze each follow-up score as a separate outcome. Among the $635$ recruited patients, age was missing for $6$ ($0.9\%$), and PCL-C scores were missing for $125$ ($19.7\%$), $144$ ($22.7\%$), and $157$ ($24.7\%$) at $3$, $6$, and $12$ months, respectively. For each assessment, we combine estimates from $50$ multiply imputed datasets using Rubin's rules \citep{Barnard1999} and compare them with the complete-case estimates based on $508$, $489$, and $476$ patients, respectively. We first perform a conventional analysis based on a linear mixed model with a constant treatment effect under the simple exchangeable and nested exchangeable correlation structures \citep{Li2021}. Following the primary report, we adjust for period, age, sex, and PTSD diagnosis at the index admission. Figure~S1 of the Supplementary Material shows that the estimated treatment effects are positive at all three follow-up assessments under both correlation structures in the multiple-imputation and complete-case analyses, with 95\% confidence intervals that include zero. Additionally adjusting for the baseline PCL-C score, which was higher among patients recruited under the intervention, moves the estimates closer to zero. However, in the presence of recruitment-induced selection bias, it is unclear which causal estimand the conventional analysis targets, and it offers no insights into how the treatment effect varies with exposure duration.

\subsection{Model Specification, Balance Check, and Characteristics of the Always-Recruited}

\begin{figure}[t]
    \begin{center}
        \includegraphics[width=\textwidth]{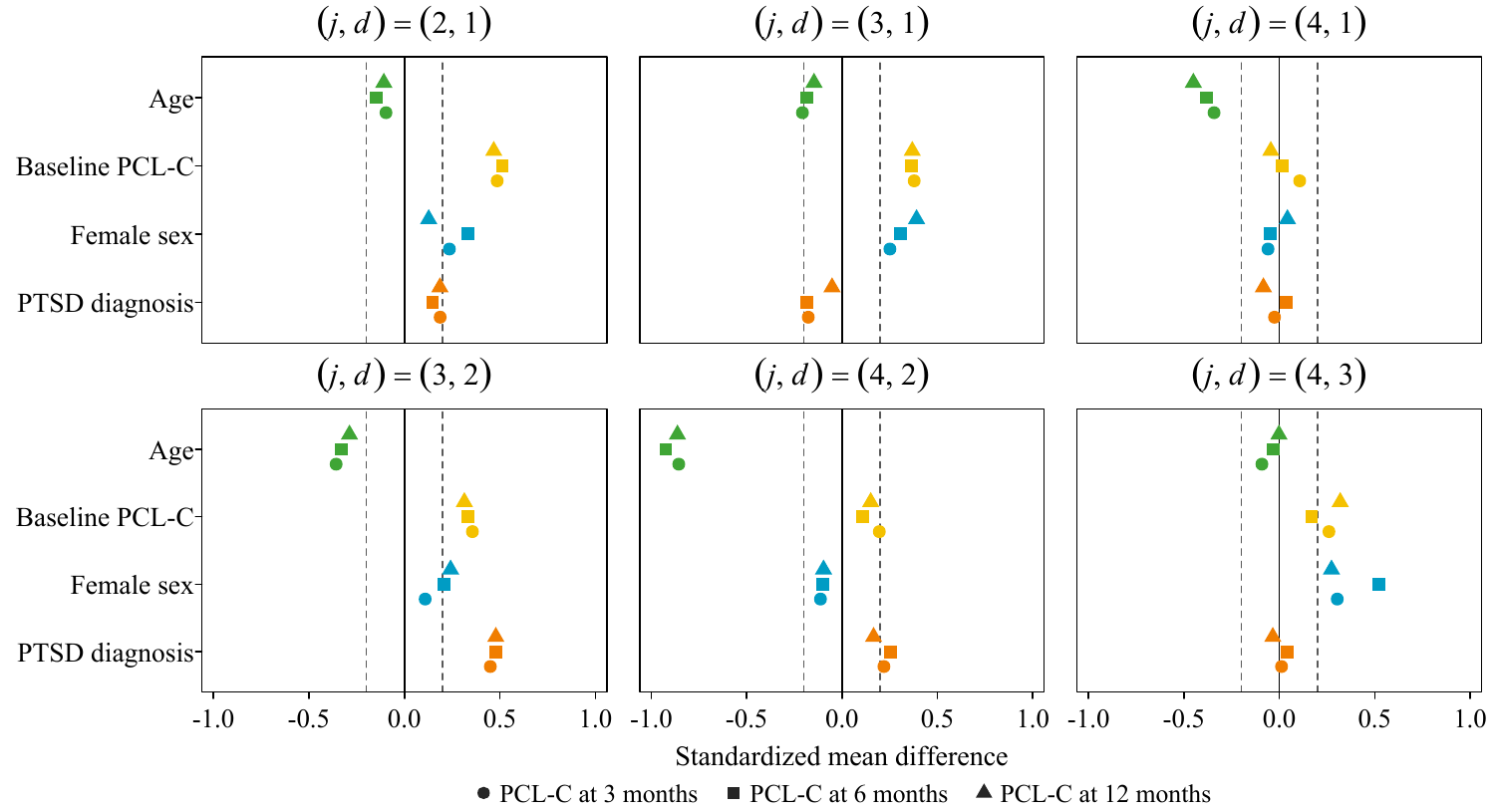}
        \caption{SMDs of baseline covariates between patients recruited under the treated history at $(j, d)$ and under the reference history in period $j$, among the patients with an observed $3$-, $6$-, and $12$-month outcome. The dashed lines mark standardized differences of $\pm 20\%$.}\label{fig:smd}
    \end{center}
\end{figure}

We next apply the proposed methods to investigate the short-term and long-term RATE in \tsos{}. We fit the ANCOVA2 model in \eqref{eq:m3} to each of the $50$ imputed datasets for each outcome, adjusting for age, sex, PTSD diagnosis at the index admission, and the baseline PCL-C score. Because estimation requires patients recruited under both histories in the same period, the RATE is evaluated at $(j, d) \in \{(2,1), (3,1), (4,1), (3,2), (4,2), (4,3)\}$. Table~S7 of the Supplementary Material provides the sample sizes by sequence and period. To quantify the baseline imbalances addressed by the g-formula estimator through standardization, we compare patients recruited in period $j$ under the treated history with exposure duration $d$ to those recruited under the reference history in the same period. Specifically, the standardized mean difference (SMD) for each baseline covariate is given by
\begin{align*}
    \text{SMD}_{dj} = \frac{\bar x_{dj} - \bar x_{0j}}{\sqrt{(s_{dj}^2 + s_{0j}^2)/2}},
\end{align*}
where $\bar x_{dj}$ and $s_{dj}^2$ denote the sample mean and variance of the covariate among patients recruited in period $j$ under the treated history with exposure duration $d$, and $\bar x_{0j}$ and $s_{0j}^2$ denote the corresponding quantities under the reference history. Under Assumption~\ref{asp:monotonicity}, $\text{SMD}_{dj}$ reflects the extent to which the inclusion of compliers under the treated history shifts the covariate mean relative to that among the always-recruited.

\begin{table}[t]
    \centering
    \caption{Mean (standard deviation) of baseline covariates among the always-recruited individuals in periods $2$, $3$, and $4$, based on all patients recruited under control with non-missing age. Max ASD $= \max_{j, j' \in \{2,3,4\}} {|\bar x_{0j} - \bar x_{0j'}|}/{\sqrt{(s_{0j}^2+s_{0j'}^2)/2}}$ for each covariate.} \label{tab:baseline_ar}
    \resizebox{0.85\linewidth}{!}{\begin{tabular}{lcccc}
    \hline
        Variable & Period 2 & Period 3 & Period 4 & Max ASD \\ \hline
        Sample size & 97 & 71 & 57 & - \\
        Age (years) & 38.04 (14.55) & 39.51 (14.38) & 42.61 (16.15) & 0.30 \\
        Baseline PCL-C score & 50.03 (9.93) & 50.52 (11.13) & 51.25 (11.99) & 0.11 \\
        Female sex & 0.42 (0.50) & 0.35 (0.48) & 0.49 (0.50) & 0.28 \\
        PTSD diagnosis & 0.15 (0.36) & 0.14 (0.35) & 0.23 (0.42) & 0.22 \\
        \hline
    \end{tabular}}
\end{table}

In Figure~\ref{fig:smd}, we present the SMDs for all baseline covariates across the six combinations of period $j$ and exposure duration $d$ for the $3$-, $6$-, and $12$-month outcomes. Half of the SMDs exceed 20\% in absolute value, all in the directions shown in Figure~\ref{fig:selection_bias}. The largest absolute SMD is observed for baseline PCL-C score at $(j,d)=(2,1)$, sex at $(3,1)$ and $(4,3)$, PTSD diagnosis at $(3,2)$, and age at $(4,1)$ and $(4,2)$. In particular, at $(4,2)$, patients recruited under the treated history are on average more than ten years younger than those recruited under the reference history. These findings suggest that the pattern of baseline imbalances depends on the treatment histories being compared. This supports indexing the principal strata by the pair of treatment histories and standardizing each comparison to the covariate distribution of patients recruited under the reference history in the same period.

\subsection{Assessing Recruited Average Treatment Effects} \label{sec:result_rate}

\begin{figure}[t]
    \begin{center}
        \includegraphics[width=0.95\textwidth]{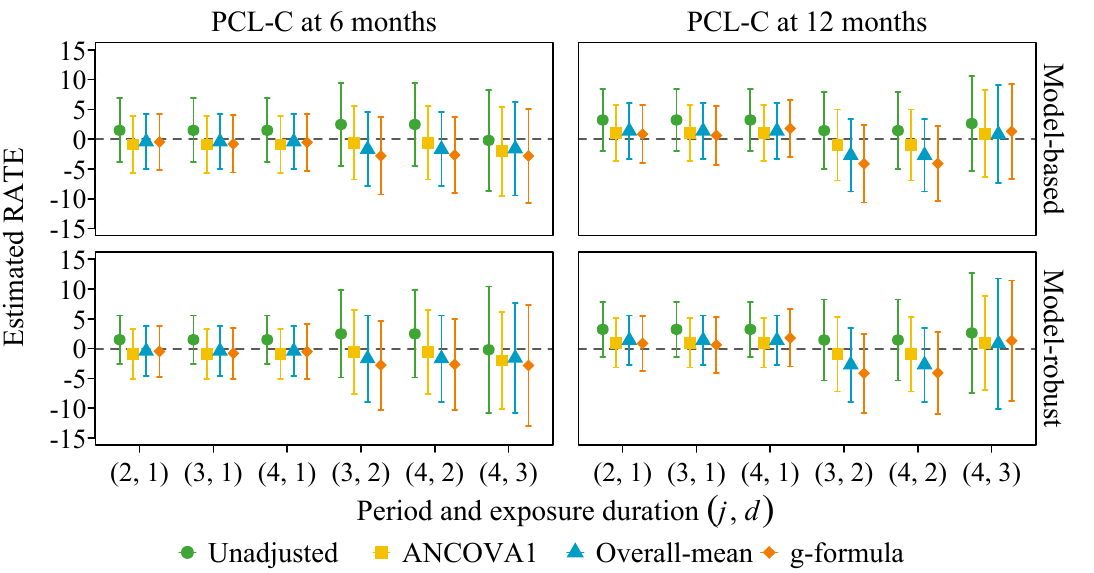}
        \caption{Estimated RATE from the unadjusted, ANCOVA1, overall-mean, and g-formula estimators at $(j,d)$ for the $6$- and $12$-month outcomes under the nested exchangeable working correlation structure. Error bars are 95\% confidence intervals from the model-based variance and the FG-corrected model-robust variance with the smoothed Dof.} \label{fig:primary}
    \end{center}
\end{figure}

We study the RATE at the six combinations of period and exposure duration using the four estimators in Table~\ref{tab:estimators}. Figure~\ref{fig:primary} presents the estimates and 95\% confidence intervals for the $6$- and $12$-month outcomes under the nested exchangeable correlation structure. Following Rubin's rules \citep{Rubin1987}, we combine the estimates and variances across the $50$ completed datasets for each outcome. For model-based and bootstrap inference, we set the complete-data Dof to $I-2$. Motivated by the coverage results in Section~\ref{sec:simulation}, we apply the FG correction to the model-robust variance estimator and average the smoothed Dof across imputations. Following Section~\ref{sec:missing_data}, we determine the $t$ critical values for each variance estimator using the small-sample adjustment of \citet{Barnard1999}.

In Figure~\ref{fig:primary}, the unadjusted estimates lie above the covariate-adjusted estimates at every combination of calendar period and exposure duration for all three outcomes, by an average of $2.67$ PCL-C points. For example, at $d=1$, the unadjusted analysis suggests that the $6$-month PCL-C score is $1.49$ points higher under collaborative care than under enhanced usual care, indicating that the intervention may have worsened PTSD symptoms. One possible explanation for this apparent harm is recruitment-induced selection bias. Because patients recruited under collaborative care had more severe PTSD symptoms at baseline, their follow-up scores could have been higher even in the absence of a treatment effect. After covariate adjustment, the estimates are closer to zero or even reverse this conclusion. In particular, the g-formula estimates suggest a potential benefit of longer exposure to collaborative care. The estimated RATE at $6$ months ranges from $-0.80$ to $-0.48$ points at $d=1$ and from $-2.83$ to $-2.66$ points at $d=2$ and $3$. At $12$ months, the estimated RATE is negative at $d=2$. Figures~S2 and~S3 of the Supplementary Material present the corresponding results under the simple and nested exchangeable correlation structures, respectively. All 95\% confidence intervals based on the model-based, model-robust, and cluster bootstrap variances include zero.

Using mixed-effects regression on the repeated PCL-C measures from baseline to $12$ months, \citet{TSOS_design} reported a significant symptom reduction of $2.57$ points at $6$ months but not at $3$ or $12$ months. This primary analysis targeted a constant treatment effect among all recruited patients, while the RATE is defined for the always-recruited stratum at each exposure duration. Despite these differences, both analyses suggest a potential benefit for the $6$-month outcome, although our confidence intervals include zero. Our analysis further suggests that this benefit may be greater at exposure durations two and three than at one, which could reflect the accumulation of intervention expertise over each center's intervention phase discussed in Section~\ref{sec:intro_one}.

The above analyses rely on the monotonicity and ignorable recruitment assumptions, which are not empirically verifiable based on the observed data. Next, we develop sensitivity analyses to evaluate the robustness of our findings when either assumption is violated.

\subsection{Sensitivity Analysis for Monotonicity Assumption}\label{sec:SA-Mono}

If Assumption~\ref{asp:monotonicity} does not hold, we cannot rule out the defiers, and the patients recruited under the reference history in period $j$ no longer all belong to the always-recruited stratum. Following \cite{Ding2017}, we consider the sensitivity function
\begin{align*}
    \Lambda(\overline{\bfz}_j, \overline{\bfz}_j^\prime, \bfx) = \frac{\bbP(S_{ijk}(\overline{\bfz}_j, \overline{\bfz}_j^\prime) = \texttt{de} \mid \bfX_{ijk} = \bfx)}{\bbP(S_{ijk}(\overline{\bfz}_j, \overline{\bfz}_j^\prime) = \texttt{ar} \mid \bfX_{ijk} = \bfx)},
\end{align*}
which represents the prevalence of the defiers relative to the always-recruited at covariate value $\bfx$. Setting $\Lambda(\overline{\bfz}_j, \overline{\bfz}_j^\prime, \bfx) = 0$ for all $\bfx$ recovers Assumption~\ref{asp:monotonicity}. 

\begin{theorem}\label{thm:identification_no_mono}
    Under Assumptions~\ref{asp:sutva}--\ref{asp:randomization} and~\ref{asp:positivity}, and Assumptions~S10 and~S12 of the Supplementary Material, for any pair of treatment histories $\overline{\bfz}_j, \overline{\bfz}_j^\prime \in \calZ_j$ with $\overline{\bfz}_j \succeq \overline{\bfz}_j^\prime$ and a given sensitivity function $\Lambda(\cdot)$, the RATE is point identified as
    \begin{align*}
        \textrm{RATE}\left(\overline{\bfz}_j, \overline{\bfz}_j^\prime\right)
        &= \resizebox{0.8\linewidth}{!}{$\dfrac{
        \int \bbE\left(Y_{ijk}^{\obs} \mid \bfX_{ijk} = \bfx, R_{ijk}^{\obs} = 1, \overline{\bfZ}_{ij} = \overline{\bfz}_j\right) \left\{1 + \Lambda\left(\overline{\bfz}_j, \overline{\bfz}_j^\prime, \bfx\right)\right\}^{-1} f\left(\bfx \mid R_{ijk}^{\obs} = 1, \overline{\bfZ}_{ij} = \overline{\bfz}_j^\prime\right) \rmd\bfx
        }{
        \int \left\{1 + \Lambda\left(\overline{\bfz}_j, \overline{\bfz}_j^\prime, \bfx\right)\right\}^{-1} f\left(\bfx \mid R_{ijk}^{\obs} = 1, \overline{\bfZ}_{ij} = \overline{\bfz}_j^\prime\right) \rmd\bfx
        }$} \displaybreak[0]\\
        &\quad - \resizebox{0.79\linewidth}{!}{$\dfrac{
        \int \bbE\left(Y_{ijk}^{\obs} \mid \bfX_{ijk} = \bfx, R_{ijk}^{\obs} = 1, \overline{\bfZ}_{ij} = \overline{\bfz}_j^\prime\right) \left\{1 + \Lambda\left(\overline{\bfz}_j, \overline{\bfz}_j^\prime, \bfx\right)\right\}^{-1} f\left(\bfx \mid R_{ijk}^{\obs} = 1, \overline{\bfZ}_{ij} = \overline{\bfz}_j^\prime\right) \rmd\bfx
        }{
        \int \left\{1 + \Lambda\left(\overline{\bfz}_j, \overline{\bfz}_j^\prime, \bfx\right)\right\}^{-1} f\left(\bfx \mid R_{ijk}^{\obs} = 1, \overline{\bfZ}_{ij} = \overline{\bfz}_j^\prime\right) \rmd\bfx
        },$}
    \end{align*}
    where $f(\bfx \mid \cdot)$ denotes the conditional density of $\bfX_{ijk}$.
\end{theorem}

Theorem~\ref{thm:identification_no_mono} shows that the RATE remains identified when the sensitivity function is known (see Theorem~S2 of the Supplementary Material for the proof). The first and second terms identify the mean potential outcomes among the always-recruited under the treated and reference histories, respectively. The g-formula estimator is then obtained by replacing $\overline{\bfX}_{0j}$ in \eqref{eq:gformula_est} with
\begin{align*}
    \overline{\bfX}_{0j}^\Lambda = \frac{\sum_{i=1}^{I} \sum_{k=1}^{N_{ij}} \bbone(\overline{\bfZ}_{ij} = \overline{\bfz}_j^\prime) R_{ijk}^{\obs} \{1 + \Lambda(\overline{\bfz}_j, \overline{\bfz}_j^\prime, \bfX_{ijk})\}^{-1} \bfX_{ijk}}{\sum_{i=1}^{I} \sum_{k=1}^{N_{ij}} \bbone(\overline{\bfZ}_{ij} = \overline{\bfz}_j^\prime) R_{ijk}^{\obs} \{1 + \Lambda(\overline{\bfz}_j, \overline{\bfz}_j^\prime, \bfX_{ijk})\}^{-1}}.
\end{align*}
This assigns smaller weights to covariate values where defiers are more prevalent relative to the always-recruited. When $\Lambda(\overline{\bfz}_j,\overline{\bfz}_j^\prime,\bfx)$ does not depend on $\bfx$, all recruited patients under the reference history receive the same weight, which cancels between the numerator and denominator. Hence, $\overline{\bfX}_{0j}^\Lambda=\overline{\bfX}_{0j}$, and the estimator reduces to the g-formula estimator in \eqref{eq:gformula_est} (see Proposition~S3 of the Supplementary Material for the proof). Intuitively, defiers and the always-recruited in this case have the same covariate distribution, regardless of their relative prevalence. Therefore, patients recruited under the reference history remain a valid sample for standardization. Because violations of monotonicity can introduce bias only when the covariate distributions of the two strata are different, we focus on covariate-dependent sensitivity functions.

We investigate the sensitivity of the RATE estimates in \tsos{} to violations of Assumption~\ref{asp:monotonicity}. We consider four subgroups in turn, setting the sensitivity function to $\lambda$ within each subgroup and to $0$ elsewhere. Specifically, we consider female patients, patients with a PTSD diagnosis at the index admission, those at or above the median age, and those at or above the median baseline PCL-C score. Both medians are calculated among patients recruited under the reference history in period $j$. For example, setting $\lambda=1$ for the baseline PCL-C score implies that defiers and the always-recruited are equally prevalent among patients with scores at or above this median. We vary $\lambda$ over $\{0, 0.2, 0.5, 1, 2\}$ and, for each $\lambda$, also obtain the lower and upper bounds of the RATE estimate over all sensitivity functions taking values between $0$ and $\lambda$ (see Algorithm~S1 of the Supplementary Material for details). We perform these calculations in each of the $50$ completed datasets for each outcome and average the covariate-specific estimates and the two bounds separately across imputations.

In Figure~S4 of the Supplementary Material, we present the four covariate-specific curves and the bounds at the six combinations of calendar period and exposure duration for all three outcomes. The covariate-specific estimates deviate from those under monotonicity by at most $2.35$ PCL-C points. At $\lambda=2$, the difference between the upper and lower bounds averages $3.56$ points and reaches a maximum of $6.37$ points. Of particular interest, the upper bound remains below zero for both the $6$- and $12$-month outcomes at $(j,d)=(3,2)$ and $(4,2)$, even at $\lambda=2$. Thus, the potential benefit suggested by the negative RATE estimates at exposure duration two is robust to all sensitivity functions bounded by $\lambda=2$.

\subsection{Sensitivity Analysis for Ignorable Recruitment}\label{sec:SA-IR}

If Assumption~\ref{asp:ignorable_recruit_obs} does not hold, the RATE is generally no longer point identified. This may occur when unmeasured variables affect both recruitment and the potential outcome under the treated history. To assess sensitivity to such violations, we assume that conditioning on a latent variable $U_{ijk}$ in addition to $\bfX_{ijk}$ and the cluster's treatment history restores ignorable recruitment. Motivated by the Rosenbaum bounds framework \citep{Rosenbaum2002}, we consider the ratio of recruitment probabilities under the treated and reference histories,
\begin{align*}
    \delta^\ast(\bfx, u, \overline{\bfz}_j, \overline{\bfz}_j^\prime) = \frac{\bbP(R_{ijk}^{\obs} = 1 \mid \bfX_{ijk} = \bfx, U_{ijk} = u, \overline{\bfZ}_{ij} = \overline{\bfz}_j)}{\bbP(R_{ijk}^{\obs} = 1 \mid \bfX_{ijk} = \bfx, U_{ijk} = u, \overline{\bfZ}_{ij} = \overline{\bfz}_j^\prime)},
\end{align*}
and let $\delta(\bfx, \overline{\bfz}_j, \overline{\bfz}_j^\prime)$ denote the corresponding ratio without conditioning on $U_{ijk}$. We use a sensitivity parameter $\Gamma \geq 1$ to bound how much the two ratios can differ. Specifically, we assume that $\Gamma^{-1} \leq \delta(\bfx, \overline{\bfz}_j, \overline{\bfz}_j^\prime)/\delta^\ast(\bfx, u, \overline{\bfz}_j, \overline{\bfz}_j^\prime) \leq \Gamma$ for all $(\bfx, u)$. When $\Gamma = 1$, the two ratios coincide, recovering the identification result in Theorem~\ref{thm:identification_ir}. In Theorem~S4 of the Supplementary Material, we derive bounds on the RATE. To estimate these bounds, we modify the g-formula estimator in~\eqref{eq:gformula_est} by reweighting only the conditional outcome distribution among patients recruited under the treated history. We assign weight $\Gamma$ to outcomes above the conditional $\Gamma/(1+\Gamma)$ quantile for the upper bound and to outcomes at or below the conditional $1/(1+\Gamma)$ quantile for the lower bound. In both cases, the remaining outcomes receive weight $\Gamma^{-1}$. Under a Gaussian outcome model, the estimated bounds reduce to the following expressions (Corollary~S1 of the Supplementary Material):
\begin{align*}
    \widehat{\textrm{RATE}}(\overline{\bfe}_{j-d+1:j}, \overline{\bm{0}}_j) \pm \widehat\sigma_Y \kappa(\Gamma),
\end{align*}
where $\widehat{\textrm{RATE}}(\overline{\bfe}_{j-d+1:j}, \overline{\bm{0}}_j)$ is the g-formula estimate in~\eqref{eq:gformula_est}, and $\widehat\sigma_Y$ is the estimated conditional standard deviation of the outcome from the fitted ANCOVA2 model. Here, $\kappa(\Gamma) = (\Gamma - \Gamma^{-1}) \phi\{\Phi^{-1}(\Gamma/(1+\Gamma))\}$, with $\phi$ and $\Phi$ denoting the standard normal density and distribution functions, respectively. We define the tipping point $\Gamma^\ast$ as the smallest value of $\Gamma \geq 1$ when the estimated bounds include zero.

\begin{figure}[t]
    \begin{center}
        \includegraphics[width=\textwidth]{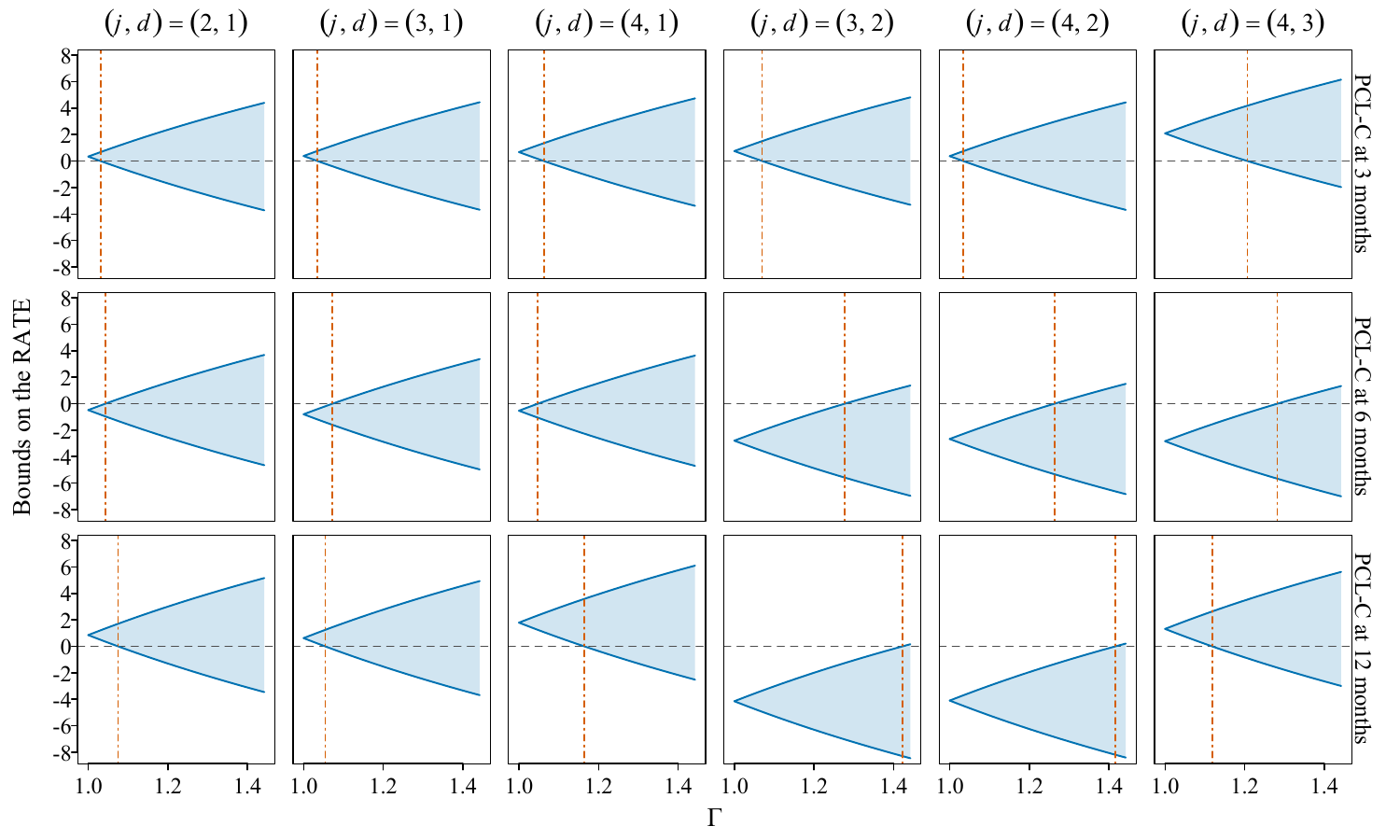}
        \caption{Sensitivity of the RATE estimates to violations of ignorable recruitment under the nested exchangeable correlation structure. The shaded band represents the estimated bounds on the RATE as a function of $\Gamma$. The dotted line marks the tipping point $\Gamma^\ast$ at which the bounds first include zero.}\label{fig:gamma}
    \end{center}
\end{figure}

We assess the sensitivity of the RATE estimates in \tsos{} to violations of Assumption~\ref{asp:ignorable_recruit_obs} by varying $\Gamma$ from $1.0$ to $1.4$. For each outcome, we average the lower and upper bounds separately across the $50$ imputations before determining the tipping points. The average $\widehat\sigma_Y$ ranges from $13.94$ to $14.79$ PCL-C points across the three outcomes. In Figure~\ref{fig:gamma}, we present the estimated bounds and the tipping points at the six combinations of period and exposure duration for all three outcomes. Overall, the tipping points range from $1.03$ to $1.42$. For RATE estimates close to zero, even a small departure from ignorable recruitment can lead to bounds that include zero, so a tipping point close to $1$ is expected. Of particular interest, the five estimates suggesting a potential benefit under longer exposure in Section~\ref{sec:result_rate} have the largest tipping points ($1.26$ to $1.42$ for the $6$- and $12$-month outcomes at exposure duration two and $1.28$ for the $6$-month outcome at exposure duration three). Explaining away any of these five point estimates would require an unmeasured variable that, after adjustment for the measured covariates, increases the relative probability of recruitment under the treated versus the reference history by at least $26\%$.

\section{Discussion}

We provide a principal stratification framework for the identification and estimation of the RATE in SW-CRTs with post-randomization recruitment. By indexing the principal strata and causal estimands by the pair of treatment histories being compared, we allow the treatment effect to vary with exposure duration. Under monotonicity and ignorable recruitment, we point identify the RATE by standardizing the conditional mean outcome under the treated history to the covariate distribution of patients recruited under the reference history in the same period and subtracting their observed mean outcome. We develop a g-formula estimator based on mixed-model ANCOVA and a model-robust variance estimator that accounts for the sampling variability of both the estimated regression coefficients and the sample covariate mean under the reference history. Our simulation study shows that only the g-formula estimator has negligible bias when recruitment depends on treatment and the treatment effect varies with the covariates. In this setting, treating the sample covariate mean as fixed leads to substantial undercoverage. When the data are complete, both the FG and MD corrections to the model-robust variance achieve nominal coverage with smoothed Dof. When the data are missing at random, we use multiple imputation for the outcome, a baseline covariate, or both. In all three settings, coverage with smoothed Dof is close to the nominal level with FG and slightly above it with MD.

We apply our proposed methods to \tsos{}, where the unadjusted analysis suggests that the intervention may have worsened PTSD symptoms. After accounting for recruitment-induced selection bias, the g-formula estimates suggest a potential benefit among the always-recruited at longer exposure durations. This pattern may partly reflect the accumulation of intervention expertise over time at each trauma center. The potential benefit at exposure duration two for the $6$- and $12$-month outcomes is also the most robust finding in our sensitivity analyses. When we relax monotonicity, the upper bounds on the corresponding RATE estimates remain below zero for all values of $\lambda$ under consideration. These estimates also have the largest tipping points for violations of ignorable recruitment. To facilitate implementation, we provide the \texttt{SWCRTRecruit} R package with a concise vignette.%, available at \url{https://github.com/TBD}.

An important direction for future research is to develop randomization-based inference for the RATE. In particular, because our estimands are indexed by pairs of treatment histories, testing whether principal causal effects vary with exposure duration is of substantive interest in SW-CRTs. Building on the conditional randomization tests for lagged treatment effects developed by \cite{Zhang2025}, such an extension would require addressing the additional challenge of latent principal stratum membership.

% \section{Disclosure statement}\label{disclosure-statement}

% The authors declare no conflicts of interest.

\section{Data Availability Statement}\label{data-availability-statement}
The participants in this study did not provide written consent for public sharing of their data. Given the sensitive nature of the research, supporting data are not publicly available.

% Deidentified data have been made available at the following URL: XX.

% \phantomsection\label{supplementary-material}
% \bigskip

% \begin{center}

% {\large\bf SUPPLEMENTARY MATERIAL}

% \end{center}

% \begin{description}
% \item[Title:]
% Brief description. (file type)
% \item[R-package for MYNEW routine:]
% R-package MYNEW containing code to perform the diagnostic methods
% described in the article. The package also contains all datasets used as
% examples in the article. (GNU zipped tar file)
% \item[HIV data set:]
% Data set used in the illustration of MYNEW method in
% Section~\ref{sec-verify} (.txt file).
% \end{description}

% \section{BibTeX}\label{bibtex}

% We encourage you to use BibTeX. If you have, please feel free to use the
% package natbib with any bibliography style you're comfortable with. The
% .bst file agsm has been included here for your convenience. 

\bibliography{reference}

\end{document}

{
  \title{\bf Supplementary Materials for \\ ``Addressing Selection Bias in Stepped Wedge Designs: Application to a Pragmatic Trial for Managing Posttraumatic Stress Disorder''}
  \author{Hao Wang, Laura Forastiere, Bhramar Mukherjee,\\ Douglas F. Zatzick, Patrick Heagerty, and Fan Li$^\ast$ \\
  ${}^\ast$fan.f.li@yale.edu}
  \date{}
  \maketitle
}

In Section~\ref{sec:assumptions}, we summarize the assumptions and their relationships. In Section~\ref{app:rate_reduction}, we establish the equivalence of the cluster-average and individual-level RATE. In Section~\ref{sec:identification_ir}, we show that the RATE is identified under monotonicity and ignorable recruitment. In Section~\ref{sec:sensitivity_monotonicity}, we identify the RATE without monotonicity. In Section~\ref{sec:asymptotic_theory}, we provide the regularity conditions, the proof of Theorem~2 in the main paper, and the small-sample corrections. In Section~\ref{sec:sa_gamma}, we examine sensitivity to violations of ignorable recruitment. In Section~\ref{sec:supp_simulation}, we describe the simulation setup and the multiple imputation procedure used in the simulation study and the data application. In Section~\ref{sec:additional}, we provide additional figures and tables.

\section{Assumptions and Their Relationships} \label{sec:assumptions}

\subsection{Complete List of Assumptions} \label{subsec:assumption_list}

For ease of reference, we collect all the assumptions.

\begin{assumption}[Cluster-level SUTVA]\label{asp:sutva}
    For any two treatment matrices $\overline{\bfZ}$ and $\overline{\bfZ}^{*}$, if $\overline{\bfZ}_{iJ} = \overline{\bfZ}_{iJ}^{*}$, then $R_{ijk}(\overline{\bfZ}) = R_{ijk}(\overline{\bfZ}^{*})$ and $Y_{ijk}(\overline{\bfZ}) = Y_{ijk}(\overline{\bfZ}^{*})$ for all $j \in [J]$ and $k \in [N_{ij}]$.
\end{assumption}

\begin{assumption}[No anticipation]\label{asp:no_anticipation}
    For any period $j \in [J]$ and any two treatment sequences $\overline{\bfz}_J, \overline{\bfz}_J^{*} \in \calZ_J$, if $\overline{\bfz}_j = \overline{\bfz}_j^{*}$, then $R_{ijk}(\overline{\bfz}_J) = R_{ijk}(\overline{\bfz}_J^{*})$ and $Y_{ijk}(\overline{\bfz}_J) = Y_{ijk}(\overline{\bfz}_J^{*})$ for all $k \in [N_{ij}]$.
\end{assumption}

\begin{assumption}[Consistency]\label{asp:consistency}
    For any period $j \in [J]$, any $\overline{\bfz}_j \in \calZ_j$, and any $k \in [N_{ij}]$, $R_{ijk}(\overline{\bfz}_j) = R_{ijk}^{\obs}$ if $\overline{\bfZ}_{ij} = \overline{\bfz}_j$, and $Y_{ijk}(\overline{\bfz}_j) = Y_{ijk}^{\obs}$ if $\overline{\bfZ}_{ij} = \overline{\bfz}_j$ and $R_{ijk}^{\obs} = 1$.
\end{assumption}

\begin{assumption}[Super-population sampling]\label{asp:superpop}
    Let $\overline{\bfW}_i = \{Y_{ijk}(\overline{\bfz}_j), R_{ijk}(\overline{\bfz}_j), \bfX_{ijk}, Z_{ij}, N_{ij} : j \in [J], k \in [N_{ij}], \overline{\bfz}_j \in \calZ_j\}$ denote the complete-data object for cluster $i$. It is assumed that $\{\overline{\bfW}_1, \ldots, \overline{\bfW}_I\}$ are independent and identically distributed draws from a super-population distribution $\calP$ with finite second moments. Further, within each cluster $i$ and period $j$, the individual-level data vectors $\{Y_{ijk}(\overline{\bfz}_j), R_{ijk}(\overline{\bfz}_j), \bfX_{ijk} : \overline{\bfz}_j \in \calZ_j\}$ for $k \in [N_{ij}]$ are identically distributed given the source population size $N_{ij}$. Finally, for each period $j\in[J]$ and treatment history $\overline{\bfz}_j\in\calZ_j$, assume that $N_{ij}\perp\{\bfX_{ijk},Y_{ijk}(\overline{\bfz}_j)\}\mid R_{ijk}(\overline{\bfz}_j)=1$.
\end{assumption}

\begin{assumption}[Staggered randomization]\label{asp:randomization}
    The treatment indicators satisfy $Z_{ij} \geq Z_{i,j-1}$ for all $i \in [I]$ and $j \in \{2, \ldots, J\}$. Further, $\{Z_{ij} : j \in [J]\}$ is independent of all other random variables in $\overline{\bfW}_i$, and $\bbP(\overline{\bfZ}_{iJ} = \overline{\bfz}_J) = \pi(\overline{\bfz}_J) \in (0,1)$ for each $\overline{\bfz}_J \in \calZ_J$, with $\sum_{\overline{\bfz}_J \in \calZ_J} \pi(\overline{\bfz}_J) = 1$.
\end{assumption}

\begin{assumption}[Monotonicity]\label{asp:monotonicity}
    For any period $j \in [J]$, any two treatment histories $\overline{\bfz}_j, \overline{\bfz}_j^\prime \in \calZ_j$ with $\overline{\bfz}_j \succeq \overline{\bfz}_j^\prime$, and any $k \in [N_{ij}]$, $R_{ijk}(\overline{\bfz}_j) \geq R_{ijk}(\overline{\bfz}_j^\prime)$.
\end{assumption}

\begin{assumption}[Ignorable recruitment]\label{asp:ignorable_recruit_obs}
    For any period $j \in [J]$ and any two treatment histories $\overline{\bfz}_j, \overline{\bfz}_j^\prime \in \calZ_j$ with $\overline{\bfz}_j \succeq \overline{\bfz}_j^\prime$, $\bbP(R_{ijk}^{\obs} = 1 \mid Y_{ijk}(\overline{\bfz}_j), \bfX_{ijk}, \overline{\bfZ}_{ij}) = \bbP(R_{ijk}^{\obs} = 1 \mid \bfX_{ijk}, \overline{\bfZ}_{ij})$, where $\overline{\bfZ}_{ij} \in \{\overline{\bfz}_j, \overline{\bfz}_j^\prime\}$.
\end{assumption}

\begin{assumption}[Principal ignorability]\label{asp:principal_ignorability}
    For any period $j \in [J]$ and any two treatment histories $\overline{\bfz}_j, \overline{\bfz}_j^\prime \in \calZ_j$ with $\overline{\bfz}_j \succeq \overline{\bfz}_j^\prime$, $S_{ijk}(\overline{\bfz}_j, \overline{\bfz}_j^\prime) \perp \{Y_{ijk}(\overline{\bfz}_j), Y_{ijk}(\overline{\bfz}_j^\prime)\} \mid \bfX_{ijk}$.
\end{assumption}

\begin{assumption}[Conditional mean ignorability]\label{asp:cond_mean_ignorability}
    For any period $j \in [J]$ and any two treatment histories $\overline{\bfz}_j, \overline{\bfz}_j^\prime \in \calZ_j$ with $\overline{\bfz}_j \succeq \overline{\bfz}_j^\prime$,
    \begin{align*}
        \bbE\{Y_{ijk}(\overline{\bfz}_j) \mid \bfX_{ijk}, S_{ijk}(\overline{\bfz}_j, \overline{\bfz}_j^\prime) = \texttt{ar}\}
        = \bbE\{Y_{ijk}(\overline{\bfz}_j) \mid \bfX_{ijk}, S_{ijk}(\overline{\bfz}_j, \overline{\bfz}_j^\prime) = \texttt{co}\}.
    \end{align*}
\end{assumption}

\begin{assumption}[Conditional mean ignorability without monotonicity]\label{asp:cond_mean_ignorability_sens}
    For any period $j \in [J]$ and any two treatment histories $\overline{\bfz}_j, \overline{\bfz}_j^\prime \in \calZ_j$ with $\overline{\bfz}_j \succeq \overline{\bfz}_j^\prime$,
    \begin{align*}
        \bbE\{Y_{ijk}(\overline{\bfz}_j) \mid \bfX_{ijk}, S_{ijk}(\overline{\bfz}_j, \overline{\bfz}_j^\prime) = \texttt{ar}\}
        &= \bbE\{Y_{ijk}(\overline{\bfz}_j) \mid \bfX_{ijk}, S_{ijk}(\overline{\bfz}_j, \overline{\bfz}_j^\prime) = \texttt{co}\}, \\
        \bbE\{Y_{ijk}(\overline{\bfz}_j^\prime) \mid \bfX_{ijk}, S_{ijk}(\overline{\bfz}_j, \overline{\bfz}_j^\prime) = \texttt{ar}\}
        &= \bbE\{Y_{ijk}(\overline{\bfz}_j^\prime) \mid \bfX_{ijk}, S_{ijk}(\overline{\bfz}_j, \overline{\bfz}_j^\prime) = \texttt{de}\}.
    \end{align*}
\end{assumption}

\begin{assumption}[Recruitment positivity]\label{asp:positivity}
    For any period $j \in [J]$ and any two treatment histories $\overline{\bfz}_j, \overline{\bfz}_j^\prime \in \calZ_j$ with $\overline{\bfz}_j \succeq \overline{\bfz}_j^\prime$, $\bbP(R_{ijk}^{\obs} = 1 \mid \overline{\bfZ}_{ij} = \overline{\bfz}, \bfX_{ijk} = \bfx) > 0$ for all $\overline{\bfz} \in \{\overline{\bfz}_j, \overline{\bfz}_j^\prime\}$ and all $\bfx$ in the support of $\bfX_{ijk}$.
\end{assumption}

\begin{assumption}[Sensitivity function]\label{asp:sensitivity}
    For any period $j \in [J]$ and any two treatment histories $\overline{\bfz}_j, \overline{\bfz}_j^\prime \in \calZ_j$ with $\overline{\bfz}_j \succeq \overline{\bfz}_j^\prime$, assume that $\bbP\{S_{ijk}(\overline{\bfz}_j, \overline{\bfz}_j^\prime) = \texttt{ar} \mid \bfX_{ijk}\} > 0$ almost surely. The sensitivity function is defined as
    \begin{align*}
        \Lambda(\overline{\bfz}_j, \overline{\bfz}_j^\prime, \bfx) = \frac{\bbP\{S_{ijk}(\overline{\bfz}_j, \overline{\bfz}_j^\prime) = \texttt{de} \mid \bfX_{ijk} = \bfx\}}{\bbP\{S_{ijk}(\overline{\bfz}_j, \overline{\bfz}_j^\prime) = \texttt{ar} \mid \bfX_{ijk} = \bfx\}},
    \end{align*}
    which measures the relative prevalence of defiers to always-recruited individuals at each covariate value $\bfx$.
\end{assumption}

\subsection{Relationships Among the Ignorability Assumptions} \label{subsec:ignorability_relations}

\begin{proposition} \label{prop:ignorability_relations}
    Under Assumptions~\ref{asp:sutva}--\ref{asp:monotonicity} and \ref{asp:positivity}, Assumption~\ref{asp:principal_ignorability} implies Assumption~\ref{asp:ignorable_recruit_obs}, which in turn implies Assumption~\ref{asp:cond_mean_ignorability}.
\end{proposition}

\begin{proof}
Fix a period $j \in [J]$ and two treatment histories $\overline{\bfz}_j, \overline{\bfz}_j^\prime \in \calZ_j$ with $\overline{\bfz}_j \succeq \overline{\bfz}_j^\prime$. All conditional statements below are understood for almost every $\bfx$ under the distribution of $\bfX_{ijk}$.

First, suppose Assumption~\ref{asp:principal_ignorability} holds. For any $\overline{\bfz}_j^\ast \in \{\overline{\bfz}_j, \overline{\bfz}_j^\prime\}$, $R_{ijk}(\overline{\bfz}_j^\ast)$ is a component of $S_{ijk}(\overline{\bfz}_j, \overline{\bfz}_j^\prime)$. Hence, principal ignorability implies $R_{ijk}(\overline{\bfz}_j^\ast) \perp Y_{ijk}(\overline{\bfz}_j) \mid \bfX_{ijk}$, and
\begin{align*}
    \bbP(R_{ijk}^{\obs} = 1 \mid Y_{ijk}(\overline{\bfz}_j), \bfX_{ijk} = \bfx, \overline{\bfZ}_{ij} = \overline{\bfz}_j^\ast)
    &= \bbP(R_{ijk}(\overline{\bfz}_j^\ast) = 1 \mid Y_{ijk}(\overline{\bfz}_j), \bfX_{ijk} = \bfx, \overline{\bfZ}_{ij} = \overline{\bfz}_j^\ast)
        \tag{Assumption~\ref{asp:consistency}} \displaybreak[0]\\
    &= \bbP(R_{ijk}(\overline{\bfz}_j^\ast) = 1 \mid Y_{ijk}(\overline{\bfz}_j), \bfX_{ijk} = \bfx)
        \tag{Assumption~\ref{asp:randomization}} \displaybreak[0]\\
    &= \bbP(R_{ijk}(\overline{\bfz}_j^\ast) = 1 \mid \bfX_{ijk} = \bfx)
        \tag{Assumption~\ref{asp:principal_ignorability}} \displaybreak[0]\\
    &= \bbP(R_{ijk}(\overline{\bfz}_j^\ast) = 1 \mid \bfX_{ijk} = \bfx, \overline{\bfZ}_{ij} = \overline{\bfz}_j^\ast)
        \tag{Assumption~\ref{asp:randomization}} \displaybreak[0]\\
    &= \bbP(R_{ijk}^{\obs} = 1 \mid \bfX_{ijk} = \bfx, \overline{\bfZ}_{ij} = \overline{\bfz}_j^\ast).
        \tag{Assumption~\ref{asp:consistency}}
\end{align*}
This proves Assumption~\ref{asp:ignorable_recruit_obs}.

Next, suppose Assumption~\ref{asp:ignorable_recruit_obs} holds. For any $\overline{\bfz}_j^\ast \in \{\overline{\bfz}_j, \overline{\bfz}_j^\prime\}$,
\begin{align*}
    \bbP(R_{ijk}(\overline{\bfz}_j^\ast) = 1 \mid Y_{ijk}(\overline{\bfz}_j), \bfX_{ijk} = \bfx)
    &= \bbP(R_{ijk}(\overline{\bfz}_j^\ast) = 1 \mid Y_{ijk}(\overline{\bfz}_j), \bfX_{ijk} = \bfx, \overline{\bfZ}_{ij} = \overline{\bfz}_j^\ast)
        \tag{Assumption~\ref{asp:randomization}} \displaybreak[0]\\
    &= \bbP(R_{ijk}^{\obs} = 1 \mid Y_{ijk}(\overline{\bfz}_j), \bfX_{ijk} = \bfx, \overline{\bfZ}_{ij} = \overline{\bfz}_j^\ast)
        \tag{Assumption~\ref{asp:consistency}} \displaybreak[0]\\
    &= \bbP(R_{ijk}^{\obs} = 1 \mid \bfX_{ijk} = \bfx, \overline{\bfZ}_{ij} = \overline{\bfz}_j^\ast)
        \tag{Assumption~\ref{asp:ignorable_recruit_obs}} \displaybreak[0]\\
    &= \bbP(R_{ijk}(\overline{\bfz}_j^\ast) = 1 \mid \bfX_{ijk} = \bfx, \overline{\bfZ}_{ij} = \overline{\bfz}_j^\ast)
        \tag{Assumption~\ref{asp:consistency}} \displaybreak[0]\\
    &= \bbP(R_{ijk}(\overline{\bfz}_j^\ast) = 1 \mid \bfX_{ijk} = \bfx),
        \tag{Assumption~\ref{asp:randomization}}
\end{align*}
which implies that
\begin{align*}
    R_{ijk}(\overline{\bfz}_j) &\perp Y_{ijk}(\overline{\bfz}_j) \mid \bfX_{ijk}, \displaybreak[0]\\
    R_{ijk}(\overline{\bfz}_j^\prime) &\perp Y_{ijk}(\overline{\bfz}_j) \mid \bfX_{ijk}.
\end{align*}
If $\bbP\{S_{ijk}(\overline{\bfz}_j, \overline{\bfz}_j^\prime) = \texttt{co} \mid \bfX_{ijk} = \bfx\} = 0$, Assumption~\ref{asp:cond_mean_ignorability} imposes no restriction at $\bfx$. We therefore consider covariate values for which this probability is positive. Monotonicity and recruitment positivity also give $\bbP\{S_{ijk}(\overline{\bfz}_j, \overline{\bfz}_j^\prime) = \texttt{ar} \mid \bfX_{ijk} = \bfx\} = \bbP\{R_{ijk}(\overline{\bfz}_j^\prime) = 1 \mid \bfX_{ijk} = \bfx\} > 0$. For such $\bfx$, we have
\begin{align*}
    \bbE\{Y_{ijk}(\overline{\bfz}_j) \mid \bfX_{ijk} = \bfx, S_{ijk}(\overline{\bfz}_j, \overline{\bfz}_j^\prime) = \texttt{ar}\}
    &= \bbE\{Y_{ijk}(\overline{\bfz}_j) \mid \bfX_{ijk} = \bfx, R_{ijk}(\overline{\bfz}_j^\prime) = 1\}
        \tag{Assumption~\ref{asp:monotonicity}} \displaybreak[0]\\
    &= \bbE\{Y_{ijk}(\overline{\bfz}_j) \mid \bfX_{ijk} = \bfx\}.
        \tag{$R_{ijk}(\overline{\bfz}_j^\prime) \perp Y_{ijk}(\overline{\bfz}_j) \mid \bfX_{ijk}$}
\end{align*}
Furthermore,
\begin{align*}
    \bbE\{Y_{ijk}(\overline{\bfz}_j) \mid \bfX_{ijk} = \bfx\}
    &= \bbE\{Y_{ijk}(\overline{\bfz}_j) \mid \bfX_{ijk} = \bfx, R_{ijk}(\overline{\bfz}_j) = 1\}
        \tag{$R_{ijk}(\overline{\bfz}_j) \perp Y_{ijk}(\overline{\bfz}_j) \mid \bfX_{ijk}$} \displaybreak[0]\\
    &= \bbP\{S_{ijk}(\overline{\bfz}_j, \overline{\bfz}_j^\prime) = \texttt{ar} \mid \bfX_{ijk} = \bfx, R_{ijk}(\overline{\bfz}_j) = 1\} \bbE\{Y_{ijk}(\overline{\bfz}_j) \mid \bfX_{ijk} = \bfx, S_{ijk}(\overline{\bfz}_j, \overline{\bfz}_j^\prime) = \texttt{ar}\} \displaybreak[0]\\
    &\quad + \bbP\{S_{ijk}(\overline{\bfz}_j, \overline{\bfz}_j^\prime) = \texttt{co} \mid \bfX_{ijk} = \bfx, R_{ijk}(\overline{\bfz}_j) = 1\} \bbE\{Y_{ijk}(\overline{\bfz}_j) \mid \bfX_{ijk} = \bfx, S_{ijk}(\overline{\bfz}_j, \overline{\bfz}_j^\prime) = \texttt{co}\},
        \tag{Law of total expectation}
\end{align*}
where the two conditional probabilities are well-defined by Assumption~\ref{asp:positivity} and sum to one, and the exclusion of the defier and never-recruited strata follows from Assumption~\ref{asp:monotonicity} and the conditioning on $R_{ijk}(\overline{\bfz}_j) = 1$, respectively. Thus,
\begin{align*}
    &\quad \bbP\{S_{ijk}(\overline{\bfz}_j, \overline{\bfz}_j^\prime) = \texttt{co} \mid \bfX_{ijk} = \bfx, R_{ijk}(\overline{\bfz}_j) = 1\} \bbE\{Y_{ijk}(\overline{\bfz}_j) \mid \bfX_{ijk} = \bfx, S_{ijk}(\overline{\bfz}_j, \overline{\bfz}_j^\prime) = \texttt{ar}\} \displaybreak[0]\\
    &= \bbP\{S_{ijk}(\overline{\bfz}_j, \overline{\bfz}_j^\prime) = \texttt{co} \mid \bfX_{ijk} = \bfx, R_{ijk}(\overline{\bfz}_j) = 1\} \bbE\{Y_{ijk}(\overline{\bfz}_j) \mid \bfX_{ijk} = \bfx, S_{ijk}(\overline{\bfz}_j, \overline{\bfz}_j^\prime) = \texttt{co}\}.
\end{align*}
Since $\bbP\{S_{ijk}(\overline{\bfz}_j, \overline{\bfz}_j^\prime) = \texttt{co} \mid \bfX_{ijk} = \bfx, R_{ijk}(\overline{\bfz}_j) = 1\} > 0$, dividing both sides by this common positive factor yields
\begin{align*}
    \bbE\{Y_{ijk}(\overline{\bfz}_j) \mid \bfX_{ijk} = \bfx, S_{ijk}(\overline{\bfz}_j, \overline{\bfz}_j^\prime) = \texttt{ar}\}
    = \bbE\{Y_{ijk}(\overline{\bfz}_j) \mid \bfX_{ijk} = \bfx, S_{ijk}(\overline{\bfz}_j, \overline{\bfz}_j^\prime) = \texttt{co}\},
\end{align*}
which is Assumption~\ref{asp:cond_mean_ignorability}.
\end{proof}

\section{Equivalence of the Cluster-Average and Individual-Level RATE}\label{app:rate_reduction}

Proposition~\ref{prop:ca_equivalence} demonstrates that the RATE defined in the main article can equivalently be expressed as a ratio of cluster-averaged quantities under the super-population sampling framework (Assumption~\ref{asp:superpop}). For a fixed period $j$, the individual-level probability distribution is induced by first drawing a cluster from the super-population and then selecting an individual uniformly from its period-$j$ source population.

\begin{proposition}\label{prop:ca_equivalence}
Under Assumption~\ref{asp:superpop}, for any $j \in [J]$, any two treatment histories $\overline{\bfz}_j, \overline{\bfz}_j^\prime \in \calZ_j$ with $\overline{\bfz}_j \succeq \overline{\bfz}_j^\prime$, and any $u \in \{\texttt{ar},\texttt{co},\texttt{de},\texttt{nr}\}$ satisfying $\bbP\{S_{ijk}(\overline{\bfz}_j, \overline{\bfz}_j^\prime) = u\} > 0$,
\begin{align*}
    \frac{\bbE\left[\frac{1}{N_{ij}}\sum_{k=1}^{N_{ij}} \bbone(S_{ijk}(\overline{\bfz}_j, \overline{\bfz}_j^\prime) = u) \{Y_{ijk}(\overline{\bfz}_j) - Y_{ijk}(\overline{\bfz}_j^\prime)\}\right]}{\bbE\left\{\frac{1}{N_{ij}}\sum_{k=1}^{N_{ij}} \bbone(S_{ijk}(\overline{\bfz}_j, \overline{\bfz}_j^\prime) = u)\right\}} = \bbE\{Y_{ijk}(\overline{\bfz}_j) - Y_{ijk}(\overline{\bfz}_j^\prime) \mid S_{ijk}(\overline{\bfz}_j, \overline{\bfz}_j^\prime) = u\}.
\end{align*}
\end{proposition}

\begin{proof}
The cluster-average causal effect for stratum $u$ in period $j$ is defined as
\begin{align*}
    \frac{\bbE\left[\frac{1}{N_{ij}}\sum_{k=1}^{N_{ij}} \bbone(S_{ijk}(\overline{\bfz}_j, \overline{\bfz}_j^\prime) = u) \{Y_{ijk}(\overline{\bfz}_j) - Y_{ijk}(\overline{\bfz}_j^\prime)\}\right]}{\bbE\left\{\frac{1}{N_{ij}}\sum_{k=1}^{N_{ij}} \bbone(S_{ijk}(\overline{\bfz}_j, \overline{\bfz}_j^\prime) = u)\right\}}.
\end{align*}
For the numerator,
\begin{align*}
    &\quad\bbE\left[\frac{1}{N_{ij}}\sum_{k=1}^{N_{ij}} \bbone(S_{ijk}(\overline{\bfz}_j, \overline{\bfz}_j^\prime) = u) \{Y_{ijk}(\overline{\bfz}_j) - Y_{ijk}(\overline{\bfz}_j^\prime)\}\right] \displaybreak[0]\\
    &= \bbE\left[\bbE\left[\frac{1}{N_{ij}}\sum_{k=1}^{N_{ij}} \bbone(S_{ijk}(\overline{\bfz}_j, \overline{\bfz}_j^\prime) = u) \{Y_{ijk}(\overline{\bfz}_j) - Y_{ijk}(\overline{\bfz}_j^\prime)\} \middle| N_{ij}\right]\right]
        \tag{Law of iterated expectation} \displaybreak[0]\\
    &= \bbE\left[\frac{1}{N_{ij}}\sum_{k=1}^{N_{ij}} \bbE\left[\bbone(S_{ijk}(\overline{\bfz}_j, \overline{\bfz}_j^\prime) = u) \{Y_{ijk}(\overline{\bfz}_j) - Y_{ijk}(\overline{\bfz}_j^\prime)\} \middle| N_{ij}\right]\right]
        \tag{Linearity of expectation} \displaybreak[0]\\
    &= \bbE\left[\bbE\left[\bbone(S_{ijk}(\overline{\bfz}_j, \overline{\bfz}_j^\prime) = u) \{Y_{ijk}(\overline{\bfz}_j) - Y_{ijk}(\overline{\bfz}_j^\prime)\} \middle| N_{ij}\right]\right]
        \tag{Assumption~\ref{asp:superpop}} \displaybreak[0]\\
    &= \bbE\left[\bbone(S_{ijk}(\overline{\bfz}_j, \overline{\bfz}_j^\prime) = u) \{Y_{ijk}(\overline{\bfz}_j) - Y_{ijk}(\overline{\bfz}_j^\prime)\}\right]
        \tag{Law of iterated expectation} \displaybreak[0]\\
    &= \bbP(S_{ijk}(\overline{\bfz}_j, \overline{\bfz}_j^\prime) = u) \cdot \bbE\{Y_{ijk}(\overline{\bfz}_j) - Y_{ijk}(\overline{\bfz}_j^\prime) \mid S_{ijk}(\overline{\bfz}_j, \overline{\bfz}_j^\prime) = u\}.
        \tag{Definition of conditional expectation}
\end{align*}
For the denominator,
\begin{align*}
    &\quad\bbE\left\{\frac{1}{N_{ij}}\sum_{k=1}^{N_{ij}} \bbone(S_{ijk}(\overline{\bfz}_j, \overline{\bfz}_j^\prime) = u)\right\} \displaybreak[0]\\
    &= \bbE\left[\bbE\left\{\frac{1}{N_{ij}}\sum_{k=1}^{N_{ij}} \bbone(S_{ijk}(\overline{\bfz}_j, \overline{\bfz}_j^\prime) = u) \middle| N_{ij}\right\}\right]
        \tag{Law of iterated expectation} \displaybreak[0]\\
    &= \bbE\left[\frac{1}{N_{ij}}\sum_{k=1}^{N_{ij}} \bbE\left\{\bbone(S_{ijk}(\overline{\bfz}_j, \overline{\bfz}_j^\prime) = u) \middle| N_{ij}\right\}\right]
        \tag{Linearity of expectation} \displaybreak[0]\\
    &= \bbE\left[\bbE\left\{\bbone(S_{ijk}(\overline{\bfz}_j, \overline{\bfz}_j^\prime) = u) \middle| N_{ij}\right\}\right]
        \tag{Assumption~\ref{asp:superpop}} \displaybreak[0]\\
    &= \bbE\left\{\bbone(S_{ijk}(\overline{\bfz}_j, \overline{\bfz}_j^\prime) = u)\right\}
        \tag{Law of iterated expectation} \displaybreak[0]\\
    &= \bbP(S_{ijk}(\overline{\bfz}_j, \overline{\bfz}_j^\prime) = u).
\end{align*}
Combining the numerator and denominator,
\begin{align*}
    &\quad\frac{\bbE\left[\frac{1}{N_{ij}}\sum_{k=1}^{N_{ij}} \bbone(S_{ijk}(\overline{\bfz}_j, \overline{\bfz}_j^\prime) = u) \{Y_{ijk}(\overline{\bfz}_j) - Y_{ijk}(\overline{\bfz}_j^\prime)\}\right]}{\bbE\left\{\frac{1}{N_{ij}}\sum_{k=1}^{N_{ij}} \bbone(S_{ijk}(\overline{\bfz}_j, \overline{\bfz}_j^\prime) = u)\right\}} \displaybreak[0]\\
    &= \frac{\bbP(S_{ijk}(\overline{\bfz}_j, \overline{\bfz}_j^\prime) = u) \cdot \bbE\{Y_{ijk}(\overline{\bfz}_j) - Y_{ijk}(\overline{\bfz}_j^\prime) \mid S_{ijk}(\overline{\bfz}_j, \overline{\bfz}_j^\prime) = u\}}{\bbP(S_{ijk}(\overline{\bfz}_j, \overline{\bfz}_j^\prime) = u)} \displaybreak[0]\\
    &= \bbE\{Y_{ijk}(\overline{\bfz}_j) - Y_{ijk}(\overline{\bfz}_j^\prime) \mid S_{ijk}(\overline{\bfz}_j, \overline{\bfz}_j^\prime) = u\},
\end{align*}
completing the proof.
\end{proof}

\section{Identification of the RATE Under Ignorable Recruitment}\label{sec:identification_ir}

\begin{theorem}[Identification of the RATE under ignorable recruitment]\label{thm:identification_ir}
    Under Assumptions~\ref{asp:sutva}--\ref{asp:ignorable_recruit_obs}, and \ref{asp:positivity}, for any pair of treatment histories $\overline{\bfz}_j, \overline{\bfz}_j^\prime \in \calZ_j$ with $\overline{\bfz}_j \succeq \overline{\bfz}_j^\prime$, the RATE is identified as
    \begin{align}\label{eq:rate_id_ir}
        \textrm{RATE}(\overline{\bfz}_j, \overline{\bfz}_j^\prime) &= \int \bbE(Y_{ijk}^{\obs} \mid \bfX_{ijk} = \bfx, R_{ijk}^{\obs} = 1, \overline{\bfZ}_{ij} = \overline{\bfz}_j) \cdot f(\bfx \mid R_{ijk}^{\obs} = 1, \overline{\bfZ}_{ij} = \overline{\bfz}_j^\prime) \rmd\bfx \nonumber \\
        &\quad - \bbE(Y_{ijk}^{\obs} \mid R_{ijk}^{\obs} = 1, \overline{\bfZ}_{ij} = \overline{\bfz}_j^\prime),
    \end{align}
    where $f(\bfx \mid \cdot)$ denotes the conditional density of $\bfX_{ijk}$.
\end{theorem}

\begin{proof}
Fix a period $j \in [J]$ and two treatment histories $\overline{\bfz}_j, \overline{\bfz}_j^\prime \in \calZ_j$ with $\overline{\bfz}_j \succeq \overline{\bfz}_j^\prime$. By Proposition~\ref{prop:ignorability_relations}, Assumption~\ref{asp:ignorable_recruit_obs} implies Assumption~\ref{asp:cond_mean_ignorability}, and we use the latter in the derivation below. Under $\overline{\bfz}_j$, by the law of iterated expectation,
\begin{align*}
    &\quad \bbE\{Y_{ijk}(\overline{\bfz}_j) \mid S_{ijk}(\overline{\bfz}_j, \overline{\bfz}_j^\prime) = \texttt{ar}\} \displaybreak[0]\\
    &= \int \bbE\{Y_{ijk}(\overline{\bfz}_j) \mid \bfX_{ijk} = \bfx, S_{ijk}(\overline{\bfz}_j, \overline{\bfz}_j^\prime) = \texttt{ar}\} \cdot f(\bfx \mid S_{ijk}(\overline{\bfz}_j, \overline{\bfz}_j^\prime) = \texttt{ar}) \rmd\bfx,
\end{align*}
where
\begin{align*}
    \bbE\{Y_{ijk}(\overline{\bfz}_j) \mid \bfX_{ijk} = \bfx, S_{ijk}(\overline{\bfz}_j, \overline{\bfz}_j^\prime) = \texttt{ar}\}
    &= \bbE\{Y_{ijk}(\overline{\bfz}_j) \mid \bfX_{ijk} = \bfx, R_{ijk}(\overline{\bfz}_j) = 1, R_{ijk}(\overline{\bfz}_j^\prime) = 1\} \displaybreak[0]\\
    &= \sum_{r \in \{0, 1\}} \bbE\{Y_{ijk}(\overline{\bfz}_j) \mid \bfX_{ijk} = \bfx, R_{ijk}(\overline{\bfz}_j) = 1, R_{ijk}(\overline{\bfz}_j^\prime) = r\} \\
    &\qquad\qquad \times\bbP\{R_{ijk}(\overline{\bfz}_j^\prime) = r \mid \bfX_{ijk} = \bfx, R_{ijk}(\overline{\bfz}_j) = 1\}
        \tag{Assumption~\ref{asp:cond_mean_ignorability}} \displaybreak[0]\\
    &= \bbE\{Y_{ijk}(\overline{\bfz}_j) \mid \bfX_{ijk} = \bfx, R_{ijk}(\overline{\bfz}_j) = 1\}
        \tag{Law of total expectation} \displaybreak[0]\\
    &= \bbE\{Y_{ijk}(\overline{\bfz}_j) \mid \bfX_{ijk} = \bfx, R_{ijk}(\overline{\bfz}_j) = 1, \overline{\bfZ}_{ij} = \overline{\bfz}_j\}
        \tag{Assumption~\ref{asp:randomization}} \displaybreak[0]\\
    &= \bbE(Y_{ijk}^{\obs} \mid \bfX_{ijk} = \bfx, R_{ijk}^{\obs} = 1, \overline{\bfZ}_{ij} = \overline{\bfz}_j).
        \tag{Assumption~\ref{asp:consistency}}
\end{align*}
Here, terms with zero conditional probability are omitted from the sum. Moreover,
\begin{align*}
    f(\bfx \mid S_{ijk}(\overline{\bfz}_j, \overline{\bfz}_j^\prime) = \texttt{ar})
    &= f(\bfx \mid R_{ijk}(\overline{\bfz}_j^\prime) = 1)
        \tag{Assumption~\ref{asp:monotonicity}} \displaybreak[0]\\
    &= \frac{
    \bbP(R_{ijk}(\overline{\bfz}_j^\prime) = 1 \mid \bfX_{ijk} = \bfx)
    }{
    \bbP(R_{ijk}(\overline{\bfz}_j^\prime) = 1)
    } \cdot f(\bfx)
        \tag{Bayes' theorem} \displaybreak[0]\\
    &= \frac{
    \bbP(R_{ijk}(\overline{\bfz}_j^\prime) = 1 \mid \bfX_{ijk} = \bfx, \overline{\bfZ}_{ij} = \overline{\bfz}_j^\prime)
    }{
    \bbP(R_{ijk}(\overline{\bfz}_j^\prime) = 1 \mid \overline{\bfZ}_{ij} = \overline{\bfz}_j^\prime)
    } \cdot f(\bfx \mid \overline{\bfZ}_{ij} = \overline{\bfz}_j^\prime)
        \tag{Assumption~\ref{asp:randomization}} \displaybreak[0]\\
    &= \frac{
    \bbP(R_{ijk}^{\obs} = 1 \mid \bfX_{ijk} = \bfx, \overline{\bfZ}_{ij} = \overline{\bfz}_j^\prime)
    }{
    \bbP(R_{ijk}^{\obs} = 1 \mid \overline{\bfZ}_{ij} = \overline{\bfz}_j^\prime)
    } \cdot f(\bfx \mid \overline{\bfZ}_{ij} = \overline{\bfz}_j^\prime)
        \tag{Assumption~\ref{asp:consistency}} \displaybreak[0]\\
    &= f(\bfx \mid R_{ijk}^{\obs} = 1, \overline{\bfZ}_{ij} = \overline{\bfz}_j^\prime).
        \tag{Bayes' theorem}
\end{align*}
Therefore,
\begin{align*}
    \bbE\{Y_{ijk}(\overline{\bfz}_j) \mid S_{ijk}(\overline{\bfz}_j, \overline{\bfz}_j^\prime) = \texttt{ar}\}
    = \int \bbE(Y_{ijk}^{\obs} \mid \bfX_{ijk} = \bfx, R_{ijk}^{\obs} = 1, \overline{\bfZ}_{ij} = \overline{\bfz}_j) \cdot f(\bfx \mid R_{ijk}^{\obs} = 1, \overline{\bfZ}_{ij} = \overline{\bfz}_j^\prime) \rmd\bfx.
\end{align*}
Under $\overline{\bfz}_j^\prime$,
\begin{align*}
    \bbE\{Y_{ijk}(\overline{\bfz}_j^\prime) \mid S_{ijk}(\overline{\bfz}_j, \overline{\bfz}_j^\prime) = \texttt{ar}\}
    &= \bbE\{Y_{ijk}(\overline{\bfz}_j^\prime) \mid R_{ijk}(\overline{\bfz}_j^\prime) = 1\}
        \tag{Assumption~\ref{asp:monotonicity}} \displaybreak[0]\\
    &= \bbE\{Y_{ijk}(\overline{\bfz}_j^\prime) \mid R_{ijk}(\overline{\bfz}_j^\prime) = 1, \overline{\bfZ}_{ij} = \overline{\bfz}_j^\prime\}
        \tag{Assumption~\ref{asp:randomization}} \displaybreak[0]\\
    &= \bbE(Y_{ijk}^{\obs} \mid R_{ijk}^{\obs} = 1, \overline{\bfZ}_{ij} = \overline{\bfz}_j^\prime).
        \tag{Assumption~\ref{asp:consistency}}
\end{align*}
Putting everything together,
\begin{align*}
    &\quad \textrm{RATE}(\overline{\bfz}_j, \overline{\bfz}_j^\prime) \displaybreak[0]\\
    &= \bbE\{Y_{ijk}(\overline{\bfz}_j) \mid S_{ijk}(\overline{\bfz}_j, \overline{\bfz}_j^\prime) = \texttt{ar}\} - \bbE\{Y_{ijk}(\overline{\bfz}_j^\prime) \mid S_{ijk}(\overline{\bfz}_j, \overline{\bfz}_j^\prime) = \texttt{ar}\} \displaybreak[0]\\
    &= \int \bbE(Y_{ijk}^{\obs} \mid \bfX_{ijk} = \bfx, R_{ijk}^{\obs} = 1, \overline{\bfZ}_{ij} = \overline{\bfz}_j) \cdot f(\bfx \mid R_{ijk}^{\obs} = 1, \overline{\bfZ}_{ij} = \overline{\bfz}_j^\prime) \rmd\bfx - \bbE(Y_{ijk}^{\obs} \mid R_{ijk}^{\obs} = 1, \overline{\bfZ}_{ij} = \overline{\bfz}_j^\prime),
\end{align*}
which is~\eqref{eq:rate_id_ir}. Recall that we first draw a cluster from the super-population and then select an individual uniformly from its period-$j$ source population. Under this sampling scheme, individuals recruited under a given treatment history receive weights proportional to $1/N_{ij}$. By Assumptions~\ref{asp:consistency}--\ref{asp:randomization}, the joint distribution of $(\bfX_{ijk},Y_{ijk}^{\obs})$ among these individuals does not depend on $N_{ij}$. Assigning equal weight to each recruited individual therefore yields the same joint distribution, so both terms in~\eqref{eq:rate_id_ir} are identified without knowledge of $N_{ij}$.
\end{proof}

\section{Identification of the RATE Without Monotonicity}\label{sec:sensitivity_monotonicity}

\begin{theorem}[Identification of the RATE without monotonicity]\label{thm:identification_no_mono}
    Under Assumptions~\ref{asp:sutva}--\ref{asp:randomization} and \ref{asp:cond_mean_ignorability_sens}--\ref{asp:sensitivity}, for any pair of treatment histories $\overline{\bfz}_j, \overline{\bfz}_j^\prime \in \calZ_j$ with $\overline{\bfz}_j \succeq \overline{\bfz}_j^\prime$ and a given sensitivity function $\Lambda(\cdot)$, the RATE is identified as
    \begin{align}
        &\quad\textrm{RATE}(\overline{\bfz}_j, \overline{\bfz}_j^\prime) \nonumber \displaybreak[0]\\
        &\resizebox{\linewidth}{!}{$= \frac{
        \displaystyle\int \{\bbE(Y_{ijk}^{\obs} \mid \bfX_{ijk} = \bfx, R_{ijk}^{\obs} = 1, \overline{\bfZ}_{ij} = \overline{\bfz}_j) - \bbE(Y_{ijk}^{\obs} \mid \bfX_{ijk} = \bfx, R_{ijk}^{\obs} = 1, \overline{\bfZ}_{ij} = \overline{\bfz}_j^\prime)\} \{1 + \Lambda(\overline{\bfz}_j, \overline{\bfz}_j^\prime, \bfx)\}^{-1} f(\bfx \mid R_{ijk}^{\obs} = 1, \overline{\bfZ}_{ij} = \overline{\bfz}_j^\prime) \rmd\bfx
        }{
        \displaystyle\int \{1 + \Lambda(\overline{\bfz}_j, \overline{\bfz}_j^\prime, \bfx)\}^{-1} f(\bfx \mid R_{ijk}^{\obs} = 1, \overline{\bfZ}_{ij} = \overline{\bfz}_j^\prime) \rmd\bfx \label{eq:rate_no_mono}
        },$}
    \end{align}
    where $f(\bfx \mid \cdot)$ denotes the conditional density of $\bfX_{ijk}$.
\end{theorem}

\begin{proof}
Fix a period $j \in [J]$ and two treatment histories $\overline{\bfz}_j, \overline{\bfz}_j^\prime \in \calZ_j$ with $\overline{\bfz}_j \succeq \overline{\bfz}_j^\prime$. By the law of iterated expectation,
\begin{align*}
    &\quad \textrm{RATE}(\overline{\bfz}_j, \overline{\bfz}_j^\prime) \displaybreak[0]\\
    &\resizebox{\linewidth}{!}{$= \int \left[\bbE\{Y_{ijk}(\overline{\bfz}_j) \mid \bfX_{ijk} = \bfx, S_{ijk}(\overline{\bfz}_j, \overline{\bfz}_j^\prime) = \texttt{ar}\} - \bbE\{Y_{ijk}(\overline{\bfz}_j^\prime) \mid \bfX_{ijk} = \bfx, S_{ijk}(\overline{\bfz}_j, \overline{\bfz}_j^\prime) = \texttt{ar}\}\right] f(\bfx \mid S_{ijk}(\overline{\bfz}_j, \overline{\bfz}_j^\prime) = \texttt{ar}) \rmd\bfx.$}
\end{align*}
Under $\overline{\bfz}_j$,
\begin{align*}
    \bbE\{Y_{ijk}(\overline{\bfz}_j) \mid \bfX_{ijk} = \bfx, S_{ijk}(\overline{\bfz}_j, \overline{\bfz}_j^\prime) = \texttt{ar}\}
    &= \bbE\{Y_{ijk}(\overline{\bfz}_j) \mid \bfX_{ijk} = \bfx, R_{ijk}(\overline{\bfz}_j) = 1, R_{ijk}(\overline{\bfz}_j^\prime) = 1\} \displaybreak[0]\\
    &= \sum_{r \in \{0, 1\}} \bbE\{Y_{ijk}(\overline{\bfz}_j) \mid \bfX_{ijk} = \bfx, R_{ijk}(\overline{\bfz}_j) = 1, R_{ijk}(\overline{\bfz}_j^\prime) = r\} \\
    &\qquad\qquad \times\bbP\{R_{ijk}(\overline{\bfz}_j^\prime) = r \mid \bfX_{ijk} = \bfx, R_{ijk}(\overline{\bfz}_j) = 1\}
        \tag{Assumption~\ref{asp:cond_mean_ignorability_sens}} \displaybreak[0]\\
    &= \bbE\{Y_{ijk}(\overline{\bfz}_j) \mid \bfX_{ijk} = \bfx, R_{ijk}(\overline{\bfz}_j) = 1\}
        \tag{Law of total expectation} \displaybreak[0]\\
    &= \bbE\{Y_{ijk}(\overline{\bfz}_j) \mid \bfX_{ijk} = \bfx, R_{ijk}(\overline{\bfz}_j) = 1, \overline{\bfZ}_{ij} = \overline{\bfz}_j\}
        \tag{Assumption~\ref{asp:randomization}} \displaybreak[0]\\
    &= \bbE(Y_{ijk}^{\obs} \mid \bfX_{ijk} = \bfx, R_{ijk}^{\obs} = 1, \overline{\bfZ}_{ij} = \overline{\bfz}_j).
        \tag{Assumption~\ref{asp:consistency}}
\end{align*}
Under $\overline{\bfz}_j^\prime$,
\begin{align*}
    \bbE\{Y_{ijk}(\overline{\bfz}_j^\prime) \mid \bfX_{ijk} = \bfx, S_{ijk}(\overline{\bfz}_j, \overline{\bfz}_j^\prime) = \texttt{ar}\}
    &= \bbE\{Y_{ijk}(\overline{\bfz}_j^\prime) \mid \bfX_{ijk} = \bfx, R_{ijk}(\overline{\bfz}_j) = 1, R_{ijk}(\overline{\bfz}_j^\prime) = 1\} \displaybreak[0]\\
    &= \sum_{r \in \{0, 1\}} \bbE\{Y_{ijk}(\overline{\bfz}_j^\prime) \mid \bfX_{ijk} = \bfx, R_{ijk}(\overline{\bfz}_j) = r, R_{ijk}(\overline{\bfz}_j^\prime) = 1\} \\
    &\qquad\qquad \times\bbP\{R_{ijk}(\overline{\bfz}_j) = r \mid \bfX_{ijk} = \bfx, R_{ijk}(\overline{\bfz}_j^\prime) = 1\}
        \tag{Assumption~\ref{asp:cond_mean_ignorability_sens}} \displaybreak[0]\\
    &= \bbE\{Y_{ijk}(\overline{\bfz}_j^\prime) \mid \bfX_{ijk} = \bfx, R_{ijk}(\overline{\bfz}_j^\prime) = 1\}
        \tag{Law of total expectation} \displaybreak[0]\\
    &= \bbE\{Y_{ijk}(\overline{\bfz}_j^\prime) \mid \bfX_{ijk} = \bfx, R_{ijk}(\overline{\bfz}_j^\prime) = 1, \overline{\bfZ}_{ij} = \overline{\bfz}_j^\prime\}
        \tag{Assumption~\ref{asp:randomization}} \displaybreak[0]\\
    &= \bbE(Y_{ijk}^{\obs} \mid \bfX_{ijk} = \bfx, R_{ijk}^{\obs} = 1, \overline{\bfZ}_{ij} = \overline{\bfz}_j^\prime).
        \tag{Assumption~\ref{asp:consistency}}
\end{align*}
Here, terms with zero conditional probability are omitted from both sums. Therefore,
\begin{align}\label{eq:rate_integrand}
    &\quad \textrm{RATE}(\overline{\bfz}_j, \overline{\bfz}_j^\prime) \nonumber \displaybreak[0]\\
    &= \int \left[\bbE(Y_{ijk}^{\obs} \mid \bfX_{ijk} = \bfx, R_{ijk}^{\obs} = 1, \overline{\bfZ}_{ij} = \overline{\bfz}_j) - \bbE(Y_{ijk}^{\obs} \mid \bfX_{ijk} = \bfx, R_{ijk}^{\obs} = 1, \overline{\bfZ}_{ij} = \overline{\bfz}_j^\prime)\right] f(\bfx \mid S_{ijk}(\overline{\bfz}_j, \overline{\bfz}_j^\prime) = \texttt{ar}) \rmd\bfx.
\end{align}
We still need to identify $f(\bfx \mid S_{ijk}(\overline{\bfz}_j, \overline{\bfz}_j^\prime) = \texttt{ar})$. By Bayes' theorem,
\begin{align}\label{eq:density_ar}
    f(\bfx \mid S_{ijk}(\overline{\bfz}_j, \overline{\bfz}_j^\prime) = \texttt{ar}) = \frac{\bbP(S_{ijk}(\overline{\bfz}_j, \overline{\bfz}_j^\prime) = \texttt{ar} \mid \bfX_{ijk} = \bfx)}{\bbP(S_{ijk}(\overline{\bfz}_j, \overline{\bfz}_j^\prime) = \texttt{ar})} \cdot f(\bfx).
\end{align}
Note that
\begin{align*}
    f(\bfx \mid R_{ijk}^{\obs} = 1, \overline{\bfZ}_{ij} = \overline{\bfz}_j^\prime)
    &= \frac{
    \bbP(R_{ijk}^{\obs} = 1 \mid \bfX_{ijk} = \bfx, \overline{\bfZ}_{ij} = \overline{\bfz}_j^\prime)
    }{
    \bbP(R_{ijk}^{\obs} = 1 \mid \overline{\bfZ}_{ij} = \overline{\bfz}_j^\prime)
    } \cdot f(\bfx \mid \overline{\bfZ}_{ij} = \overline{\bfz}_j^\prime)
        \tag{Bayes' theorem} \displaybreak[0]\\
    &= \frac{
    \bbP(R_{ijk}(\overline{\bfz}_j^\prime) = 1 \mid \bfX_{ijk} = \bfx, \overline{\bfZ}_{ij} = \overline{\bfz}_j^\prime)
    }{
    \bbP(R_{ijk}(\overline{\bfz}_j^\prime) = 1 \mid \overline{\bfZ}_{ij} = \overline{\bfz}_j^\prime)
    } \cdot f(\bfx \mid \overline{\bfZ}_{ij} = \overline{\bfz}_j^\prime)
        \tag{Assumption~\ref{asp:consistency}} \displaybreak[0]\\
    &= \frac{
    \bbP(R_{ijk}(\overline{\bfz}_j^\prime) = 1 \mid \bfX_{ijk} = \bfx)
    }{
    \bbP(R_{ijk}(\overline{\bfz}_j^\prime) = 1)
    } \cdot f(\bfx)
        \tag{Assumption~\ref{asp:randomization}} \displaybreak[0]\\
    &= \frac{
    \bbP(S_{ijk}(\overline{\bfz}_j, \overline{\bfz}_j^\prime) \in \{\texttt{ar}, \texttt{de}\} \mid \bfX_{ijk} = \bfx)
    }{
    \bbP(R_{ijk}(\overline{\bfz}_j^\prime) = 1)
    } \cdot f(\bfx)
        \tag{$R_{ijk}(\overline{\bfz}_j^\prime) = 1 \iff S_{ijk}(\overline{\bfz}_j, \overline{\bfz}_j^\prime) \in \{\texttt{ar}, \texttt{de}\}$} \displaybreak[0]\\
    &= \frac{
    \bbP(S_{ijk}(\overline{\bfz}_j, \overline{\bfz}_j^\prime) = \texttt{ar} \mid \bfX_{ijk} = \bfx) + \bbP(S_{ijk}(\overline{\bfz}_j, \overline{\bfz}_j^\prime) = \texttt{de} \mid \bfX_{ijk} = \bfx)
    }{
    \bbP(R_{ijk}(\overline{\bfz}_j^\prime) = 1)
    } \cdot f(\bfx)
        \tag{Additivity} \displaybreak[0]\\
    &= \frac{
    \bbP(S_{ijk}(\overline{\bfz}_j, \overline{\bfz}_j^\prime) = \texttt{ar} \mid \bfX_{ijk} = \bfx) \{1 + \Lambda(\overline{\bfz}_j, \overline{\bfz}_j^\prime, \bfx)\}
    }{
    \bbP(R_{ijk}(\overline{\bfz}_j^\prime) = 1)
    } \cdot f(\bfx).
        \tag{Assumption~\ref{asp:sensitivity}}
\end{align*}
Then,
\begin{align*}
    \frac{f(\bfx \mid S_{ijk}(\overline{\bfz}_j, \overline{\bfz}_j^\prime) = \texttt{ar})}{f(\bfx \mid R_{ijk}^{\obs} = 1, \overline{\bfZ}_{ij} = \overline{\bfz}_j^\prime)}
    = \frac{\bbP(R_{ijk}(\overline{\bfz}_j^\prime) = 1)}{\bbP(S_{ijk}(\overline{\bfz}_j, \overline{\bfz}_j^\prime) = \texttt{ar})} \cdot \{1 + \Lambda(\overline{\bfz}_j, \overline{\bfz}_j^\prime, \bfx)\}^{-1}.
\end{align*}
Hence,
\begin{align}\label{eq:density_reweight}
    f(\bfx \mid S_{ijk}(\overline{\bfz}_j, \overline{\bfz}_j^\prime) = \texttt{ar})
    = \frac{\bbP(R_{ijk}(\overline{\bfz}_j^\prime) = 1)}{\bbP(S_{ijk}(\overline{\bfz}_j, \overline{\bfz}_j^\prime) = \texttt{ar})} \cdot \{1 + \Lambda(\overline{\bfz}_j, \overline{\bfz}_j^\prime, \bfx)\}^{-1} \cdot f(\bfx \mid R_{ijk}^{\obs} = 1, \overline{\bfZ}_{ij} = \overline{\bfz}_j^\prime).
\end{align}
Since $f(\bfx \mid S_{ijk}(\overline{\bfz}_j, \overline{\bfz}_j^\prime) = \texttt{ar})$ integrates to 1, integrating both sides of \eqref{eq:density_reweight} gives
\begin{align}\label{eq:normalizing}
    \frac{\bbP(R_{ijk}(\overline{\bfz}_j^\prime) = 1)}{\bbP(S_{ijk}(\overline{\bfz}_j, \overline{\bfz}_j^\prime) = \texttt{ar})}
    = \left[\int \{1 + \Lambda(\overline{\bfz}_j, \overline{\bfz}_j^\prime, \bfx)\}^{-1} f(\bfx \mid R_{ijk}^{\obs} = 1, \overline{\bfZ}_{ij} = \overline{\bfz}_j^\prime) \rmd\bfx\right]^{-1}.
\end{align}
Substituting \eqref{eq:normalizing} back into \eqref{eq:density_reweight},
\begin{align}\label{eq:density_final}
    f(\bfx \mid S_{ijk}(\overline{\bfz}_j, \overline{\bfz}_j^\prime) = \texttt{ar})
    = \frac{
    \{1 + \Lambda(\overline{\bfz}_j, \overline{\bfz}_j^\prime, \bfx)\}^{-1} f(\bfx \mid R_{ijk}^{\obs} = 1, \overline{\bfZ}_{ij} = \overline{\bfz}_j^\prime)
    }{
    \displaystyle\int \{1 + \Lambda(\overline{\bfz}_j, \overline{\bfz}_j^\prime, \bfx^\prime)\}^{-1} f(\bfx^\prime \mid R_{ijk}^{\obs} = 1, \overline{\bfZ}_{ij} = \overline{\bfz}_j^\prime) \rmd\bfx^\prime
    }.
\end{align}
Substituting \eqref{eq:density_final} into \eqref{eq:rate_integrand} gives \eqref{eq:rate_no_mono}. As shown in the proof of Theorem~\ref{thm:identification_ir}, Assumptions~\ref{asp:consistency}--\ref{asp:randomization} ensure that the joint distribution of covariates and outcomes among individuals recruited under each history is identified without knowledge of $N_{ij}$. For a given sensitivity function $\Lambda(\cdot)$, both the numerator and denominator in~\eqref{eq:rate_no_mono} are therefore identified.
\end{proof}

\begin{proposition}[Reduction to Theorem~\ref{thm:identification_ir} under constant $\Lambda$]\label{prop:reduction_constant}\label{prop:reduction_mono}
Under the assumptions of Theorem~\ref{thm:identification_no_mono}, suppose that $\Lambda(\overline{\bfz}_j, \overline{\bfz}_j^\prime, \bfx) = \Lambda(\overline{\bfz}_j, \overline{\bfz}_j^\prime)$ for almost every $\bfx$, where $\Lambda(\overline{\bfz}_j, \overline{\bfz}_j^\prime) \in [0,\infty)$. Then \eqref{eq:rate_no_mono} reduces to \eqref{eq:rate_id_ir}. In particular, under Assumption~\ref{asp:monotonicity}, $\Lambda(\overline{\bfz}_j, \overline{\bfz}_j^\prime, \bfx) = 0$ almost everywhere, and the same reduction holds.
\end{proposition}

\begin{proof}
Since $\{1 + \Lambda(\overline{\bfz}_j, \overline{\bfz}_j^\prime)\}^{-1} > 0$, \eqref{eq:rate_no_mono} gives
\begin{align*}
    &\quad \textrm{RATE}(\overline{\bfz}_j, \overline{\bfz}_j^\prime) \displaybreak[0]\\
    &\resizebox{\linewidth}{!}{$= \frac{
    \dfrac{1}{1 + \Lambda(\overline{\bfz}_j, \overline{\bfz}_j^\prime)} \displaystyle\int \{\bbE(Y_{ijk}^{\obs} \mid \bfX_{ijk} = \bfx, R_{ijk}^{\obs} = 1, \overline{\bfZ}_{ij} = \overline{\bfz}_j) - \bbE(Y_{ijk}^{\obs} \mid \bfX_{ijk} = \bfx, R_{ijk}^{\obs} = 1, \overline{\bfZ}_{ij} = \overline{\bfz}_j^\prime)\} f(\bfx \mid R_{ijk}^{\obs} = 1, \overline{\bfZ}_{ij} = \overline{\bfz}_j^\prime) \rmd\bfx
    }{
    \dfrac{1}{1 + \Lambda(\overline{\bfz}_j, \overline{\bfz}_j^\prime)} \displaystyle\int f(\bfx \mid R_{ijk}^{\obs} = 1, \overline{\bfZ}_{ij} = \overline{\bfz}_j^\prime) \rmd\bfx
    }$} \displaybreak[0]\\
    &= \int \{\bbE(Y_{ijk}^{\obs} \mid \bfX_{ijk} = \bfx, R_{ijk}^{\obs} = 1, \overline{\bfZ}_{ij} = \overline{\bfz}_j) - \bbE(Y_{ijk}^{\obs} \mid \bfX_{ijk} = \bfx, R_{ijk}^{\obs} = 1, \overline{\bfZ}_{ij} = \overline{\bfz}_j^\prime)\} f(\bfx \mid R_{ijk}^{\obs} = 1, \overline{\bfZ}_{ij} = \overline{\bfz}_j^\prime) \rmd\bfx
        \tag{$1/(1 + \Lambda(\overline{\bfz}_j, \overline{\bfz}_j^\prime))$ cancels; density integrates to 1} \displaybreak[0]\\
    &= \int \bbE(Y_{ijk}^{\obs} \mid \bfX_{ijk} = \bfx, R_{ijk}^{\obs} = 1, \overline{\bfZ}_{ij} = \overline{\bfz}_j) \cdot f(\bfx \mid R_{ijk}^{\obs} = 1, \overline{\bfZ}_{ij} = \overline{\bfz}_j^\prime) \rmd\bfx \displaybreak[0]\\
    &\quad - \int \bbE(Y_{ijk}^{\obs} \mid \bfX_{ijk} = \bfx, R_{ijk}^{\obs} = 1, \overline{\bfZ}_{ij} = \overline{\bfz}_j^\prime) \cdot f(\bfx \mid R_{ijk}^{\obs} = 1, \overline{\bfZ}_{ij} = \overline{\bfz}_j^\prime) \rmd\bfx \displaybreak[0]\\
    &= \int \bbE(Y_{ijk}^{\obs} \mid \bfX_{ijk} = \bfx, R_{ijk}^{\obs} = 1, \overline{\bfZ}_{ij} = \overline{\bfz}_j) \cdot f(\bfx \mid R_{ijk}^{\obs} = 1, \overline{\bfZ}_{ij} = \overline{\bfz}_j^\prime) \rmd\bfx - \bbE(Y_{ijk}^{\obs} \mid R_{ijk}^{\obs} = 1, \overline{\bfZ}_{ij} = \overline{\bfz}_j^\prime),
        \tag{Law of iterated expectation}
\end{align*}
which is~\eqref{eq:rate_id_ir}. Under Assumption~\ref{asp:monotonicity}, $\bbP\{S_{ijk}(\overline{\bfz}_j, \overline{\bfz}_j^\prime) = \texttt{de} \mid \bfX_{ijk}\} = 0$ almost surely. Together with the positive always-recruited probability in Assumption~\ref{asp:sensitivity}, this gives $\Lambda(\overline{\bfz}_j, \overline{\bfz}_j^\prime, \bfx) = 0$ almost everywhere. The preceding derivation therefore applies, completing the proof.
\end{proof}

\subsection{Implementation Algorithm}\label{subsec:algorithm_mono}

\begin{center}
\textbf{Algorithm~S1. Sensitivity analysis for violations of monotonicity}
\end{center}

For each of the $3$-, $6$-, and $12$-month outcomes, perform the following steps in each of the $50$ completed datasets.

\begin{description}
    \item[Step 1.] Fit the ANCOVA2 model by maximum likelihood under the nested exchangeable working correlation structure. Include interactions between exposure duration and the four patient-level baseline covariates. Obtain $\widehat\beta_d$ and $\widehat{\bm{\beta}}_{x,d}$ for each exposure duration $d$.

    \item[Step 2.] For each combination $(j,d) \in \{(2,1),(3,1),(4,1),(3,2),(4,2),(4,3)\}$, let the reference sample consist of patients recruited under the reference history in period $j$. Using this sample, define four subgroups corresponding to female patients, patients with a PTSD diagnosis at the index admission, those at or above the median age, and those at or above the median baseline PCL-C score.

    \item[Step 3.] For each patient in the reference sample, compute the fitted difference in mean outcomes between the treated and reference histories, $\widehat\beta_d + \bfX_{ijk}^\top \widehat{\bm{\beta}}_{x,d}$.

    \item[Step 4.] For each $\lambda \in \{0, 0.2, 0.5, 1, 2\}$, consider the four subgroups in Step~2 in turn. Set the sensitivity function to $\lambda$ within the subgroup and to $0$ elsewhere, assigning weight $(1+\lambda)^{-1}$ to patients in the subgroup and weight $1$ to the remaining patients. The weighted average of the fitted differences in Step~3 gives the corresponding RATE estimate, $\widehat\beta_d + (\overline{\bfX}_{0j}^\Lambda)^\top \widehat{\bm{\beta}}_{x,d}$.

    \item[Step 5.] For each $\lambda$, obtain the lower and upper bounds of the RATE estimate over all sensitivity functions taking values between $0$ and $\lambda$. These bounds are the smallest and largest weighted averages of the fitted differences in Step~3 when individual weights vary freely over $[(1+\lambda)^{-1},1]$.
\end{description}

Finally, for each combination $(j,d)$ and each value of $\lambda$, average the four covariate-specific RATE estimates and the lower and upper bounds separately across the $50$ imputations.

\section{Regularity Conditions and Asymptotic Theory}\label{sec:asymptotic_theory}

\subsection{Estimating Equations for the G-Formula Estimator}\label{subsec:est_eqn}

We first restate the estimating equation system defined in Section~3.3 of the main article. With $Z_{i1} = 0$ for all clusters, $D_{ij} = \sum_{l=1}^{j} Z_{il} \in \{0, 1, \ldots, J-1\}$ denotes the exposure duration of cluster $i$ in period $j$. The ANCOVA2 working model under the nested exchangeable working correlation structure is
\begin{align}\label{eq:ancova2_supp}
    Y_{ijk}^{\obs} = \beta_{0j} + \sum_{d \geq 1} \beta_d\bbone(D_{ij} = d) + \bfX_{ijk}^\top \bm{\beta}_x + \sum_{d \geq 1} \bbone(D_{ij} = d)\bfX_{ijk}^\top \bm{\beta}_{x,d} + \alpha_i + \gamma_{ij} + \epsilon_{ijk},
\end{align}
where $\alpha_i \sim \calN(0, \tau^2)$, $\gamma_{ij} \sim \calN(0, \kappa^2)$, and $\epsilon_{ijk} \sim \calN(0, \sigma^2)$ are the mutually independent cluster random effect, cluster-period random effect, and residual error, respectively. We collect all parameters in the working model \eqref{eq:ancova2_supp} as $\bm{\theta} = (\beta_{01}, \ldots, \beta_{0J}, \beta_1, \ldots, \beta_{J-1}, \bm{\beta}_x^\top, \bm{\beta}_{x,1}^\top, \ldots, \bm{\beta}_{x,J-1}^\top, \tau^2, \kappa^2, \sigma^2)^\top$. An interior maximum-likelihood estimate satisfies $\sum_{i=1}^I \bm{\psi}(\calO_i; \widehat{\bm{\theta}}) = \bzero$, where $\bm{\psi}$ is twice the cluster-specific score of the marginal Gaussian working likelihood for the recruited outcomes under \eqref{eq:ancova2_supp}. Next, for a target period $j$, we let $\bfm_j \in \bbR^{d_X}$ denote the population covariate mean of the patients recruited under the reference history in period $j$, where $d_X$ is the dimension of the covariate vector $\bfX_{ijk}$. We estimate $\bfm_j$ by solving $\sum_{i=1}^I \bm{\phi}(\calO_i; \bfm_j) = \bzero$ with
\begin{align}\label{eq:phi_supp}
    \bm{\phi}(\calO_i; \bfm_j) = \sum_{k=1}^{N_{ij}} R_{ijk}^{\obs}\bbone(D_{ij} = 0) (\bfX_{ijk} - \bfm_j),
\end{align}
where the solution is given as $\overline{\bfX}_{0j}$ whenever at least one patient is recruited under the reference history in period $j$. Since only recruited patients contribute to~\eqref{eq:phi_supp}, evaluating this estimating function does not require knowledge of $N_{ij}$. We then define $\bm{\eta} = (\bm{\theta}^\top, \bfm_j^\top)^\top$ and $\bm{\Psi}(\calO_i; \bm{\eta}) = (\bm{\psi}(\calO_i; \bm{\theta})^\top, \bm{\phi}(\calO_i; \bfm_j)^\top)^\top$ such that the estimated model parameters and the standardization mean, collected as $\widehat{\bm{\eta}}$, jointly satisfy $\sum_{i=1}^I \bm{\Psi}(\calO_i; \widehat{\bm{\eta}}) = \bzero$. The sandwich variance estimator for $\widehat{\bm{\eta}}$ is given as
\begin{align}\label{eq:sandwich_supp}
    \widehat{\bfV}_{\bm{\eta}} = \left\{ \left.\sum_{i=1}^I \frac{\partial \bm{\Psi}(\calO_i; \bm{\eta})}{\partial \bm{\eta}^\top}\right|_{\bm{\eta} = \widehat{\bm{\eta}}} \right\}^{-1} \left\{ \sum_{i=1}^I \bm{\Psi}(\calO_i; \widehat{\bm{\eta}}) \bm{\Psi}(\calO_i; \widehat{\bm{\eta}})^\top \right\} \left[\left\{ \left.\sum_{i=1}^I \frac{\partial \bm{\Psi}(\calO_i; \bm{\eta})}{\partial \bm{\eta}^\top}\right|_{\bm{\eta} = \widehat{\bm{\eta}}} \right\}^{-1}\right]^\top.
\end{align}
 
\subsection{Regularity Conditions}\label{subsec:regularity}

For the estimating function $\bm{\Psi}(\calO_i; \bm{\eta})$ defined in Section~\ref{subsec:est_eqn}, we assume the following regularity conditions.

\begin{enumerate}
    \item[(R1)] The equation $\bbE\{\bm{\Psi}(\calO_i; \bm{\eta})\} = \bzero$ has a unique solution, denoted as $\underline{\bm{\eta}} = (\underline{\bm{\theta}}^\top, \underline{\bfm}_j^\top)^\top$, in a compact subset $\calH$ of the Euclidean space, and this solution lies in the interior of $\calH$.
    \item[(R2)] The function $\bm{\eta} \mapsto \bm{\Psi}(\bfo; \bm{\eta})$, together with its first and second derivatives, is uniformly dominated over $\calH$ by a square-integrable function of $\bfo$ for every realization $\bfo$ of $\calO_i$.
    \item[(R3)] The matrix $\bbE\left\{\left.\frac{\partial \bm{\Psi}(\calO_i; \bm{\eta})}{\partial \bm{\eta}^\top}\right|_{\bm{\eta} = \underline{\bm{\eta}}}\right\}$ exists and is nonsingular.
    \item[(R4)] $\nabla g(\underline{\bm{\eta}})^\top \bfV_{\bm{\eta}} \nabla g(\underline{\bm{\eta}}) > 0$, where $\bfV_{\bm{\eta}}$ is defined in Section~\ref{subsec:m_estimation} and $\nabla g(\underline{\bm{\eta}})$ is defined in Section~\ref{subsec:proof_thm2}.
\end{enumerate}

Conditions (R1)--(R3) are standard regularity conditions for M-estimation \citep{Vaart1998}. Condition (R1) does not require any component of the working model in \eqref{eq:ancova2_supp} to be correctly specified. Instead, it requires the population estimating equation to have a unique interior root in $\calH$, which defines the pseudo-true parameter $\underline{\bm{\eta}}$. A suitable restriction of $\calH$ may exclude other roots and degenerate parameter values. For the $\bm{\phi}$ component in \eqref{eq:phi_supp}, the rows of the matrix in Condition (R3) corresponding to $\bfm_j$ contain zeros with respect to $\bm{\theta}$, and the block with respect to $\bfm_j$ equals $-\bbE\{\sum_{k=1}^{N_{ij}} R_{ijk}^{\obs}\bbone(D_{ij} = 0)\}$ times the $d_X \times d_X$ identity matrix. Therefore, Condition (R3) requires $\bbE\{\sum_{k=1}^{N_{ij}} R_{ijk}^{\obs}\bbone(D_{ij} = 0)\} > 0$, restricting the target periods to those with a positive expected number of patients recruited under the reference history. Condition (R4) ensures that the limiting normal distribution of the g-formula estimator in Theorem~\ref{thm:asymptotics_supp} is non-degenerate.

\subsection{An M-Estimation Lemma}\label{subsec:m_estimation}

The following lemma, adapted from Lemma~1 of \citet{Wang2024}, establishes the consistency, asymptotic normality, and validity of the sandwich variance estimator for general estimating equations, in a setting where the cluster-level observed data $\calO_1, \ldots, \calO_I$ are independent and identically distributed, while the individual-level data within each cluster may be arbitrarily dependent.

\begin{lemma}\label{lem:m_estimation}
Let $\calO_1, \ldots, \calO_I$ be independent and identically distributed samples from a common distribution on $\calO$. Let $\bm{\Psi}(\calO; \bm{\eta})$ be a known estimating function with parameters $\bm{\eta} \in \calH$, a compact subset of the Euclidean space. Let $\widehat{\bm{\eta}} \in \calH$ be a measurable solution to $\sum_{i=1}^I \bm{\Psi}(\calO_i; \bm{\eta}) = \bzero$. We assume the following conditions.
\begin{enumerate}
    \item The equation $\bbE\{\bm{\Psi}(\calO; \bm{\eta})\} = \bzero$ has a unique solution in $\calH$, denoted as $\underline{\bm{\eta}}$, which lies in its interior.
    \item The function $\bm{\eta} \mapsto \bm{\Psi}(\bfo; \bm{\eta})$, together with its first and second derivatives, is uniformly dominated over $\calH$ by a square-integrable function of $\bfo$ for every realization $\bfo$ of $\calO$.
    \item $\bbE\left\{\left.\frac{\partial \bm{\Psi}(\calO; \bm{\eta})}{\partial \bm{\eta}^\top}\right|_{\bm{\eta} = \underline{\bm{\eta}}}\right\}$ is invertible.
\end{enumerate}
Then we have $\widehat{\bm{\eta}} \xrightarrow{P} \underline{\bm{\eta}}$ and $I^{1/2}(\widehat{\bm{\eta}} - \underline{\bm{\eta}}) \xrightarrow{d} \calN(\bzero, \bfV_{\bm{\eta}})$, where $\bfV_{\bm{\eta}} = \bbE\{\mathrm{IF}(\calO; \underline{\bm{\eta}})\mathrm{IF}(\calO; \underline{\bm{\eta}})^\top\}$ and
\begin{align*}
    \mathrm{IF}(\calO; \underline{\bm{\eta}}) = -\bbE\left\{\left.\frac{\partial \bm{\Psi}(\calO; \bm{\eta})}{\partial \bm{\eta}^\top}\right|_{\bm{\eta} = \underline{\bm{\eta}}}\right\}^{-1} \bm{\Psi}(\calO; \underline{\bm{\eta}})
\end{align*}
is the influence function for $\widehat{\bm{\eta}}$. Furthermore,
\begin{align*}
    I^{-1}\sum_{i=1}^I \widehat{\mathrm{IF}}(\calO_i; \widehat{\bm{\eta}})\widehat{\mathrm{IF}}(\calO_i; \widehat{\bm{\eta}})^\top \xrightarrow{P} \bfV_{\bm{\eta}},
\end{align*}
where
\begin{align*}
    \widehat{\mathrm{IF}}(\calO_i; \widehat{\bm{\eta}}) = -\left\{I^{-1}\sum_{i^\prime=1}^I \left.\frac{\partial \bm{\Psi}(\calO_{i^\prime}; \bm{\eta})}{\partial \bm{\eta}^\top}\right|_{\bm{\eta} = \widehat{\bm{\eta}}}\right\}^{-1} \bm{\Psi}(\calO_i; \widehat{\bm{\eta}}).
\end{align*}
Consequently, the sandwich variance estimator in \eqref{eq:sandwich_supp} satisfies
\begin{align*}
    \widehat{\bfV}_{\bm{\eta}} = I^{-2}\sum_{i=1}^I \widehat{\mathrm{IF}}(\calO_i; \widehat{\bm{\eta}})\widehat{\mathrm{IF}}(\calO_i; \widehat{\bm{\eta}})^\top, \qquad I\widehat{\bfV}_{\bm{\eta}} \xrightarrow{P} \bfV_{\bm{\eta}}.
\end{align*}
\end{lemma}

\begin{proof}
By condition 2 for $\bm{\Psi}$, Example 19.8 of \citet{Vaart1998} implies that $\{\bm{\Psi}(\cdot; \bm{\eta}): \bm{\eta} \in \calH\}$ is P-Glivenko-Cantelli. Then, with condition 1 and compactness of $\calH$, Theorem 5.9 of \citet{Vaart1998} shows that $\widehat{\bm{\eta}} \xrightarrow{P} \underline{\bm{\eta}}$.

To establish asymptotic normality and consistency of the sandwich variance estimator, we first prove that
\begin{align*}
    I^{-1}\sum_{i=1}^I \left.\frac{\partial \bm{\Psi}(\calO_i; \bm{\eta})}{\partial \bm{\eta}^\top}\right|_{\bm{\eta} = \widehat{\bm{\eta}}} \xrightarrow{P} \bbE\left\{\left.\frac{\partial \bm{\Psi}(\calO; \bm{\eta})}{\partial \bm{\eta}^\top}\right|_{\bm{\eta} = \underline{\bm{\eta}}}\right\}.
\end{align*}
Let $\dot{\bm{\Psi}}_{il}(\bm{\eta})$ denote the transpose of the $l$-th row of $\partial \bm{\Psi}(\calO_i; \bm{\eta})/\partial \bm{\eta}^\top$, and let $\ddot{\bm{\Psi}}_{il}(\bm{\eta})$ denote its derivative with respect to $\bm{\eta}^\top$. Since $\underline{\bm{\eta}}$ is an interior point of $\calH$ and $\widehat{\bm{\eta}} \xrightarrow{P} \underline{\bm{\eta}}$, the line segment between them lies in $\calH$ with probability tending to one. On this event, the mean-value inequality gives
\begin{align*}
    &\quad \sup_{0 \leq t \leq 1}\left\|I^{-1}\sum_{i=1}^I \dot{\bm{\Psi}}_{il}\{\underline{\bm{\eta}} + t(\widehat{\bm{\eta}} - \underline{\bm{\eta}})\} - I^{-1}\sum_{i=1}^I \dot{\bm{\Psi}}_{il}(\underline{\bm{\eta}})\right\| \displaybreak[0]\\
    &\leq \|\widehat{\bm{\eta}} - \underline{\bm{\eta}}\| I^{-1}\sum_{i=1}^I \sup_{\bm{\eta} \in \calH}\|\ddot{\bm{\Psi}}_{il}(\bm{\eta})\| \displaybreak[0]\\
    &= o_p(1)O_p(1) \displaybreak[0]\\
    &= o_p(1).
\end{align*}
Here, the average of the suprema is $O_p(1)$ by condition 2. The law of large numbers gives $I^{-1}\sum_{i=1}^I \dot{\bm{\Psi}}_{il}(\underline{\bm{\eta}}) = \bbE\{\dot{\bm{\Psi}}_{il}(\underline{\bm{\eta}})\} + o_p(1)$. Taking $t=1$ and applying these results to each row proves convergence of the empirical Jacobian.

We next establish asymptotic linearity using the Taylor-expansion argument underlying Theorem 5.41 of \citet{Vaart1998}. The uniform bound above also implies that the integrated Jacobian in the following expansion converges in probability to the expected Jacobian at $\underline{\bm{\eta}}$, which is invertible by condition 3. Thus, Taylor's formula in integral form gives, with probability tending to one,
\begin{align*}
    &\quad I^{1/2}(\widehat{\bm{\eta}} - \underline{\bm{\eta}}) \displaybreak[0]\\
    &= -\left\{I^{-1}\sum_{i=1}^I \int_0^1 \left.\frac{\partial \bm{\Psi}(\calO_i; \bm{\eta})}{\partial \bm{\eta}^\top}\right|_{\bm{\eta} = \underline{\bm{\eta}} + t(\widehat{\bm{\eta}} - \underline{\bm{\eta}})} \rmd t\right\}^{-1} I^{-1/2}\sum_{i=1}^I \bm{\Psi}(\calO_i; \underline{\bm{\eta}}) \displaybreak[0]\\
    &= I^{-1/2}\sum_{i=1}^I \mathrm{IF}(\calO_i; \underline{\bm{\eta}}) + o_p(1),
\end{align*}
which implies the asymptotic normality by the central limit theorem and Slutsky's theorem.

For consistency of the sandwich variance estimator, it remains to prove that $I^{-1}\sum_{i=1}^I \bm{\Psi}(\calO_i; \widehat{\bm{\eta}})\bm{\Psi}(\calO_i; \widehat{\bm{\eta}})^\top \xrightarrow{P} \bbE\{\bm{\Psi}(\calO; \underline{\bm{\eta}})\bm{\Psi}(\calO; \underline{\bm{\eta}})^\top\}$. Letting $\Psi_{il}(\bm{\eta})$ be the $l$-th entry of $\bm{\Psi}(\calO_i; \bm{\eta})$, the mean-value inequality gives
\begin{align*}
    &\quad \left\|I^{-1}\sum_{i=1}^I \Psi_{il}(\widehat{\bm{\eta}})\bm{\Psi}(\calO_i; \widehat{\bm{\eta}}) - I^{-1}\sum_{i=1}^I \Psi_{il}(\underline{\bm{\eta}})\bm{\Psi}(\calO_i; \underline{\bm{\eta}})\right\| \displaybreak[0]\\
    &\leq \|\widehat{\bm{\eta}} - \underline{\bm{\eta}}\| I^{-1}\sum_{i=1}^I \sup_{\bm{\eta} \in \calH}\left\|\bm{\Psi}(\calO_i; \bm{\eta})\dot{\bm{\Psi}}_{il}(\bm{\eta})^\top + \Psi_{il}(\bm{\eta})\frac{\partial \bm{\Psi}(\calO_i; \bm{\eta})}{\partial \bm{\eta}^\top}\right\| \displaybreak[0]\\
    &= o_p(1)O_p(1) \displaybreak[0]\\
    &= o_p(1).
\end{align*}
The average of the suprema is $O_p(1)$ because each product is bounded by the square of the common square-integrable envelope in condition 2. Combining this bound with the law of large numbers for $I^{-1}\sum_{i=1}^I \Psi_{il}(\underline{\bm{\eta}})\bm{\Psi}(\calO_i; \underline{\bm{\eta}})^\top$ proves convergence of the empirical second-moment matrix.

Finally, by the Continuous Mapping Theorem, we have
\begin{align*}
    &\quad I^{-1}\sum_{i=1}^I \widehat{\mathrm{IF}}(\calO_i; \widehat{\bm{\eta}})\widehat{\mathrm{IF}}(\calO_i; \widehat{\bm{\eta}})^\top \displaybreak[0]\\
    &= \left\{I^{-1}\sum_{i=1}^I \left.\frac{\partial \bm{\Psi}(\calO_i; \bm{\eta})}{\partial \bm{\eta}^\top}\right|_{\bm{\eta} = \widehat{\bm{\eta}}}\right\}^{-1} \left\{I^{-1}\sum_{i=1}^I \bm{\Psi}(\calO_i; \widehat{\bm{\eta}})\bm{\Psi}(\calO_i; \widehat{\bm{\eta}})^\top\right\} \left[\left\{I^{-1}\sum_{i=1}^I \left.\frac{\partial \bm{\Psi}(\calO_i; \bm{\eta})}{\partial \bm{\eta}^\top}\right|_{\bm{\eta} = \widehat{\bm{\eta}}}\right\}^{-1}\right]^\top \displaybreak[0]\\
    &= \left[\bbE\left\{\left.\frac{\partial \bm{\Psi}(\calO; \bm{\eta})}{\partial \bm{\eta}^\top}\right|_{\bm{\eta} = \underline{\bm{\eta}}}\right\} + o_p(1)\right]^{-1} \left[\bbE\{\bm{\Psi}(\calO; \underline{\bm{\eta}})\bm{\Psi}(\calO; \underline{\bm{\eta}})^\top\} + o_p(1)\right] \left(\left[\bbE\left\{\left.\frac{\partial \bm{\Psi}(\calO; \bm{\eta})}{\partial \bm{\eta}^\top}\right|_{\bm{\eta} = \underline{\bm{\eta}}}\right\} + o_p(1)\right]^{-1}\right)^\top \displaybreak[0]\\
    &= \bfV_{\bm{\eta}} + o_p(1),
\end{align*}
completing the proof.
\end{proof}
 
\subsection{Proof of Theorem 2 in the Main Paper}\label{subsec:proof_thm2}

Recall that
\begin{align*}
    \widehat{\textrm{RATE}}(\overline{\bfe}_{j-d+1:j}, \overline{\bm{0}}_j) = g(\widehat{\bm{\eta}}), \qquad g(\bm{\eta}) = \beta_d + \bfm_j^\top \bm{\beta}_{x,d}.
\end{align*}
The variance estimator is $\widehat V(j,d) = \nabla g(\widehat{\bm{\eta}})^\top \widehat{\bfV}_{\bm{\eta}} \nabla g(\widehat{\bm{\eta}})$, with $\widehat{\bfV}_{\bm{\eta}}$ defined in \eqref{eq:sandwich_supp}. The column gradient $\nabla g(\bm{\eta})$ has entry one for $\beta_d$, subvector $\bfm_j$ for $\bm{\beta}_{x,d}$, subvector $\bm{\beta}_{x,d}$ for $\bfm_j$, and zeros elsewhere.

Let $\bm{N}_i=(N_{i1},\ldots,N_{iJ})^\top$ and $N_i=\sum_{j=1}^J N_{ij}$. Let $\bfX_i$ and $\bm{R}_i$ collect $\bfX_{ijk}$ and $R_{ijk}^{\obs}$, respectively, for $j\in[J]$ and $k\in[N_{ij}]$. Write $\bm{\beta} \in \bbR^p$ for the fixed-effect coefficients in the order specified in $\bm{\theta}$, where $p=J+(J-1)(1+d_X)+d_X$. The correct specification condition requires that, for some $\bm{\beta}^*$, the following equality holds for each recruited outcome,
\begin{align}\label{eq:correct_spec}
    \bbE(Y_{ijk}^{\obs} \mid \overline{\bfZ}_{iJ}, \bfX_i, \bm{R}_i, \bm{N}_i) = \beta_{0j}^* + \sum_{d'=1}^{J-1} \bbone(D_{ij} = d')\beta_{d'}^* + \bfX_{ijk}^\top \bm{\beta}_x^* + \sum_{d'=1}^{J-1} \bbone(D_{ij} = d')\bfX_{ijk}^\top \bm{\beta}_{x,d'}^*.
\end{align}
This condition specifies the recruited-outcome mean given the cluster's treatment assignment, covariates, recruitment indicators, and period-specific source population sizes. The covariance structure and outcome distribution may be misspecified, subject to the regularity conditions.

\begin{theorem}\label{thm:asymptotics_supp}
    Suppose Assumptions~\ref{asp:sutva}--\ref{asp:ignorable_recruit_obs} and \ref{asp:positivity}, the regularity conditions (R1)--(R4) in Section~\ref{subsec:regularity}, and the correct specification condition \eqref{eq:correct_spec} hold. Then, even when the random-effects structure and the residual distribution are misspecified,
    \begin{align*}
        \{\widehat{V}(j,d)\}^{-1/2}\big\{\widehat{\textrm{RATE}}(\overline{\bfe}_{j-d+1:j}, \overline{\bm{0}}_j) - \textrm{RATE}(\overline{\bfe}_{j-d+1:j}, \overline{\bm{0}}_j)\big\} \xrightarrow{d} \calN(0, 1), \quad \text{as} \quad I \to \infty.
    \end{align*}
\end{theorem}

\begin{proof}
Fix a period $j \in [J]$ and an exposure duration $d \geq 1$ such that $\overline{\bfe}_{j-d+1:j}, \overline{\bm{0}}_j \in \calZ_j$. By Assumption~\ref{asp:superpop}, conditions (R1)--(R3), and Lemma~\ref{lem:m_estimation},
\begin{align*}
    \widehat{\bm{\eta}} \xrightarrow{P} \underline{\bm{\eta}}, \qquad I^{1/2}(\widehat{\bm{\eta}} - \underline{\bm{\eta}}) \xrightarrow{d} \calN(\bzero,\bfV_{\bm{\eta}}), \qquad I\widehat{\bfV}_{\bm{\eta}} \xrightarrow{P} \bfV_{\bm{\eta}}.
\end{align*}
It remains to show that $g(\underline{\bm{\eta}})=\textrm{RATE}(\overline{\bfe}_{j-d+1:j},\overline{\bm{0}}_j)$.

Write $n_{ij}=\sum_{k=1}^{N_{ij}}R_{ijk}^{\obs}$ and $M_i=\sum_{j=1}^J n_{ij}$ for the numbers of recruited patients in period $j$ and across periods, respectively. Let $\bfY_i \in \bbR^{N_i}$ stack the outcomes by period and individual, with zero entries for nonrecruited individuals. Let $\bfL_i \in \bbR^{N_i\times M_i}$ have the standard basis vectors for recruited entries as its columns, in the same order. Then $\bfY_i^{\obs} = \bfL_i^\top \bfY_i \in \bbR^{M_i}$ contains the recruited outcomes. Let $\bfQ_i \in \bbR^{N_i\times p}$ be the design matrix of \eqref{eq:ancova2_supp}, with rows in the same order as $\bfY_i$ and columns in the order of $\bm{\beta}$. The Gaussian working model is
\begin{align*}
    \bfY_i^{\obs} \mid \overline{\bfZ}_{iJ}, \bfX_i, \bm{R}_i, \bm{N}_i \sim \calN(\bfL_i^\top \bfQ_i\bm{\beta},\bfL_i^\top\bfSigma_i\bfL_i),
\end{align*}
where
\begin{align*}
    \bfSigma_i &= \tau^2\bfone_{N_i}\bfone_{N_i}^\top + \kappa^2\bfC_i + \sigma^2\bfI_{N_i}, \\
    \bfC_i &= \operatorname{diag}\big(\bfone_{N_{i1}}\bfone_{N_{i1}}^\top,\ldots,\bfone_{N_{iJ}}\bfone_{N_{iJ}}^\top\big).
\end{align*}
Here, $\bfC_i$ is block diagonal with one block for each period, and $\bfone_q$ and $\bfI_q$ denote the vector of ones and identity matrix of dimension $q$. The working parameter space satisfies $\sigma^2>0$ and $\tau^2,\kappa^2\geq0$. For the exchangeable working model, fix $\kappa^2=0$ and estimate $\bm{\theta}=(\bm{\beta}^\top,\tau^2,\sigma^2)^\top$. For the independence working model, fix $\tau^2=\kappa^2=0$ and estimate $\bm{\theta}=(\bm{\beta}^\top,\sigma^2)^\top$. In each case, $\bm{\psi}$ contains the score equations for the parameters in $\bm{\theta}$, and the estimating equation for $\bfm_j$ is unchanged. Conditions (R1)--(R4) apply to the joint parameter vector $\bm{\eta}=(\bm{\theta}^\top,\bfm_j^\top)^\top$.

For $M_i>0$, $\bfL_i^\top\bfL_i=\bfI_{M_i}$ and $\bfL_i^\top\bfSigma_i\bfL_i$ is a positive definite $M_i\times M_i$ matrix. Define $\bfV_i = \bfL_i(\bfL_i^\top\bfSigma_i\bfL_i)^{-1}\bfL_i^\top \in \bbR^{N_i\times N_i}$. Empty clusters contribute zero to the score, and their $\bfV_i$ and expressions involving selected covariance inverses are interpreted as zero. Differentiating the Gaussian log-likelihood with respect to $\bm{\beta}$, $\tau^2$, $\kappa^2$, and $\sigma^2$, and multiplying the score by two, gives
\begin{align}\label{eq:psi_supp}
    \bm{\psi}(\calO_i;\bm{\theta}) = \left(\begin{array}{c}
        2\bfQ_i^\top\bfV_i(\bfY_i-\bfQ_i\bm{\beta}) \\
        -\bfone_{N_i}^\top\bfV_i\bfone_{N_i} + (\bfY_i-\bfQ_i\bm{\beta})^\top\bfV_i\bfone_{N_i}\bfone_{N_i}^\top\bfV_i(\bfY_i-\bfQ_i\bm{\beta}) \\
        -\mathrm{tr}\{\bfV_i\bfC_i\} + (\bfY_i-\bfQ_i\bm{\beta})^\top\bfV_i\bfC_i\bfV_i(\bfY_i-\bfQ_i\bm{\beta}) \\
        -\mathrm{tr}(\bfV_i) + (\bfY_i-\bfQ_i\bm{\beta})^\top\bfV_i^2(\bfY_i-\bfQ_i\bm{\beta})
    \end{array}\right),
\end{align}
with the last three entries corresponding to $(\tau^2,\kappa^2,\sigma^2)$. This fixed rescaling leaves the estimating-equation solution and sandwich variance unchanged. Although we express the score in~\eqref{eq:psi_supp} using the full source population, its evaluation requires only the recruited outcomes $\bfL_i^\top\bfY_i$, the corresponding design matrix $\bfL_i^\top\bfQ_i$, and the working covariance matrix $\bfL_i^\top\bfSigma_i\bfL_i$. The latter depends on the recruited sample sizes $n_{ij}$ and the variance parameters and can therefore be constructed without knowledge of $N_{ij}$. The score depends on $\bm{\beta}$ only through the recruited-outcome residuals $\bfL_i^\top(\bfY_i-\bfQ_i\bm{\beta})$. Let $\underline{\bfV}_i$ and $\underline{\bfSigma}_i$ denote evaluation at the population variance parameters. The coefficient component of the population estimating equation gives
\begin{align}\label{eq:mean_block}
    \bbE\{2\bfQ_i^\top\underline{\bfV}_i(\bfY_i-\bfQ_i\underline{\bm{\beta}})\} = \bzero.
\end{align}
Since $\bfQ_i$ and $\underline{\bfV}_i$ are functions of $(\overline{\bfZ}_{iJ},\bfX_i,\bm{R}_i,\bm{N}_i)$, condition~\eqref{eq:correct_spec} and iterated expectation imply
\begin{align}\label{eq:mean_block_star}
    &\quad \bbE\{2\bfQ_i^\top\underline{\bfV}_i(\bfY_i-\bfQ_i\bm{\beta}^*)\} \nonumber \displaybreak[0]\\
    &= \bbE\left[2\bfQ_i^\top\bfL_i(\bfL_i^\top\underline{\bfSigma}_i\bfL_i)^{-1}\bbE\{\bfL_i^\top(\bfY_i-\bfQ_i\bm{\beta}^*)\mid\overline{\bfZ}_{iJ},\bfX_i,\bm{R}_i,\bm{N}_i\}\right] = \bzero.
\end{align}
Using \eqref{eq:mean_block_star} and \eqref{eq:mean_block}, we obtain
\begin{align*}
    &\quad \bbE(\bfQ_i^\top\underline{\bfV}_i\bfQ_i)(\underline{\bm{\beta}}-\bm{\beta}^*) \displaybreak[0]\\
    &= \bbE\left[\bfQ_i^\top\underline{\bfV}_i\{(\bfY_i-\bfQ_i\bm{\beta}^*)-(\bfY_i-\bfQ_i\underline{\bm{\beta}})\}\right] \displaybreak[0]\\
    &= \frac{1}{2}\bbE\{2\bfQ_i^\top\underline{\bfV}_i(\bfY_i-\bfQ_i\bm{\beta}^*)\} - \frac{1}{2}\bbE\{2\bfQ_i^\top\underline{\bfV}_i(\bfY_i-\bfQ_i\underline{\bm{\beta}})\} \displaybreak[0]\\
    &= \bzero.
\end{align*}
Multiplying this zero vector on the left by $(\underline{\bm{\beta}}-\bm{\beta}^*)^\top$ and using the definition of $\underline{\bfV}_i$ gives
\begin{align*}
    0
    &= (\underline{\bm{\beta}}-\bm{\beta}^*)^\top\bbE(\bfQ_i^\top\underline{\bfV}_i\bfQ_i)(\underline{\bm{\beta}}-\bm{\beta}^*) \displaybreak[0]\\
    &= \bbE\left[\{\bfQ_i(\underline{\bm{\beta}}-\bm{\beta}^*)\}^\top\underline{\bfV}_i\{\bfQ_i(\underline{\bm{\beta}}-\bm{\beta}^*)\}\right] \displaybreak[0]\\
    &= \bbE\left[\{\bfL_i^\top\bfQ_i(\underline{\bm{\beta}}-\bm{\beta}^*)\}^\top(\bfL_i^\top\underline{\bfSigma}_i\bfL_i)^{-1}\{\bfL_i^\top\bfQ_i(\underline{\bm{\beta}}-\bm{\beta}^*)\}\right].
\end{align*}
The scalar inside the last expectation is nonnegative and vanishes only when $\bfL_i^\top\bfQ_i(\underline{\bm{\beta}}-\bm{\beta}^*)=\bzero$ for a nonempty cluster. Its expectation is zero, hence this equality holds almost surely. Replacing $\underline{\bm{\beta}}$ by $\underline{\bm{\beta}}+t(\bm{\beta}^*-\underline{\bm{\beta}})$, with all other parameters fixed, therefore leaves the recruited-outcome residuals unchanged for any sufficiently small $t>0$. Every component of the Gaussian score is unchanged, and $\bm{\phi}$ does not depend on $\bm{\beta}$. The parameter vector lies in $\calH$ because $\underline{\bm{\eta}}$ is an interior point. If $\underline{\bm{\beta}}\ne\bm{\beta}^*$, this would give another root of the population estimating equation, contradicting (R1). Thus $\underline{\bm{\beta}}=\bm{\beta}^*$.

For the standardization mean, the population equation for $\bm{\phi}$ gives
\begin{align*}
    \underline{\bfm}_j
    &= \frac{\bbE\left\{\sum_{k=1}^{N_{ij}}R_{ijk}^{\obs}\bbone(D_{ij}=0)\bfX_{ijk}\right\}}{\bbE\left\{\sum_{k=1}^{N_{ij}}R_{ijk}^{\obs}\bbone(D_{ij}=0)\right\}} \displaybreak[0]\\
    &= \frac{\bbE\left\{\sum_{k=1}^{N_{ij}}R_{ijk}(\overline{\bm{0}}_j)\bfX_{ijk}\right\}}{\bbE\left\{\sum_{k=1}^{N_{ij}}R_{ijk}(\overline{\bm{0}}_j)\right\}}
        \tag{Assumptions~\ref{asp:consistency} and \ref{asp:randomization}} \displaybreak[0]\\
    &= \frac{\bbE\{N_{ij} R_{ijk}(\overline{\bm{0}}_j)\bfX_{ijk}\}}{\bbE\{N_{ij} R_{ijk}(\overline{\bm{0}}_j)\}}
        \tag{Assumption~\ref{asp:superpop}} \displaybreak[0]\\
    &= \frac{\bbE\{N_{ij}\bfX_{ijk}\mid R_{ijk}(\overline{\bm{0}}_j)=1\}}{\bbE\{N_{ij}\mid R_{ijk}(\overline{\bm{0}}_j)=1\}}
        \tag{Definition of conditional expectation} \displaybreak[0]\\
    &= \bbE\{\bfX_{ijk}\mid R_{ijk}(\overline{\bm{0}}_j)=1\}
        \tag{Assumption~\ref{asp:superpop}} \displaybreak[0]\\
    &= \bbE(\bfX_{ijk}\mid R_{ijk}^{\obs}=1,\overline{\bfZ}_{ij}=\overline{\bm{0}}_j).
        \tag{Assumptions~\ref{asp:consistency} and \ref{asp:randomization}}
\end{align*}
The third equality uses identical distribution conditional on $N_{ij}$, and the fifth uses $\bfX_{ijk}\perp N_{ij}\mid R_{ijk}(\overline{\bm{0}}_j)=1$, which follows from Assumption~\ref{asp:superpop}.

By condition~\eqref{eq:correct_spec} and iterated expectation, for almost every $\bfx$ under the covariate distribution of patients recruited under the reference history,
\begin{align*}
    \bbE(Y_{ijk}^{\obs}\mid\bfX_{ijk}=\bfx,R_{ijk}^{\obs}=1,\overline{\bfZ}_{ij}=\overline{\bfe}_{j-d+1:j})
    &= \beta_{0j}^*+\beta_d^*+\bfx^\top(\bm{\beta}_x^*+\bm{\beta}_{x,d}^*), \displaybreak[0]\\
    \bbE(Y_{ijk}^{\obs}\mid\bfX_{ijk}=\bfx,R_{ijk}^{\obs}=1,\overline{\bfZ}_{ij}=\overline{\bm{0}}_j)
    &= \beta_{0j}^*+\bfx^\top\bm{\beta}_x^*.
\end{align*}
Assumptions~\ref{asp:randomization} and \ref{asp:positivity} ensure the required overlap. Substituting into \eqref{eq:rate_id_ir} and applying iterated expectation to the reference-history mean gives
\begin{align*}
    \textrm{RATE}(\overline{\bfe}_{j-d+1:j},\overline{\bm{0}}_j) = \int\{\beta_d^*+\bfx^\top\bm{\beta}_{x,d}^*\}f(\bfx\mid R_{ijk}^{\obs}=1,\overline{\bfZ}_{ij}=\overline{\bm{0}}_j)\rmd\bfx  = \beta_d^*+\underline{\bfm}_j^\top\bm{\beta}_{x,d}^*  = g(\underline{\bm{\eta}}).
\end{align*}
Since $g$ is continuously differentiable, the delta method gives
\begin{align*}
    I^{1/2}\{g(\widehat{\bm{\eta}})-g(\underline{\bm{\eta}})\} \xrightarrow{d} \calN\left(0,\nabla g(\underline{\bm{\eta}})^\top\bfV_{\bm{\eta}}\nabla g(\underline{\bm{\eta}})\right).
\end{align*}
Consistency of $\widehat{\bm{\eta}}$ and the sandwich estimator, together with continuity of $\nabla g$, gives
\begin{align*}
    I\widehat V(j,d) = \nabla g(\widehat{\bm{\eta}})^\top(I\widehat{\bfV}_{\bm{\eta}})\nabla g(\widehat{\bm{\eta}}) \xrightarrow{P} \nabla g(\underline{\bm{\eta}})^\top\bfV_{\bm{\eta}}\nabla g(\underline{\bm{\eta}}).
\end{align*}
The limit is positive by (R4). The stated result follows from Slutsky's theorem and $g(\underline{\bm{\eta}})=\textrm{RATE}(\overline{\bfe}_{j-d+1:j},\overline{\bm{0}}_j)$.
\end{proof}

\subsection{Small-Sample Bias Corrections and Degrees of Freedom}\label{subsec:bias_df}

For inference on the RATE using the g-formula, we (i) derive the uncorrected model-robust variance estimator, (ii) describe the Mancl--DeRouen and Fay--Graubard corrections, and (iii) approximate the smoothed and unsmoothed degrees of freedom (Dof) for each variance estimator.

Recall from Section~\ref{subsec:proof_thm2} that the g-formula estimator of the RATE at $(j,d)$ is $g(\widehat{\bm{\eta}})=\widehat{\beta}_d+\overline{\bfX}_{0j}^\top\widehat{\bm{\beta}}_{x,d}$. The model-robust variance accounts for the joint variability of the estimated regression coefficients and $\overline{\bfX}_{0j}$, the sample covariate mean of patients recruited under control in period $j$.

Let $\bfQ_i^{\obs}=\bfL_i^\top\bfQ_i$ and $\widehat{\bfSigma}_i^{\obs}=\bfL_i^\top\widehat{\bfSigma}_i\bfL_i$, where $\widehat{\bfSigma}_i$ is $\bfSigma_i$ evaluated at the estimated variance parameters. Write $\widehat{\bm{r}}_i=\bfY_i^{\obs}-\bfQ_i^{\obs}\widehat{\bm{\beta}}$ for the residual vector and let $\bm{K}_i=(\bfQ_i^{\obs})^\top(\widehat{\bfSigma}_i^{\obs})^{-1}$, $\widehat{\bfB}_i=\bm{K}_i\bfQ_i^{\obs}$, and $\widehat{\bfB}=\sum_{i=1}^I\widehat{\bfB}_i$. In period $j$, let $n_{ij}^0=\bbone(D_{ij}=0)n_{ij}$ denote the number of patients recruited under control in cluster $i$ and let $n_j^0=\sum_{i=1}^I n_{ij}^0$. We require $\widehat{\bfB}$ to be nonsingular and $n_j^0>0$. Empty clusters contribute zero to the estimating equations.

We use the $\bm{\beta}$ component of \eqref{eq:psi_supp} divided by two and the estimating function for $\bfm_j$ in \eqref{eq:phi_supp}. With the variance parameters held at their estimates, the first depends only on $\bm{\beta}$ and the second only on $\bfm_j$. Thus, the Jacobian of the summed estimating equations is block diagonal with blocks $-\widehat{\bfB}$ and $-n_j^0\bfI_{d_X}$.

Let $\bfa_{jd}=\nabla_{\bm{\beta}}g(\widehat{\bm{\eta}})$, with entry one for $\beta_d$, subvector $\overline{\bfX}_{0j}$ for $\bm{\beta}_{x,d}$, and zeros elsewhere. We write the contribution of cluster $i$ to the estimating equations at $\widehat{\bm{\eta}}$ and the corresponding contrast vector as
\begin{align*}
    \widehat{\bm{U}}_i
    &= \begin{pmatrix}
        \bm{K}_i\widehat{\bm{r}}_i \\
        \bm{\phi}(\calO_i;\overline{\bfX}_{0j})
    \end{pmatrix},
    \qquad
    \bm{c} = \begin{pmatrix}
        \widehat{\bfB}^{-1}\bfa_{jd} \\
        \widehat{\bm{\beta}}_{x,d}/n_j^0
    \end{pmatrix}.
\end{align*}
Applying the delta method gives the model-robust variance estimator with no small-sample correction (NC)
\begin{align*}
    \widehat V_{\mathrm{NC}}(j,d)
    &= \sum_{i=1}^I \left\{
        \bfa_{jd}^\top\widehat{\bfB}^{-1}\bm{K}_i\widehat{\bm{r}}_i
        + \frac{\widehat{\bm{\beta}}_{x,d}^\top
        \bm{\phi}(\calO_i;\overline{\bfX}_{0j})}{n_j^0}
    \right\}^2
    = \sum_{i=1}^I(\bm{c}^\top\widehat{\bm{U}}_i)^2.
\end{align*}
The two terms inside the braces account for estimation of $\bm{\beta}$ and $\bfm_j$, respectively, and their cross product accounts for the covariance between the two contributions. Here, $\bm{c}^\top\widehat{\bm{U}}_i$ is $I^{-1}$ times the estimated influence function for $g$ based on these two equations.

Under the conditional mean specification in \eqref{eq:correct_spec}, the expected derivative of the score for $\bm{\beta}$ with respect to the variance parameters is zero at the population root. Thus, under conditions (R1)--(R4), $\widehat V_{\mathrm{NC}}(j,d)-\widehat V(j,d)=o_p(I^{-1})$, where $\widehat V(j,d)$ is the full sandwich variance estimator in Section~\ref{subsec:proof_thm2}.

To reduce small-sample bias in $\widehat V_{\mathrm{NC}}(j,d)$, we adjust both components of $\widehat{\bm{U}}_i$ using the Mancl--DeRouen (MD) or Fay--Graubard (FG) correction \citep{Mancl2001,Fay2001}. For cluster $i$, the block diagonal leverage matrix is $\bm{T}_i=\operatorname{diag}\{\widehat{\bfB}_i\widehat{\bfB}^{-1},(n_{ij}^0/n_j^0)\bfI_{d_X}\}$. We write the three variance estimators as $\widehat V_{\bm{A}}(j,d)=\sum_{i=1}^I(\bm{c}^\top\bm{A}_i\widehat{\bm{U}}_i)^2$, where
\begin{align*}
    \bm{A}_i &=
    \begin{cases}
        \bfI_{p+d_X}, & \text{NC}, \\[2pt]
        (\bfI_{p+d_X}-\bm{T}_i)^{-1}, & \text{MD}, \\[3pt]
        \displaystyle\operatorname{diag}_{k=1,\ldots,p+d_X}
        \left[\{1-\min(0.75,[\bm{T}_i]_{kk})\}^{-1/2}\right],
        & \text{FG}.
    \end{cases}
\end{align*}

For MD, adjusting the first block of $\widehat{\bm{U}}_i$ is equivalent to multiplying the residual vector by $(\bfI_{M_i}-\bm{P}_i)^{-1}$, where $\bm{P}_i=\bfQ_i^{\obs}\widehat{\bfB}^{-1}\bm{K}_i$. This follows from the identity $(\bfI_p-\widehat{\bfB}_i\widehat{\bfB}^{-1})^{-1}\bm{K}_i=\bm{K}_i(\bfI_{M_i}-\bm{P}_i)^{-1}$. The second block is multiplied by $(1-n_{ij}^0/n_j^0)^{-1}$. The MD correction requires $\widehat{\bfB}-\widehat{\bfB}_i$ to be nonsingular and $n_{ij}^0<n_j^0$ for each cluster. For the FG correction, we cap the diagonal elements of $\bm{T}_i$ at $0.75$ so that each adjustment factor is at most $2$. Under the stated regularity conditions, both corrections preserve the first-order consistency of the variance estimator.

Clusters can contribute unequally to the RATE estimate. For example, only clusters with $n_{ij}^0>0$ contribute to $\overline{\bfX}_{0j}$. To account for these differences, we use the moment-matching approach of \citet{Fay2001} to approximate the Dof separately for each $(j,d)$ and variance estimator.

Let $\bm{U}_i$ denote the counterpart of $\widehat{\bm{U}}_i$ evaluated at the population root $\underline{\bm{\eta}}$, and let $\bm{U}=(\bm{U}_1^\top,\ldots,\bm{U}_I^\top)^\top$. Estimating $\bm{\beta}$ and $\bfm_j$ induces dependence among the fitted scores. To account for this dependence, we use the approximation $\widehat{\bm{U}}_i\approx\bm{U}_i-\bm{T}_i\sum_{i'=1}^I\bm{U}_{i'}$, holding the fitted gradient, variance parameters, and adjustment matrices fixed. Let $\bm{G}$ have $(i,i')$ block $\bbone(i=i')\bfI_{p+d_X}-\bm{T}_i$ and let $\bm{M}$ be block diagonal with blocks $\bm{A}_i^\top\bm{c}\bm{c}^\top\bm{A}_i$. Then $\widehat V_{\bm{A}}(j,d)\approx\bm{U}^\top\bm{G}^\top\bm{M}\bm{G}\bm{U}$. The transpose of $\bm{A}_i$ is needed because the MD adjustment need not be symmetric.

To approximate the moments of this quadratic form, we consider two estimates of the covariance matrix of $\bm{U}_i$. The unsmoothed estimate is $\widehat{\bm{\Omega}}_i=\bm{A}_i\widehat{\bm{U}}_i\widehat{\bm{U}}_i^\top\bm{A}_i^\top$. The smoothed estimate is $\widetilde{\bm{\Omega}}_i=s_i\sum_{i'=1}^I\widehat{\bm{\Omega}}_{i'}$, where $s_i$ is proportional to the increase in the working variance when cluster $i$ is removed. Specifically, let $\widehat{\bfS}_X$ denote the sample covariance matrix of the baseline covariates among patients recruited under control in period $j$. We use $\widehat{\bfS}_X/n_j^0$ as a working covariance for $\overline{\bfX}_{0j}$ under independence. Holding $\bfa_{jd}$, $\widehat{\bm{\beta}}_{x,d}$, and the estimated covariance matrices fixed gives
\begin{align*}
    s_i &\propto
    \bfa_{jd}^\top\left\{(\widehat{\bfB}-\widehat{\bfB}_i)^{-1}
    -\widehat{\bfB}^{-1}\right\}\bfa_{jd}
    +\widehat{\bm{\beta}}_{x,d}^\top\widehat{\bfS}_X
    \widehat{\bm{\beta}}_{x,d}
    \left(\frac{1}{n_j^0-n_{ij}^0}-\frac{1}{n_j^0}\right).
\end{align*}
The two terms correspond to the increases in the working variance due to estimation of $\bm{\beta}$ and $\bfm_j$, respectively. The second term is zero when $n_{ij}^0=0$. Smoothing requires the same nonsingularity and recruitment conditions as the MD correction. We normalize the weights to sum to one, provided the quantities on the right are finite and nonnegative with a positive sum. We use working independence only to construct the weights. Smoothing affects the Dof calculation but leaves the model-robust variance estimator $\widehat V_{\bm{A}}(j,d)$ unchanged.

Let $\widetilde{\bm{\Omega}}$ and $\widehat{\bm{\Omega}}$ be block diagonal with blocks $\widetilde{\bm{\Omega}}_i$ and $\widehat{\bm{\Omega}}_i$, respectively. We approximate $\bm{U}$ by a mean-zero Gaussian vector and match the first two moments of the quadratic form to those of a scaled chi-square distribution \citep{Satterthwaite1946}. Provided the corresponding denominators are positive, the smoothed and unsmoothed Dof are given by
\begin{align*}
    \nu_{\mathrm{S}}(j,d)
    &= \frac{\{\mathrm{tr}(\widetilde{\bm{\Omega}}\bm{G}^\top\bm{M}\bm{G})\}^2}
    {\mathrm{tr}\{(\widetilde{\bm{\Omega}}\bm{G}^\top\bm{M}\bm{G})^2\}},
    \qquad
    \nu_{\mathrm{U}}(j,d)
    = \frac{\{\mathrm{tr}(\widehat{\bm{\Omega}}\bm{G}^\top\bm{M}\bm{G})\}^2}
    {\mathrm{tr}\{(\widehat{\bm{\Omega}}\bm{G}^\top\bm{M}\bm{G})^2\}}.
\end{align*}
The adjustment $\bm{A}_i$ specifies the variance estimator in $\bm{M}$ and corrects the outer product of the fitted scores in $\widehat{\bm{\Omega}}_i$.

For complete data, we set the Dof $\nu_{c,jd}$ to $I-2$, $\nu_{\mathrm{S}}(j,d)$, or $\nu_{\mathrm{U}}(j,d)$ and obtain the approximate $95\%$ confidence interval for the RATE as
\begin{align*}
    \widehat{\textrm{RATE}}(\overline{\bfe}_{j-d+1:j},\overline{\bm{0}}_j)
    \ \pm\ t_{\nu_{c,jd},\,0.975}\{\widehat V_{\bm{A}}(j,d)\}^{1/2}.
\end{align*}
For multiple imputation, we denote the smoothed and unsmoothed Dof in completed dataset $m$ by $\nu_{\mathrm{S},m}(j,d)$ and $\nu_{\mathrm{U},m}(j,d)$, respectively. Section~\ref{sec:supp_sim_mi} describes how these values are used to obtain the Dof $\nu_{jd}$ after multiple imputation.

\section{Sensitivity Analysis for the Ignorable Recruitment Assumption}\label{sec:sa_gamma}

Fix a period $j \in [J]$ and two treatment histories $\overline{\bfz}_j, \overline{\bfz}_j^\prime \in \calZ_j$ with $\overline{\bfz}_j \succeq \overline{\bfz}_j^\prime$. Define the recruitment-probability ratio
\begin{align*}
    \delta(\bfx, \overline{\bfz}_j, \overline{\bfz}_j^\prime) = \frac{\bbP(R_{ijk}^{\obs} = 1 \mid \bfX_{ijk} = \bfx, \overline{\bfZ}_{ij} = \overline{\bfz}_j)}{\bbP(R_{ijk}^{\obs} = 1 \mid \bfX_{ijk} = \bfx, \overline{\bfZ}_{ij} = \overline{\bfz}_j^\prime)},
\end{align*}
which is positive under Assumption~\ref{asp:positivity}.

\begin{assumption}\label{asp:latent_ignorable}
For any period $j\in[J]$ and any two histories $\overline{\bfz}_j,\overline{\bfz}_j^\prime\in\calZ_j$ with $\overline{\bfz}_j\succeq\overline{\bfz}_j^\prime$, there exists a latent variable $U_{ijk}$ such that Assumptions~\ref{asp:superpop} and~\ref{asp:randomization} continue to hold when $U_{ijk}$ is included in $\overline{\bfW}_i$, and the following conditions hold.
\begin{enumerate}
    \item[(i)] (\emph{Latent ignorability}) For $\overline{\bfZ}_{ij} \in \{\overline{\bfz}_j, \overline{\bfz}_j^\prime\}$,
    \begin{align*}
        \bbP(R_{ijk}^{\obs} = 1 \mid Y_{ijk}(\overline{\bfz}_j), \bfX_{ijk}, U_{ijk}, \overline{\bfZ}_{ij}) = \bbP(R_{ijk}^{\obs} = 1 \mid \bfX_{ijk}, U_{ijk}, \overline{\bfZ}_{ij}).
    \end{align*}
    \item[(ii)] (\emph{Latent positivity}) For $\overline{\bfz} \in \{\overline{\bfz}_j, \overline{\bfz}_j^\prime\}$, $\bbP(R_{ijk}^{\obs} = 1 \mid \bfX_{ijk}, U_{ijk}, \overline{\bfZ}_{ij} = \overline{\bfz}) > 0$ almost surely.
    \item[(iii)] (\emph{$\Gamma$-bounded violation}) For a fixed $1 \leq \Gamma < \infty$, define
    \begin{align*}
        \delta^\ast(\bfx, u, \overline{\bfz}_j, \overline{\bfz}_j^\prime) &= \frac{\bbP(R_{ijk}^{\obs} = 1 \mid \bfX_{ijk} = \bfx, U_{ijk} = u, \overline{\bfZ}_{ij} = \overline{\bfz}_j)}{\bbP(R_{ijk}^{\obs} = 1 \mid \bfX_{ijk} = \bfx, U_{ijk} = u, \overline{\bfZ}_{ij} = \overline{\bfz}_j^\prime)}, \displaybreak[0]\\
        \rho(\bfx, u, \overline{\bfz}_j, \overline{\bfz}_j^\prime) &= \frac{\delta(\bfx, \overline{\bfz}_j, \overline{\bfz}_j^\prime)}{\delta^\ast(\bfx, u, \overline{\bfz}_j, \overline{\bfz}_j^\prime)}.
    \end{align*}
    Then $\Gamma^{-1} \leq \rho(\bfX_{ijk}, U_{ijk}, \overline{\bfz}_j, \overline{\bfz}_j^\prime) \leq \Gamma$ almost surely.
\end{enumerate}
\end{assumption}

\begin{lemma}\label{lem:tilt}
Under Assumptions~\ref{asp:sutva}--\ref{asp:monotonicity}, \ref{asp:positivity}, and~\ref{asp:latent_ignorable},
\begin{align*}
    \bbE\{Y_{ijk}(\overline{\bfz}_j) \mid \bfX_{ijk} = \bfx, S_{ijk}(\overline{\bfz}_j, \overline{\bfz}_j^\prime) = \texttt{ar}\} &= \bbE\{\rho(\bfx, U_{ijk}, \overline{\bfz}_j, \overline{\bfz}_j^\prime)Y_{ijk}^{\obs} \mid \bfX_{ijk} = \bfx, R_{ijk}^{\obs} = 1, \overline{\bfZ}_{ij} = \overline{\bfz}_j\},
\end{align*}
and $\bbE\{\rho(\bfx, U_{ijk}, \overline{\bfz}_j, \overline{\bfz}_j^\prime) \mid \bfX_{ijk} = \bfx, R_{ijk}^{\obs} = 1, \overline{\bfZ}_{ij} = \overline{\bfz}_j\} = 1$.
\end{lemma}

\begin{proof}
For either history $\overline{\bfz}^\ast \in \{\overline{\bfz}_j,\overline{\bfz}_j^\prime\}$,
\begin{align*}
    \bbP\{R_{ijk}(\overline{\bfz}^\ast)=1 \mid Y_{ijk}(\overline{\bfz}_j),\bfX_{ijk},U_{ijk}\} &= \bbP\{R_{ijk}(\overline{\bfz}^\ast)=1 \mid Y_{ijk}(\overline{\bfz}_j),\bfX_{ijk},U_{ijk},\overline{\bfZ}_{ij}=\overline{\bfz}^\ast\}
        \tag{Assumption~\ref{asp:randomization}} \displaybreak[0]\\
    &= \bbP(R_{ijk}^{\obs}=1 \mid Y_{ijk}(\overline{\bfz}_j),\bfX_{ijk},U_{ijk},\overline{\bfZ}_{ij}=\overline{\bfz}^\ast)
        \tag{Assumption~\ref{asp:consistency}} \displaybreak[0]\\
    &= \bbP(R_{ijk}^{\obs}=1 \mid \bfX_{ijk},U_{ijk},\overline{\bfZ}_{ij}=\overline{\bfz}^\ast)
        \tag{Assumption~\ref{asp:latent_ignorable}(i)} \displaybreak[0]\\
    &= \bbP\{R_{ijk}(\overline{\bfz}^\ast)=1 \mid \bfX_{ijk},U_{ijk},\overline{\bfZ}_{ij}=\overline{\bfz}^\ast\}
        \tag{Assumption~\ref{asp:consistency}} \displaybreak[0]\\
    &= \bbP\{R_{ijk}(\overline{\bfz}^\ast)=1 \mid \bfX_{ijk},U_{ijk}\}.
        \tag{Assumption~\ref{asp:randomization}}
\end{align*}
Thus, $R_{ijk}(\overline{\bfz}^\ast)\perp Y_{ijk}(\overline{\bfz}_j)\mid\bfX_{ijk},U_{ijk}$ for either history. It follows that
\begin{align*}
    \bbE\{Y_{ijk}(\overline{\bfz}_j) \mid \bfX_{ijk}=\bfx,U_{ijk}=u,S_{ijk}(\overline{\bfz}_j,\overline{\bfz}_j^\prime)=\texttt{ar}\} &= \bbE\{Y_{ijk}(\overline{\bfz}_j) \mid \bfX_{ijk}=\bfx,U_{ijk}=u,R_{ijk}(\overline{\bfz}_j^\prime)=1\}
        \tag{Assumption~\ref{asp:monotonicity}} \displaybreak[0]\\
    &= \bbE\{Y_{ijk}(\overline{\bfz}_j) \mid \bfX_{ijk}=\bfx,U_{ijk}=u\}
        \tag{Conditional independence} \displaybreak[0]\\
    &= \bbE\{Y_{ijk}(\overline{\bfz}_j) \mid \bfX_{ijk}=\bfx,U_{ijk}=u,R_{ijk}(\overline{\bfz}_j)=1\}
        \tag{Conditional independence} \displaybreak[0]\\
    &= \bbE\{Y_{ijk}(\overline{\bfz}_j) \mid \bfX_{ijk}=\bfx,U_{ijk}=u,R_{ijk}(\overline{\bfz}_j)=1,\overline{\bfZ}_{ij}=\overline{\bfz}_j\}
        \tag{Assumption~\ref{asp:randomization}} \displaybreak[0]\\
    &= \bbE(Y_{ijk}^{\obs} \mid \bfX_{ijk}=\bfx,U_{ijk}=u,R_{ijk}^{\obs}=1,\overline{\bfZ}_{ij}=\overline{\bfz}_j).
        \tag{Assumption~\ref{asp:consistency}}
\end{align*}
The latent-variable distribution satisfies
\begin{align*}
    f(u \mid \bfX_{ijk}=\bfx,S_{ijk}(\overline{\bfz}_j,\overline{\bfz}_j^\prime)=\texttt{ar}) &= f(u \mid \bfX_{ijk}=\bfx,R_{ijk}(\overline{\bfz}_j^\prime)=1)
        \tag{Assumption~\ref{asp:monotonicity}} \displaybreak[0]\\
    &= f(u \mid \bfX_{ijk}=\bfx,R_{ijk}(\overline{\bfz}_j^\prime)=1,\overline{\bfZ}_{ij}=\overline{\bfz}_j^\prime)
        \tag{Assumption~\ref{asp:randomization}} \displaybreak[0]\\
    &= f(u \mid \bfX_{ijk}=\bfx,R_{ijk}^{\obs}=1,\overline{\bfZ}_{ij}=\overline{\bfz}_j^\prime).
        \tag{Assumption~\ref{asp:consistency}}
\end{align*}
For either history $\overline{\bfz}^\ast$,
\begin{align*}
    f(u \mid \bfX_{ijk}=\bfx,R_{ijk}^{\obs}=1,\overline{\bfZ}_{ij}=\overline{\bfz}^\ast) &= \frac{\bbP(R_{ijk}^{\obs}=1 \mid \bfX_{ijk}=\bfx,U_{ijk}=u,\overline{\bfZ}_{ij}=\overline{\bfz}^\ast)}{\bbP(R_{ijk}^{\obs}=1 \mid \bfX_{ijk}=\bfx,\overline{\bfZ}_{ij}=\overline{\bfz}^\ast)}f(u \mid \bfX_{ijk}=\bfx,\overline{\bfZ}_{ij}=\overline{\bfz}^\ast)
        \tag{Bayes' theorem} \displaybreak[0]\\
    &= \frac{\bbP(R_{ijk}^{\obs}=1 \mid \bfX_{ijk}=\bfx,U_{ijk}=u,\overline{\bfZ}_{ij}=\overline{\bfz}^\ast)}{\bbP(R_{ijk}^{\obs}=1 \mid \bfX_{ijk}=\bfx,\overline{\bfZ}_{ij}=\overline{\bfz}^\ast)}f(u \mid \bfX_{ijk}=\bfx).
        \tag{Assumption~\ref{asp:randomization}}
\end{align*}
Consequently,
\begin{align*}
    \frac{f(u \mid \bfX_{ijk}=\bfx,R_{ijk}^{\obs}=1,\overline{\bfZ}_{ij}=\overline{\bfz}_j^\prime)}{f(u \mid \bfX_{ijk}=\bfx,R_{ijk}^{\obs}=1,\overline{\bfZ}_{ij}=\overline{\bfz}_j)} &= \frac{\delta(\bfx,\overline{\bfz}_j,\overline{\bfz}_j^\prime)}{\delta^\ast(\bfx,u,\overline{\bfz}_j,\overline{\bfz}_j^\prime)}
        \tag{Definitions of $\delta$ and $\delta^\ast$} \displaybreak[0]\\
    &= \rho(\bfx,u,\overline{\bfz}_j,\overline{\bfz}_j^\prime).
        \tag{Definition of $\rho$}
\end{align*}
By the law of iterated expectation and the preceding identities,
\begin{align*}
    &\bbE\{Y_{ijk}(\overline{\bfz}_j) \mid \bfX_{ijk}=\bfx,S_{ijk}(\overline{\bfz}_j,\overline{\bfz}_j^\prime)=\texttt{ar}\} \displaybreak[0]\\
    &= \int \bbE\{Y_{ijk}(\overline{\bfz}_j) \mid \bfX_{ijk}=\bfx,U_{ijk}=u,S_{ijk}(\overline{\bfz}_j,\overline{\bfz}_j^\prime)=\texttt{ar}\}f(u \mid \bfX_{ijk}=\bfx,S_{ijk}(\overline{\bfz}_j,\overline{\bfz}_j^\prime)=\texttt{ar})\rmd u \displaybreak[0]\\
    &= \int \bbE(Y_{ijk}^{\obs} \mid \bfX_{ijk}=\bfx,U_{ijk}=u,R_{ijk}^{\obs}=1,\overline{\bfZ}_{ij}=\overline{\bfz}_j)f(u \mid \bfX_{ijk}=\bfx,R_{ijk}^{\obs}=1,\overline{\bfZ}_{ij}=\overline{\bfz}_j^\prime)\rmd u \displaybreak[0]\\
    &= \int \bbE(Y_{ijk}^{\obs} \mid \bfX_{ijk}=\bfx,U_{ijk}=u,R_{ijk}^{\obs}=1,\overline{\bfZ}_{ij}=\overline{\bfz}_j)\rho(\bfx,u,\overline{\bfz}_j,\overline{\bfz}_j^\prime)f(u \mid \bfX_{ijk}=\bfx,R_{ijk}^{\obs}=1,\overline{\bfZ}_{ij}=\overline{\bfz}_j)\rmd u \displaybreak[0]\\
    &= \bbE\{\rho(\bfx,U_{ijk},\overline{\bfz}_j,\overline{\bfz}_j^\prime)Y_{ijk}^{\obs} \mid \bfX_{ijk}=\bfx,R_{ijk}^{\obs}=1,\overline{\bfZ}_{ij}=\overline{\bfz}_j\}.
\end{align*}
Finally, the density-ratio identity gives
\begin{align*}
    \bbE\{\rho(\bfx,U_{ijk},\overline{\bfz}_j,\overline{\bfz}_j^\prime) \mid \bfX_{ijk}=\bfx,R_{ijk}^{\obs}=1,\overline{\bfZ}_{ij}=\overline{\bfz}_j\} &= \int \rho(\bfx,u,\overline{\bfz}_j,\overline{\bfz}_j^\prime)f(u \mid \bfX_{ijk}=\bfx,R_{ijk}^{\obs}=1,\overline{\bfZ}_{ij}=\overline{\bfz}_j)\rmd u \displaybreak[0]\\
    &= \int f(u \mid \bfX_{ijk}=\bfx,R_{ijk}^{\obs}=1,\overline{\bfZ}_{ij}=\overline{\bfz}_j^\prime)\rmd u = 1.
\end{align*}
\end{proof}

\begin{theorem}[Sensitivity bounds for the RATE]\label{thm:sensitivity_gamma}
Suppose Assumptions~\ref{asp:sutva}--\ref{asp:monotonicity}, \ref{asp:positivity}, and~\ref{asp:latent_ignorable} hold. Assume that the conditional distribution function
\begin{align*}
    F(y \mid \bfx, \overline{\bfz}_j) = \bbP(Y_{ijk}^{\obs} \leq y \mid \bfX_{ijk} = \bfx, R_{ijk}^{\obs} = 1, \overline{\bfZ}_{ij} = \overline{\bfz}_j)
\end{align*}
is continuous in $y$ for almost every $\bfx$ under the covariate distribution of the reference-history recruits. Then
\begin{align*}
    \textrm{RATE}_\Gamma^{\mathrm{lower}}(\overline{\bfz}_j, \overline{\bfz}_j^\prime) \leq \textrm{RATE}(\overline{\bfz}_j, \overline{\bfz}_j^\prime) \leq \textrm{RATE}_\Gamma^{\mathrm{upper}}(\overline{\bfz}_j, \overline{\bfz}_j^\prime),
\end{align*}
where
\begin{align*}
    \textrm{RATE}_\Gamma^{\mathrm{upper}}(\overline{\bfz}_j, \overline{\bfz}_j^\prime) &= \int \mu_{\texttt{ar}}^{\mathrm{upper}}(\bfx, \overline{\bfz}_j, \overline{\bfz}_j^\prime)f(\bfx \mid R_{ijk}^{\obs} = 1, \overline{\bfZ}_{ij} = \overline{\bfz}_j^\prime)\rmd\bfx - \bbE(Y_{ijk}^{\obs} \mid R_{ijk}^{\obs} = 1, \overline{\bfZ}_{ij} = \overline{\bfz}_j^\prime), \displaybreak[0]\\
    \textrm{RATE}_\Gamma^{\mathrm{lower}}(\overline{\bfz}_j, \overline{\bfz}_j^\prime) &= \int \mu_{\texttt{ar}}^{\mathrm{lower}}(\bfx, \overline{\bfz}_j, \overline{\bfz}_j^\prime)f(\bfx \mid R_{ijk}^{\obs} = 1, \overline{\bfZ}_{ij} = \overline{\bfz}_j^\prime)\rmd\bfx - \bbE(Y_{ijk}^{\obs} \mid R_{ijk}^{\obs} = 1, \overline{\bfZ}_{ij} = \overline{\bfz}_j^\prime).
\end{align*}
Here,
\begin{align*}
    \mu_{\texttt{ar}}^{\mathrm{upper}}(\bfx,\overline{\bfz}_j,\overline{\bfz}_j^\prime) &= \bbE\big[w_\Gamma^{\mathrm{upper}}(Y_{ijk}^{\obs},\bfx,\overline{\bfz}_j)Y_{ijk}^{\obs} \mid \bfX_{ijk}=\bfx,R_{ijk}^{\obs}=1,\overline{\bfZ}_{ij}=\overline{\bfz}_j\big], \displaybreak[0]\\
    \mu_{\texttt{ar}}^{\mathrm{lower}}(\bfx,\overline{\bfz}_j,\overline{\bfz}_j^\prime) &= \bbE\big[w_\Gamma^{\mathrm{lower}}(Y_{ijk}^{\obs},\bfx,\overline{\bfz}_j)Y_{ijk}^{\obs} \mid \bfX_{ijk}=\bfx,R_{ijk}^{\obs}=1,\overline{\bfZ}_{ij}=\overline{\bfz}_j\big].
\end{align*}
The weights are
\begin{align*}
    w_\Gamma^{\mathrm{upper}}(y, \bfx, \overline{\bfz}_j) &= \Gamma^{-1}\bbone\{y \leq t^{\mathrm{upper}}(\bfx, \overline{\bfz}_j)\} + \Gamma\bbone\{y > t^{\mathrm{upper}}(\bfx, \overline{\bfz}_j)\}, \displaybreak[0]\\
    w_\Gamma^{\mathrm{lower}}(y, \bfx, \overline{\bfz}_j) &= \Gamma\bbone\{y \leq t^{\mathrm{lower}}(\bfx, \overline{\bfz}_j)\} + \Gamma^{-1}\bbone\{y > t^{\mathrm{lower}}(\bfx, \overline{\bfz}_j)\}.
\end{align*}
The thresholds are
\begin{align*}
    t^{\mathrm{upper}}(\bfx,\overline{\bfz}_j) &= F^{-1}\left\{\frac{\Gamma}{1+\Gamma}\mid \bfx,\overline{\bfz}_j\right\}, \displaybreak[0]\\
    t^{\mathrm{lower}}(\bfx,\overline{\bfz}_j) &= F^{-1}\left\{\frac{1}{1+\Gamma}\mid \bfx,\overline{\bfz}_j\right\},
\end{align*}
where $F^{-1}$ denotes the conditional quantile function.
\end{theorem}

\begin{proof}
Fix $\bfx$. By Lemma~\ref{lem:tilt},
\begin{align*}
    \bbE\big[\rho(\bfx,U_{ijk},\overline{\bfz}_j,\overline{\bfz}_j^\prime) \mid \bfX_{ijk}=\bfx,R_{ijk}^{\obs}=1,\overline{\bfZ}_{ij}=\overline{\bfz}_j\big] &= 1.
\end{align*}
Continuity of the conditional distribution function and the threshold definitions give
\begin{align*}
    \bbE\big[w_\Gamma^{\mathrm{upper}}(Y_{ijk}^{\obs},\bfx,\overline{\bfz}_j) \mid \bfX_{ijk}=\bfx,R_{ijk}^{\obs}=1,\overline{\bfZ}_{ij}=\overline{\bfz}_j\big] &= \Gamma^{-1}F(t^{\mathrm{upper}}(\bfx,\overline{\bfz}_j) \mid \bfx,\overline{\bfz}_j)+\Gamma\{1-F(t^{\mathrm{upper}}(\bfx,\overline{\bfz}_j) \mid \bfx,\overline{\bfz}_j)\} \displaybreak[0]\\
    &=\Gamma^{-1}\frac{\Gamma}{1+\Gamma}+\Gamma\frac{1}{1+\Gamma}=1, \displaybreak[0]\\
    \bbE\big[w_\Gamma^{\mathrm{lower}}(Y_{ijk}^{\obs},\bfx,\overline{\bfz}_j) \mid \bfX_{ijk}=\bfx,R_{ijk}^{\obs}=1,\overline{\bfZ}_{ij}=\overline{\bfz}_j\big] &= \Gamma F(t^{\mathrm{lower}}(\bfx,\overline{\bfz}_j) \mid \bfx,\overline{\bfz}_j)+\Gamma^{-1}\{1-F(t^{\mathrm{lower}}(\bfx,\overline{\bfz}_j) \mid \bfx,\overline{\bfz}_j)\} \displaybreak[0]\\
    &=\Gamma\frac{1}{1+\Gamma}+\Gamma^{-1}\frac{\Gamma}{1+\Gamma}=1.
\end{align*}
By Assumption~\ref{asp:latent_ignorable}(iii), $\Gamma^{-1}\leq \rho(\bfx,U_{ijk},\overline{\bfz}_j,\overline{\bfz}_j^\prime)\leq\Gamma$. The threshold weights therefore satisfy
\begin{align*}
    \rho(\bfx,U_{ijk},\overline{\bfz}_j,\overline{\bfz}_j^\prime)\{Y_{ijk}^{\obs}-t^{\mathrm{upper}}(\bfx,\overline{\bfz}_j)\} &\leq w_\Gamma^{\mathrm{upper}}(Y_{ijk}^{\obs},\bfx,\overline{\bfz}_j)\{Y_{ijk}^{\obs}-t^{\mathrm{upper}}(\bfx,\overline{\bfz}_j)\}, \displaybreak[0]\\
    \rho(\bfx,U_{ijk},\overline{\bfz}_j,\overline{\bfz}_j^\prime)\{Y_{ijk}^{\obs}-t^{\mathrm{lower}}(\bfx,\overline{\bfz}_j)\} &\geq w_\Gamma^{\mathrm{lower}}(Y_{ijk}^{\obs},\bfx,\overline{\bfz}_j)\{Y_{ijk}^{\obs}-t^{\mathrm{lower}}(\bfx,\overline{\bfz}_j)\}.
\end{align*}
For the upper inequality, the weight is $\Gamma$ above the threshold and $\Gamma^{-1}$ at or below it. The centered outcome has the corresponding positive or nonpositive sign. For the lower inequality, the weights are reversed. The normalization identities yield the upper bound
\begin{align*}
    &\bbE\big[\rho(\bfx,U_{ijk},\overline{\bfz}_j,\overline{\bfz}_j^\prime)Y_{ijk}^{\obs} \mid \bfX_{ijk}=\bfx,R_{ijk}^{\obs}=1,\overline{\bfZ}_{ij}=\overline{\bfz}_j\big] \displaybreak[0]\\
    &= t^{\mathrm{upper}}(\bfx,\overline{\bfz}_j)+\bbE\big[\rho(\bfx,U_{ijk},\overline{\bfz}_j,\overline{\bfz}_j^\prime)\{Y_{ijk}^{\obs}-t^{\mathrm{upper}}(\bfx,\overline{\bfz}_j)\} \mid \bfX_{ijk}=\bfx,R_{ijk}^{\obs}=1,\overline{\bfZ}_{ij}=\overline{\bfz}_j\big] \displaybreak[0]\\
    &\leq t^{\mathrm{upper}}(\bfx,\overline{\bfz}_j)+\bbE\big[w_\Gamma^{\mathrm{upper}}(Y_{ijk}^{\obs},\bfx,\overline{\bfz}_j)\{Y_{ijk}^{\obs}-t^{\mathrm{upper}}(\bfx,\overline{\bfz}_j)\} \mid \bfX_{ijk}=\bfx,R_{ijk}^{\obs}=1,\overline{\bfZ}_{ij}=\overline{\bfz}_j\big] \displaybreak[0]\\
    &= \bbE\big[w_\Gamma^{\mathrm{upper}}(Y_{ijk}^{\obs},\bfx,\overline{\bfz}_j)Y_{ijk}^{\obs} \mid \bfX_{ijk}=\bfx,R_{ijk}^{\obs}=1,\overline{\bfZ}_{ij}=\overline{\bfz}_j\big] \displaybreak[0]\\
    &= \mu_{\texttt{ar}}^{\mathrm{upper}}(\bfx,\overline{\bfz}_j,\overline{\bfz}_j^\prime),
\end{align*}
and the lower bound
\begin{align*}
    &\bbE\big[\rho(\bfx,U_{ijk},\overline{\bfz}_j,\overline{\bfz}_j^\prime)Y_{ijk}^{\obs} \mid \bfX_{ijk}=\bfx,R_{ijk}^{\obs}=1,\overline{\bfZ}_{ij}=\overline{\bfz}_j\big] \displaybreak[0]\\
    &= t^{\mathrm{lower}}(\bfx,\overline{\bfz}_j)+\bbE\big[\rho(\bfx,U_{ijk},\overline{\bfz}_j,\overline{\bfz}_j^\prime)\{Y_{ijk}^{\obs}-t^{\mathrm{lower}}(\bfx,\overline{\bfz}_j)\} \mid \bfX_{ijk}=\bfx,R_{ijk}^{\obs}=1,\overline{\bfZ}_{ij}=\overline{\bfz}_j\big] \displaybreak[0]\\
    &\geq t^{\mathrm{lower}}(\bfx,\overline{\bfz}_j)+\bbE\big[w_\Gamma^{\mathrm{lower}}(Y_{ijk}^{\obs},\bfx,\overline{\bfz}_j)\{Y_{ijk}^{\obs}-t^{\mathrm{lower}}(\bfx,\overline{\bfz}_j)\} \mid \bfX_{ijk}=\bfx,R_{ijk}^{\obs}=1,\overline{\bfZ}_{ij}=\overline{\bfz}_j\big] \displaybreak[0]\\
    &= \bbE\big[w_\Gamma^{\mathrm{lower}}(Y_{ijk}^{\obs},\bfx,\overline{\bfz}_j)Y_{ijk}^{\obs} \mid \bfX_{ijk}=\bfx,R_{ijk}^{\obs}=1,\overline{\bfZ}_{ij}=\overline{\bfz}_j\big] \displaybreak[0]\\
    &= \mu_{\texttt{ar}}^{\mathrm{lower}}(\bfx,\overline{\bfz}_j,\overline{\bfz}_j^\prime).
\end{align*}
Lemma~\ref{lem:tilt} then gives
\begin{align*}
    \mu_{\texttt{ar}}^{\mathrm{lower}}(\bfx,\overline{\bfz}_j,\overline{\bfz}_j^\prime) &\leq \bbE\{Y_{ijk}(\overline{\bfz}_j) \mid \bfX_{ijk}=\bfx,S_{ijk}(\overline{\bfz}_j,\overline{\bfz}_j^\prime)=\texttt{ar}\} \displaybreak[0]\\
    &\leq \mu_{\texttt{ar}}^{\mathrm{upper}}(\bfx,\overline{\bfz}_j,\overline{\bfz}_j^\prime).
\end{align*}
The covariate distribution satisfies
\begin{align*}
    f(\bfx \mid S_{ijk}(\overline{\bfz}_j,\overline{\bfz}_j^\prime)=\texttt{ar}) &= f(\bfx \mid R_{ijk}(\overline{\bfz}_j^\prime)=1)
        \tag{Assumption~\ref{asp:monotonicity}} \displaybreak[0]\\
    &= f(\bfx \mid R_{ijk}(\overline{\bfz}_j^\prime)=1,\overline{\bfZ}_{ij}=\overline{\bfz}_j^\prime)
        \tag{Assumption~\ref{asp:randomization}} \displaybreak[0]\\
    &= f(\bfx \mid R_{ijk}^{\obs}=1,\overline{\bfZ}_{ij}=\overline{\bfz}_j^\prime).
        \tag{Assumption~\ref{asp:consistency}}
\end{align*}
The reference-history outcome mean satisfies
\begin{align*}
    \bbE\{Y_{ijk}(\overline{\bfz}_j^\prime) \mid S_{ijk}(\overline{\bfz}_j,\overline{\bfz}_j^\prime)=\texttt{ar}\} &= \bbE\{Y_{ijk}(\overline{\bfz}_j^\prime) \mid R_{ijk}(\overline{\bfz}_j^\prime)=1\}
        \tag{Assumption~\ref{asp:monotonicity}} \displaybreak[0]\\
    &= \bbE\{Y_{ijk}(\overline{\bfz}_j^\prime) \mid R_{ijk}(\overline{\bfz}_j^\prime)=1,\overline{\bfZ}_{ij}=\overline{\bfz}_j^\prime\}
        \tag{Assumption~\ref{asp:randomization}} \displaybreak[0]\\
    &= \bbE(Y_{ijk}^{\obs} \mid R_{ijk}^{\obs}=1,\overline{\bfZ}_{ij}=\overline{\bfz}_j^\prime).
        \tag{Assumption~\ref{asp:consistency}}
\end{align*}
Hence, by the law of iterated expectation,
\begin{align*}
    \textrm{RATE}(\overline{\bfz}_j,\overline{\bfz}_j^\prime) &= \int \bbE\{Y_{ijk}(\overline{\bfz}_j) \mid \bfX_{ijk}=\bfx,S_{ijk}(\overline{\bfz}_j,\overline{\bfz}_j^\prime)=\texttt{ar}\}f(\bfx \mid R_{ijk}^{\obs}=1,\overline{\bfZ}_{ij}=\overline{\bfz}_j^\prime)\rmd\bfx \displaybreak[0]\\
    &\quad -\bbE(Y_{ijk}^{\obs} \mid R_{ijk}^{\obs}=1,\overline{\bfZ}_{ij}=\overline{\bfz}_j^\prime).
\end{align*}
Inserting the lower and upper conditional-mean bounds proves the result. As shown in the proof of Theorem~\ref{thm:identification_ir}, Assumptions~\ref{asp:consistency}--\ref{asp:randomization} ensure that the conditional outcome distribution among individuals recruited under the treated history, and hence both conditional quantiles defining the thresholds, are identified without knowledge of $N_{ij}$. When $\Gamma=1$, $w_1^{\mathrm{upper}}(y,\bfx,\overline{\bfz}_j)=w_1^{\mathrm{lower}}(y,\bfx,\overline{\bfz}_j)=1$, and the bounds coincide with \eqref{eq:rate_id_ir}.
\end{proof}

The bounds need not be sharp under the full recruitment model. First,
\begin{align*}
    \bbP(R_{ijk}^{\obs}=1 \mid \bfX_{ijk}=\bfx,U_{ijk}=u,\overline{\bfZ}_{ij}=\overline{\bfz}_j^\prime) &>0.
        \tag{Assumption~\ref{asp:latent_ignorable}(ii)}
\end{align*}
The recruitment-probability ratio therefore satisfies
\begin{align*}
    \delta^\ast(\bfx,u,\overline{\bfz}_j,\overline{\bfz}_j^\prime) &= \frac{\bbP(R_{ijk}^{\obs}=1 \mid \bfX_{ijk}=\bfx,U_{ijk}=u,\overline{\bfZ}_{ij}=\overline{\bfz}_j)}{\bbP(R_{ijk}^{\obs}=1 \mid \bfX_{ijk}=\bfx,U_{ijk}=u,\overline{\bfZ}_{ij}=\overline{\bfz}_j^\prime)} \displaybreak[0]\\
    &= \frac{\bbP\{R_{ijk}(\overline{\bfz}_j)=1 \mid \bfX_{ijk}=\bfx,U_{ijk}=u,\overline{\bfZ}_{ij}=\overline{\bfz}_j\}}{\bbP\{R_{ijk}(\overline{\bfz}_j^\prime)=1 \mid \bfX_{ijk}=\bfx,U_{ijk}=u,\overline{\bfZ}_{ij}=\overline{\bfz}_j^\prime\}}
        \tag{Assumption~\ref{asp:consistency}} \displaybreak[0]\\
    &= \frac{\bbP\{R_{ijk}(\overline{\bfz}_j)=1 \mid \bfX_{ijk}=\bfx,U_{ijk}=u\}}{\bbP\{R_{ijk}(\overline{\bfz}_j^\prime)=1 \mid \bfX_{ijk}=\bfx,U_{ijk}=u\}}
        \tag{Assumption~\ref{asp:randomization}} \displaybreak[0]\\
    &\geq 1.
        \tag{Assumption~\ref{asp:monotonicity}}
\end{align*}
Since $\delta(\bfx,\overline{\bfz}_j,\overline{\bfz}_j^\prime)>0$ by Assumption~\ref{asp:positivity},
\begin{align*}
    \rho(\bfx,u,\overline{\bfz}_j,\overline{\bfz}_j^\prime) &= \frac{\delta(\bfx,\overline{\bfz}_j,\overline{\bfz}_j^\prime)}{\delta^\ast(\bfx,u,\overline{\bfz}_j,\overline{\bfz}_j^\prime)} \leq \delta(\bfx,\overline{\bfz}_j,\overline{\bfz}_j^\prime).
\end{align*}
This additional upper bound can be smaller than $\Gamma$, so the threshold weights need not be attainable under the full recruitment model.

\begin{corollary}[Gaussian outcome model]\label{cor:gaussian_shift}
Suppose the assumptions of Theorem~\ref{thm:sensitivity_gamma} hold and the conditional distribution of $Y_{ijk}^{\obs}$ given $\bfX_{ijk}=\bfx$, $R_{ijk}^{\obs}=1$, and $\overline{\bfZ}_{ij}=\overline{\bfz}_j$ is Gaussian with variance $\sigma_Y^2>0$ that does not depend on $\bfx$. Here, $\sigma_Y^2$ denotes this conditional outcome variance, rather than the residual variance $\sigma^2$ in the working model. Let $\Phi$ and $\phi$ denote the standard normal distribution function and density, and let $z_\Gamma=\Phi^{-1}\{\Gamma/(1+\Gamma)\}$. Then
\begin{align*}
    \textrm{RATE}_\Gamma^{\mathrm{upper}}(\overline{\bfz}_j,\overline{\bfz}_j^\prime) &= \int \bbE(Y_{ijk}^{\obs} \mid \bfX_{ijk}=\bfx,R_{ijk}^{\obs}=1,\overline{\bfZ}_{ij}=\overline{\bfz}_j)f(\bfx \mid R_{ijk}^{\obs}=1,\overline{\bfZ}_{ij}=\overline{\bfz}_j^\prime)\rmd\bfx \displaybreak[0]\\
    &\qquad -\bbE(Y_{ijk}^{\obs} \mid R_{ijk}^{\obs}=1,\overline{\bfZ}_{ij}=\overline{\bfz}_j^\prime)+\sigma_Y(\Gamma-\Gamma^{-1})\phi(z_\Gamma), \displaybreak[0]\\
    \textrm{RATE}_\Gamma^{\mathrm{lower}}(\overline{\bfz}_j,\overline{\bfz}_j^\prime) &= \int \bbE(Y_{ijk}^{\obs} \mid \bfX_{ijk}=\bfx,R_{ijk}^{\obs}=1,\overline{\bfZ}_{ij}=\overline{\bfz}_j)f(\bfx \mid R_{ijk}^{\obs}=1,\overline{\bfZ}_{ij}=\overline{\bfz}_j^\prime)\rmd\bfx \displaybreak[0]\\
    &\qquad -\bbE(Y_{ijk}^{\obs} \mid R_{ijk}^{\obs}=1,\overline{\bfZ}_{ij}=\overline{\bfz}_j^\prime)-\sigma_Y(\Gamma-\Gamma^{-1})\phi(z_\Gamma).
\end{align*}
\end{corollary}

\begin{proof}
The conditional Gaussian distribution gives
\begin{align*}
    t^{\mathrm{upper}}(\bfx,\overline{\bfz}_j) &= \bbE(Y_{ijk}^{\obs} \mid \bfX_{ijk}=\bfx,R_{ijk}^{\obs}=1,\overline{\bfZ}_{ij}=\overline{\bfz}_j)+\sigma_Y z_\Gamma, \displaybreak[0]\\
    t^{\mathrm{lower}}(\bfx,\overline{\bfz}_j) &= \bbE(Y_{ijk}^{\obs} \mid \bfX_{ijk}=\bfx,R_{ijk}^{\obs}=1,\overline{\bfZ}_{ij}=\overline{\bfz}_j)-\sigma_Y z_\Gamma.
\end{align*}
Using $v=\{y-\bbE(Y_{ijk}^{\obs} \mid \bfX_{ijk}=\bfx,R_{ijk}^{\obs}=1,\overline{\bfZ}_{ij}=\overline{\bfz}_j)\}/\sigma_Y$ in the defining integrals gives
\begin{align*}
    &\mu_{\texttt{ar}}^{\mathrm{upper}}(\bfx,\overline{\bfz}_j,\overline{\bfz}_j^\prime) \displaybreak[0]\\
    &= \Gamma^{-1}\int_{-\infty}^{z_\Gamma}\{\bbE(Y_{ijk}^{\obs} \mid \bfX_{ijk}=\bfx,R_{ijk}^{\obs}=1,\overline{\bfZ}_{ij}=\overline{\bfz}_j)+\sigma_Y v\}\phi(v)\rmd v \displaybreak[0]\\
    &\quad +\Gamma\int_{z_\Gamma}^{\infty}\{\bbE(Y_{ijk}^{\obs} \mid \bfX_{ijk}=\bfx,R_{ijk}^{\obs}=1,\overline{\bfZ}_{ij}=\overline{\bfz}_j)+\sigma_Y v\}\phi(v)\rmd v \displaybreak[0]\\
    &= \bbE(Y_{ijk}^{\obs} \mid \bfX_{ijk}=\bfx,R_{ijk}^{\obs}=1,\overline{\bfZ}_{ij}=\overline{\bfz}_j)\big[\Gamma^{-1}\Phi(z_\Gamma)+\Gamma\{1-\Phi(z_\Gamma)\}\big]+\sigma_Y(\Gamma-\Gamma^{-1})\phi(z_\Gamma) \displaybreak[0]\\
    &= \bbE(Y_{ijk}^{\obs} \mid \bfX_{ijk}=\bfx,R_{ijk}^{\obs}=1,\overline{\bfZ}_{ij}=\overline{\bfz}_j)+\sigma_Y(\Gamma-\Gamma^{-1})\phi(z_\Gamma),
\end{align*}
and
\begin{align*}
    &\mu_{\texttt{ar}}^{\mathrm{lower}}(\bfx,\overline{\bfz}_j,\overline{\bfz}_j^\prime) \displaybreak[0]\\
    &= \Gamma\int_{-\infty}^{-z_\Gamma}\{\bbE(Y_{ijk}^{\obs} \mid \bfX_{ijk}=\bfx,R_{ijk}^{\obs}=1,\overline{\bfZ}_{ij}=\overline{\bfz}_j)+\sigma_Y v\}\phi(v)\rmd v \displaybreak[0]\\
    &\quad +\Gamma^{-1}\int_{-z_\Gamma}^{\infty}\{\bbE(Y_{ijk}^{\obs} \mid \bfX_{ijk}=\bfx,R_{ijk}^{\obs}=1,\overline{\bfZ}_{ij}=\overline{\bfz}_j)+\sigma_Y v\}\phi(v)\rmd v \displaybreak[0]\\
    &= \bbE(Y_{ijk}^{\obs} \mid \bfX_{ijk}=\bfx,R_{ijk}^{\obs}=1,\overline{\bfZ}_{ij}=\overline{\bfz}_j)\big[\Gamma\Phi(-z_\Gamma)+\Gamma^{-1}\{1-\Phi(-z_\Gamma)\}\big]-\sigma_Y(\Gamma-\Gamma^{-1})\phi(-z_\Gamma) \displaybreak[0]\\
    &= \bbE(Y_{ijk}^{\obs} \mid \bfX_{ijk}=\bfx,R_{ijk}^{\obs}=1,\overline{\bfZ}_{ij}=\overline{\bfz}_j)-\sigma_Y(\Gamma-\Gamma^{-1})\phi(z_\Gamma).
\end{align*}
The integrations use $\phi^\prime(v)=-v\phi(v)$, and the simplifications use $\Phi(z_\Gamma)=\Gamma/(1+\Gamma)$, $\Phi(-z_\Gamma)=1/(1+\Gamma)$, and $\phi(-z_\Gamma)=\phi(z_\Gamma)$. Substituting the two bounding means into Theorem~\ref{thm:sensitivity_gamma} gives
\begin{align*}
    &\textrm{RATE}_\Gamma^{\mathrm{upper}}(\overline{\bfz}_j,\overline{\bfz}_j^\prime) \displaybreak[0]\\
    &= \int\big\{\bbE(Y_{ijk}^{\obs} \mid \bfX_{ijk}=\bfx,R_{ijk}^{\obs}=1,\overline{\bfZ}_{ij}=\overline{\bfz}_j)+\sigma_Y(\Gamma-\Gamma^{-1})\phi(z_\Gamma)\big\}f(\bfx \mid R_{ijk}^{\obs}=1,\overline{\bfZ}_{ij}=\overline{\bfz}_j^\prime)\rmd\bfx \displaybreak[0]\\
    &\quad -\bbE(Y_{ijk}^{\obs} \mid R_{ijk}^{\obs}=1,\overline{\bfZ}_{ij}=\overline{\bfz}_j^\prime) \displaybreak[0]\\
    &= \int \bbE(Y_{ijk}^{\obs} \mid \bfX_{ijk}=\bfx,R_{ijk}^{\obs}=1,\overline{\bfZ}_{ij}=\overline{\bfz}_j)f(\bfx \mid R_{ijk}^{\obs}=1,\overline{\bfZ}_{ij}=\overline{\bfz}_j^\prime)\rmd\bfx \displaybreak[0]\\
    &\quad -\bbE(Y_{ijk}^{\obs} \mid R_{ijk}^{\obs}=1,\overline{\bfZ}_{ij}=\overline{\bfz}_j^\prime)+\sigma_Y(\Gamma-\Gamma^{-1})\phi(z_\Gamma),
\end{align*}
\begin{align*}
    &\textrm{RATE}_\Gamma^{\mathrm{lower}}(\overline{\bfz}_j,\overline{\bfz}_j^\prime) \displaybreak[0]\\
    &= \int\big\{\bbE(Y_{ijk}^{\obs} \mid \bfX_{ijk}=\bfx,R_{ijk}^{\obs}=1,\overline{\bfZ}_{ij}=\overline{\bfz}_j)-\sigma_Y(\Gamma-\Gamma^{-1})\phi(z_\Gamma)\big\}f(\bfx \mid R_{ijk}^{\obs}=1,\overline{\bfZ}_{ij}=\overline{\bfz}_j^\prime)\rmd\bfx \displaybreak[0]\\
    &\quad -\bbE(Y_{ijk}^{\obs} \mid R_{ijk}^{\obs}=1,\overline{\bfZ}_{ij}=\overline{\bfz}_j^\prime) \displaybreak[0]\\
    &= \int \bbE(Y_{ijk}^{\obs} \mid \bfX_{ijk}=\bfx,R_{ijk}^{\obs}=1,\overline{\bfZ}_{ij}=\overline{\bfz}_j)f(\bfx \mid R_{ijk}^{\obs}=1,\overline{\bfZ}_{ij}=\overline{\bfz}_j^\prime)\rmd\bfx \displaybreak[0]\\
    &\quad -\bbE(Y_{ijk}^{\obs} \mid R_{ijk}^{\obs}=1,\overline{\bfZ}_{ij}=\overline{\bfz}_j^\prime)-\sigma_Y(\Gamma-\Gamma^{-1})\phi(z_\Gamma).
\end{align*}
This follows because $\int f(\bfx \mid R_{ijk}^{\obs}=1,\overline{\bfZ}_{ij}=\overline{\bfz}_j^\prime)\rmd\bfx=1$ and the shift does not depend on $\bfx$.
\end{proof}

\section{Additional Details of the Simulation Study and Data Application}\label{sec:supp_simulation}

\subsection{Simulation study with complete data}\label{sec:supp_sim_complete}

We simulate $2{,}000$ cross-sectional SW-CRTs per scenario, each with $I=32$ clusters and $J=5$ periods. We randomly assign eight clusters to each of the four treatment sequences. Within each cluster, we randomly partition the $N_i=1{,}000$ individuals into five groups of $200$, with one group eligible for recruitment in each period. Thus, $N_{ij}=200$ for all $i$ and $j$. For each individual, we draw $X_{ijk,1}\sim\mathrm{Bernoulli}(0.5)$ and $X_{ijk,2}\sim\mathrm{Bernoulli}(0.8)$. To generate $X_{ijk,3}$ and $X_{ijk,4}$, we add separate $\calN(0,0.1)$ cluster random effects to individual-level draws from $\calN(0,0.4)$ and $\calN(0,0.9)$, respectively. We generate the two binary covariates and all four Gaussian components independently.

Under Scenario~A, treatment affects the outcome but has no effect on recruitment. For individuals eligible for recruitment in period $j$, we specify
\begin{align*}
    \operatorname{logit}\bbP(R_{ijk}^{\obs}=1\mid\bfX_{ijk},\zeta_i)
    &=-2.4+0.10(j-1)+0.5X_{ijk,1}+\zeta_i,
\end{align*}
where $\zeta_i\sim\calN(0,0.30^2)$ is a cluster random effect independent of the covariates. For each recruited individual, we generate
\begin{align*}
    Y_{ijk}^{\obs}
    &=0.25+0.004j+0.5(1+D_{ij})Z_{ij}
      +3X_{ijk,1}+X_{ijk,2}+2X_{ijk,3}+X_{ijk,4}
      +\alpha_i+\gamma_{ij}+\epsilon_{ijk},
\end{align*}
where $\alpha_i\sim\calN(0,0.05)$, $\gamma_{ij}\sim\calN(0,0.05)$, and $\epsilon_{ijk}\sim\calN(0,0.90)$ are mutually independent and independent of the covariates and recruitment process.

Under Scenario~B, treatment also affects recruitment. Specifically, we add
\begin{align*}
    Z_{ij}\{0.2+1.5X_{ijk,1}+2\,\bbone(X_{ijk,3}>0)+\bbone(X_{ijk,4}>0)\}
\end{align*}
to the log odds of recruitment in Scenario~A, leaving the outcome model unchanged. Under Scenario~C, we use the recruitment model in Scenario~B and allow the same three covariates to modify the treatment effect on the outcome. To do so, we multiply the treatment term $0.5(1+D_{ij})Z_{ij}$ in the outcome model by $1+X_{ijk,1}+X_{ijk,3}+X_{ijk,4}$. In all three scenarios, we recruit an eligible individual if an independent $\mathrm{Uniform}(0,1)$ draw does not exceed the recruitment probability. Since treatment never decreases this probability, using the same draw under both treatment histories would ensure monotonicity.

We evaluate the RATE for the six pairs $(j,d)$ with $2\leq j\leq 4$ and $1\leq d<j$. Under Scenarios~A and~B, the true RATE is $0.5(1+d)$. Under Scenario~C, both $X_{ijk,3}$ and $X_{ijk,4}$ have mean zero among individuals recruited under control, so the true RATE is $0.5(1+d)\{1+\bbE(X_{ijk,1}\mid R_{ijk}^{\obs}=1,Z_{ij}=0)\}$. We numerically integrate the control recruitment probability over $\zeta_i$ for each value of $X_{ijk,1}$ and apply Bayes' rule to obtain conditional means of $0.6075$, $0.6061$, and $0.6047$ for periods $2$, $3$, and $4$, respectively.

For each simulated dataset, we fit the three mixed models in Section~3.2 of the main paper by maximum likelihood under simple and nested exchangeable working correlation structures. For the overall-mean and g-formula estimators, we compare the sandwich variance that treats the sample covariate mean as fixed with the model-robust variance that accounts for its estimation. The two variances coincide for the unadjusted and ANCOVA1 estimators. We compute each sandwich variance without correction and with either the MD or the FG correction. In each case, we construct $95\%$ confidence intervals using $t$ critical values with $I-2=30$ Dof, smoothed Dof, or unsmoothed Dof (Section~\ref{subsec:bias_df}).

For the model-based and cluster bootstrap variances, we use $t$ critical values with $I-2$ Dof. In each of $500$ bootstrap samples, we draw eight clusters with replacement within each randomized sequence, refit the models, and recompute the covariate means. For each estimator, working correlation structure, and $(j,d)$, we compute the bootstrap variance and the $95\%$ percentile interval only if all $500$ bootstrap estimates are finite. We estimate bias by subtracting the true RATE from the mean of the estimates across replications. Empirical coverage is the proportion of available $95\%$ confidence intervals that include the true RATE.

\subsection{Multiple imputation for missing data}\label{sec:supp_sim_mi}

\subsubsection{General procedure}

Let $X_{ijk}$ denote one of $\bfX_{ijk}$ that may be missing. We use multilevel fully conditional specification \citep{vanBuuren2006,Wijesuriya2020} to generate $M$ completed datasets when the outcome $Y_{ijk}^{\obs}$, the covariate $X_{ijk}$, or both are missing among recruited patients. We impute the outcome using ANCOVA2 in~\eqref{eq:ancova2_supp}. For the covariate imputation model, we let $\bm{H}_{ijk}$ denote the vector consisting of $Y_{ijk}^{\obs}$ and the other patient-level covariates. Since the composition of the recruited sample may vary with treatment history within each period, we include a separate intercept for each observed combination of period and exposure duration. Specifically, with $d=D_{ij}$, including $d=0$ under control, we model $X_{ijk}$ as
\begin{align*}
    X_{ijk}
    &= b_{0,jd}+\bm{H}_{ijk}^{\top}\bm{b}_d
       +\overline{\bm{H}}_i^{\top}\bm{b}_{\mathrm{C}}
       +\overline{\bm{H}}_{ij}^{\top}\bm{b}_{\mathrm{CP}}
       +u_i+v_{ij}+e_{ijk},
\end{align*}
where $\overline{\bm{H}}_i$ and $\overline{\bm{H}}_{ij}$ are the means of $\bm{H}_{ijk}$ among all patients recruited in cluster $i$ and among those recruited in cluster $i$ during period $j$, respectively. The coefficients $\bm{b}_{\mathrm{C}}$ and $\bm{b}_{\mathrm{CP}}$ are common across exposure durations. We assume independent mean-zero Gaussian distributions for the cluster random effect $u_i$, cluster-period random effect $v_{ij}$, and residual error $e_{ijk}$, with a separate variance for each.

We fit each model by maximum likelihood using the current values of its predictors. We fit ANCOVA2 to patients with observed outcomes and the covariate model to patients with observed $X_{ijk}$. Given the estimated random effect and residual variances, we draw the fixed and random effects jointly from their conditional Gaussian distribution under a flat prior on the fixed effects. To impute a missing outcome, we add an independent Gaussian error with mean zero and the estimated residual variance to the predicted mean from this draw. To impute a missing covariate value, we use predictive mean matching \citep{Morris2014}. Specifically, we compare the predicted mean from the joint draw with the fitted means for patients with observed $X_{ijk}$ at the same exposure duration. The predicted and fitted means include both random effects. We sample uniformly from the ten closest matches (or all available matches if there are fewer than ten) and use the selected patient's observed value to impute $X_{ijk}$. The same patient may be selected more than once.

We implement Algorithm~\ref{alg:mi} in R using \texttt{lme4::lmer} \citep{Bates2015} to fit the models and \texttt{mice::matchindex} \citep{Buuren2011} to select matches. When both the outcome and the covariate are incomplete, we assess convergence across the $M$ imputation runs by monitoring selected means, standard deviations, and correlations. Starting at iteration $400$, we assess convergence every $200$ iterations using the second half of the iterations completed in each run. For each monitored statistic, we require both the rank-normalized split-$\widehat R$ and its folded counterpart to be at most $1.01$ \citep{Vehtari2021}. We also require the classical split-$\widehat R$ to be at most $1.05$ and the bulk and tail effective sample sizes to each be at least $5{,}000$ across the $M=50$ imputation runs. We stop when all criteria are met at two consecutive checks or after $4{,}000$ iterations, whichever comes first.

\setcounter{algorithm}{1}
\begin{algorithm}[htbp]
\caption{Multiple imputation among recruited patients}\label{alg:mi}
\begin{algorithmic}[1]
\If{only the outcome is incomplete}
    \State Fit ANCOVA2 once and generate $M$ independent imputations of the missing outcomes.
\ElsIf{only the covariate is incomplete}
    \State Fit the covariate model once and generate $M$ independent imputations by predictive mean matching.
\Else
    \State Create $M$ copies of the incomplete dataset.
    \State In each copy, independently initialize the missing outcomes and covariate values by sampling with replacement from their respective observed values within each exposure duration.
    \For{each iteration}
        \For{each of the $M$ copies}
            \State Recompute $\overline{\bm{H}}_i$ and $\overline{\bm{H}}_{ij}$ using the current outcomes.
            \State Fit the covariate model and jointly draw its fixed and random effects.
            \State Impute missing $X_{ijk}$ by predictive mean matching within exposure duration.
            \State Fit ANCOVA2 using the updated covariates and jointly draw its fixed and random effects.
            \State Impute missing outcomes by adding independent Gaussian errors to the predicted means.
        \EndFor
    \EndFor
\EndIf
\State \Return the $M$ completed datasets.
\end{algorithmic}
\end{algorithm}

In each completed dataset, we refit the analysis models and recompute the covariate means used for standardization. For each estimator, working correlation structure, and $(j,d)$, we combine the RATE estimates and their variances using Rubin's rules \citep{Rubin1987}. Following Section~3.4 of the main paper, we use the complete-data Dof $\nu_{c,jd}$ and the small-sample adjustment of \citet{Barnard1999} to obtain the Dof $\nu_{jd}$ for the $95\%$ confidence interval.

\subsubsection{Simulation study with missing data}

Under Scenario~C in Section~\ref{sec:supp_sim_complete}, we allow the outcome $Y_{ijk}^{\obs}$, the covariate $X_{ijk,3}$, or both to be missing at random among recruited patients. We generate the two missingness indicators independently conditional on $X_{ijk,1}$, $X_{ijk,2}$, $X_{ijk,4}$, $Z_{ij}$, and $j$. Specifically, the log odds of missingness are
\begin{align*}
    a_Y+0.50X_{ijk,1}+0.35X_{ijk,2}+0.30X_{ijk,4}+0.35Z_{ij}+0.10(j-3)
    &\quad\text{for }Y_{ijk}^{\obs},\\
    a_X-0.35X_{ijk,1}+0.45X_{ijk,2}+0.35X_{ijk,4}+0.25Z_{ij}-0.10(j-3)
    &\quad\text{for }X_{ijk,3}.
\end{align*}
In each replication, we choose $a_Y$ and $a_X$ separately so that the average probability of missingness among recruited patients is $0.20$ for each of the two indicators. We apply the two indicators separately and jointly to define the three settings. Here, $X_{ijk}=X_{ijk,3}$ and $\bm{H}_{ijk}=(Y_{ijk}^{\obs},X_{ijk,1},X_{ijk,2},X_{ijk,4})^\top$. For each setting, we generate $M=50$ completed datasets per replication using Algorithm~\ref{alg:mi}. We apply the four estimators in Table~1 of the main paper to each dataset under both working correlation structures in Section~\ref{sec:supp_sim_complete}.  We set $\nu_{c,jd}=I-2=30$ for the model-based and sandwich variance estimators. For each sandwich variance estimator, we also consider the average smoothed Dof $M^{-1}\sum_{m=1}^M\nu_{\mathrm{S},m}(j,d)$ and the average unsmoothed Dof $M^{-1}\sum_{m=1}^M\nu_{\mathrm{U},m}(j,d)$ (see Section~\ref{subsec:bias_df} for more details). When both the outcome and the baseline covariate were missing, we exclude four of the $2{,}000$ replications because they fail to converge.

\subsubsection{Data Application}

We apply Algorithm~\ref{alg:mi} separately to the $3$-, $6$-, and $12$-month PCL-C scores, generating $M=50$ completed datasets for each assessment. Here, $X_{ijk}$ denotes age at enrollment, and $\bm{H}_{ijk}$ consists of the PCL-C score at the assessment of interest, sex, PTSD diagnosis at the index admission, and baseline PCL-C score. Since we impute age separately for each assessment, a patient's imputed age may vary across assessments. We record the number of imputed scores outside the PCL-C range of $17$ to $85$ without rounding or truncating the scores. Within each completed dataset, we estimate the bootstrap variance using $500$ resamples of trauma centers within randomized sequences. We set $\nu_{c,jd}$ to the average smoothed Dof for the FG-corrected model-robust variance and to $I-2=23$ for the model-based and cluster bootstrap variances.

\clearpage
\section{Additional Figures and Tables}\label{sec:additional}

\begin{figure}[htbp!]
    \begin{center}
        \includegraphics[width=0.85\textwidth]{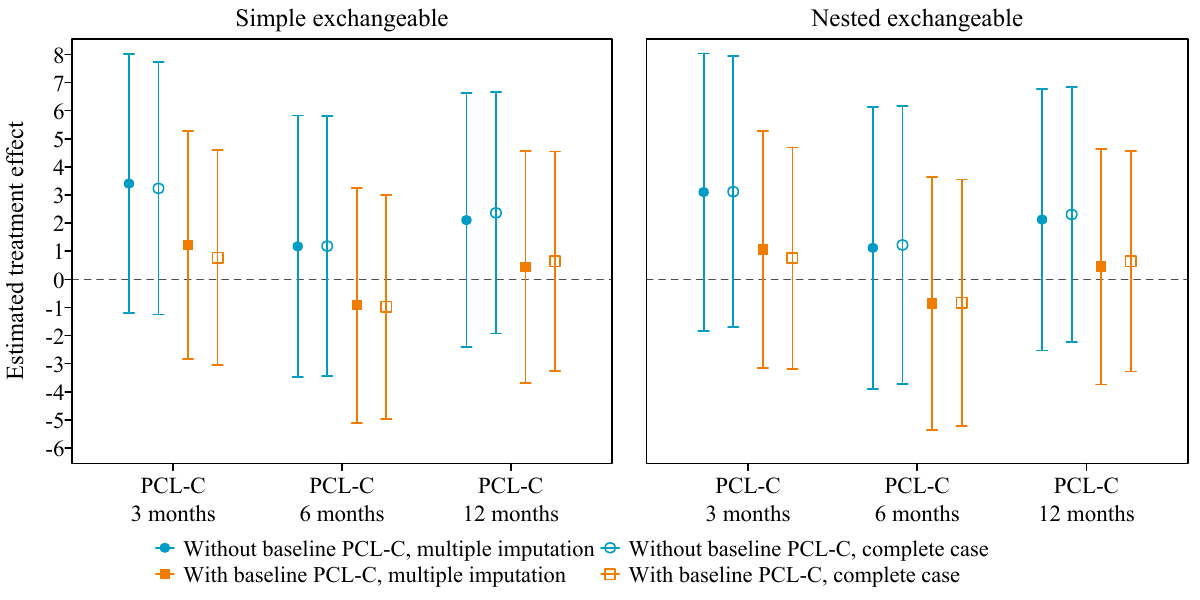}
        \caption{Estimates of the constant treatment effect on the $3$-, $6$-, and $12$-month PCL-C scores in the TSOS trial from conventional linear mixed models with simple exchangeable and nested exchangeable working correlation structures. All models include age, sex, and PTSD diagnosis at index admission as patient-level covariates. For each outcome, results from complete-case and multiple imputation analyses are presented with and without adjustment for the baseline PCL-C score. The multiple imputation analysis combines estimates across $50$ imputed datasets using Rubin's rules. Error bars indicate 95\% confidence intervals.}
        \label{fig:conventional}
    \end{center}
\end{figure}

\begin{figure}[htbp!]
    \centering
    \includegraphics[width=\textwidth]{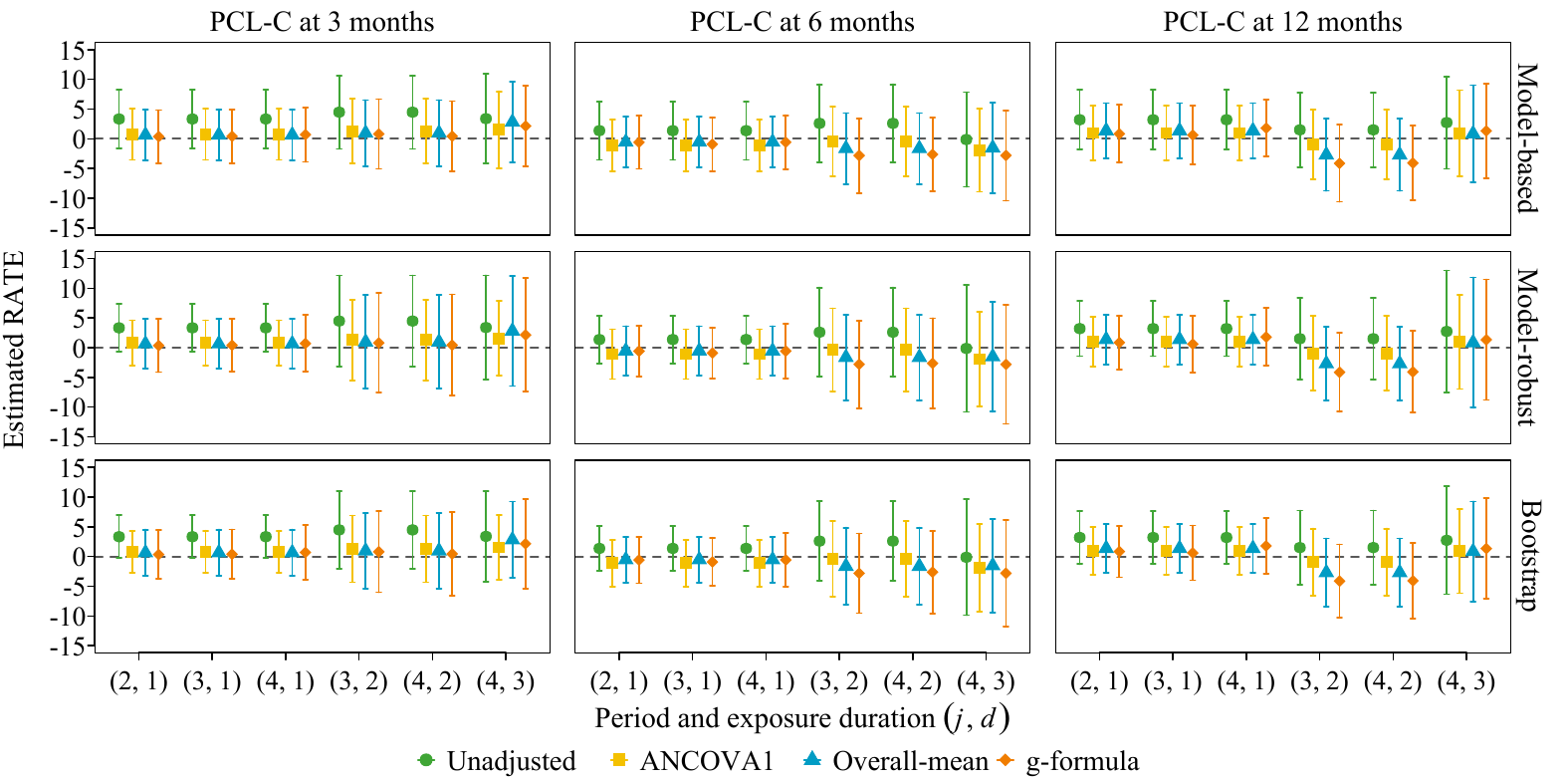}
    \caption{Estimated RATE from the unadjusted, ANCOVA1, overall-mean, and g-formula estimators at $(j,d)$ for the $3$-, $6$-, and $12$-month PCL-C outcomes under the simple exchangeable working correlation structure. Error bars in the three rows are 95\% confidence intervals from the model-based variance with $I-2$ Dof, the FG-corrected model-robust variance with the smoothed Dof, and the cluster bootstrap variance, respectively. The cluster bootstrap uses $500$ resamples of centers within randomized sequences for each imputed dataset.}
    \label{fig:supp_primary_simple}
\end{figure}

\begin{figure}[htbp!]
    \centering
    \includegraphics[width=\textwidth]{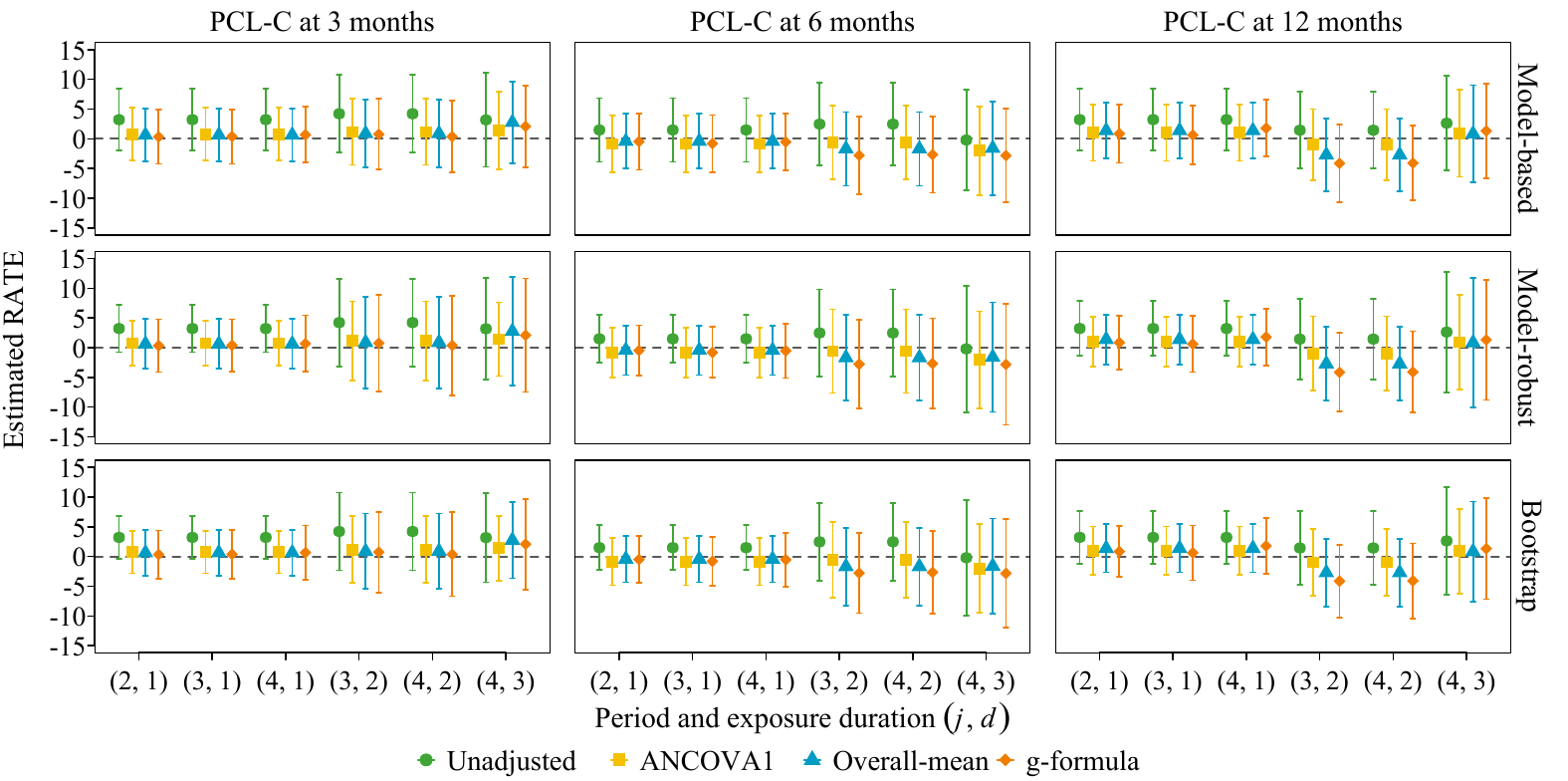}
    \caption{Estimated RATE from the unadjusted, ANCOVA1, overall-mean, and g-formula estimators at $(j,d)$ for the $3$-, $6$-, and $12$-month PCL-C outcomes under the nested exchangeable working correlation structure. Error bars in the three rows are 95\% confidence intervals from the model-based variance with $I-2$ Dof, the FG-corrected model-robust variance with the smoothed Dof, and the cluster bootstrap variance, respectively. The cluster bootstrap uses $500$ resamples of centers within randomized sequences for each imputed dataset.}
    \label{fig:supp_primary_nested}
\end{figure}

\begin{figure}[htbp!]
    \begin{center}
        \includegraphics[width=\textwidth]{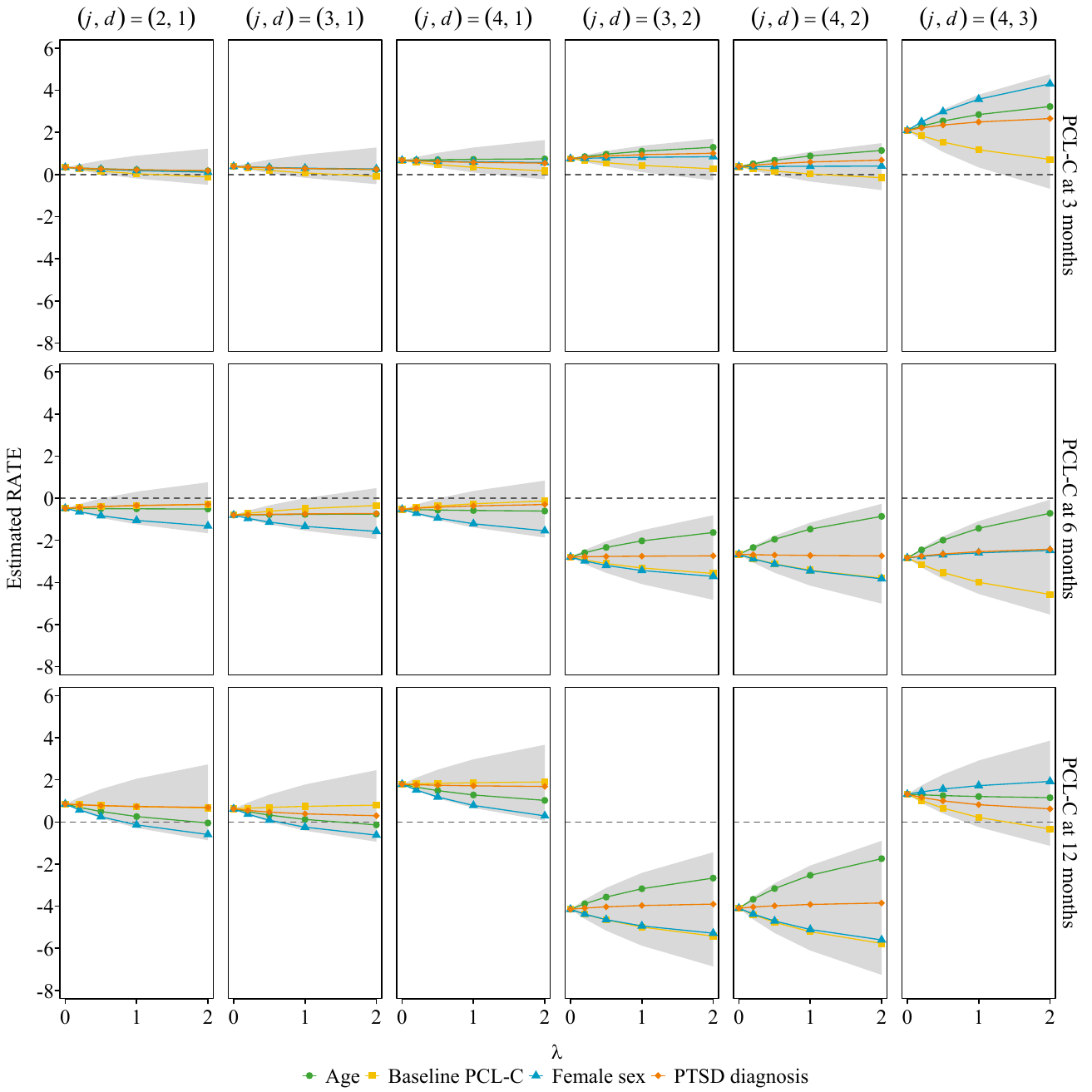}
        \caption{Sensitivity of the RATE estimates at $(j,d)$ to violations of the monotonicity assumption for the $3$-, $6$-, and $12$-month PCL-C outcomes under the nested exchangeable working correlation structure.}
        \label{fig:lambda}
    \end{center}
\end{figure}

\begin{table}[htbp]
\centering
\caption{Bias and empirical coverage (\%) at the nominal 95\% level for Scenario A under the simple exchangeable working correlation structure, based on $2{,}000$ replications with $I=32$ clusters. Model-robust variances account for uncertainty in $\overline{\bfX}_{0j}$ and are uncorrected (NC) or adjusted using the Mancl--DeRouen (MD) or Fay--Graubard (FG) correction. S and U denote smoothed and unsmoothed degrees of freedom, respectively. Numbers in $(\cdot)$ denote the empirical coverage of percentile intervals based on $500$ bootstrap resamples.}\label{tab:sim_a_simple}
\resizebox{\textwidth}{!}{
\begin{tabular}{lccccccccccccccccccccc}
\toprule
 &  & \multicolumn{20}{c}{Coverage (\%)} \\
\cmidrule(lr){3-22}
 &  &  & \multicolumn{9}{c}{Fixed standardization mean} & \multicolumn{9}{c}{Model-robust} &  \\
\cmidrule(lr){4-12}\cmidrule(lr){13-21}
Method & Bias & Model-based & NC$_{I-2}$ & MD$_{I-2}$ & FG$_{I-2}$ & NC$_{\mathrm{S}}$ & MD$_{\mathrm{S}}$ & FG$_{\mathrm{S}}$ & NC$_{\mathrm{U}}$ & MD$_{\mathrm{U}}$ & FG$_{\mathrm{U}}$ & NC$_{I-2}$ & MD$_{I-2}$ & FG$_{I-2}$ & NC$_{\mathrm{S}}$ & MD$_{\mathrm{S}}$ & FG$_{\mathrm{S}}$ & NC$_{\mathrm{U}}$ & MD$_{\mathrm{U}}$ & FG$_{\mathrm{U}}$ & Bootstrap \\
\midrule
\multicolumn{22}{l}{$(j,d)=(2,1)$} \\
\quad Unadjusted & -0.008 & 94.0 & 94.2 & 95.9 & 95.0 & 94.3 & 96.0 & 95.1 & 95.8 & 97.2 & 96.3 & 94.2 & 95.9 & 95.0 & 94.3 & 96.0 & 95.1 & 95.8 & 97.2 & 96.3 & 93.4 (92.2) \\
\quad ANCOVA1 & -0.001 & 80.8 & 93.6 & 95.0 & 94.2 & 93.8 & 95.0 & 94.3 & 95.1 & 96.5 & 95.7 & 93.6 & 95.0 & 94.2 & 93.8 & 95.0 & 94.3 & 95.1 & 96.5 & 95.7 & 92.5 (91.0) \\
\quad Overall-mean & -0.001 & 80.6 & 93.5 & 95.0 & 94.0 & 93.6 & 95.1 & 94.2 & 94.8 & 96.5 & 95.8 & 93.8 & 95.2 & 94.2 & 93.8 & 95.4 & 94.2 & 95.0 & 96.5 & 95.8 & 92.7 (91.0) \\
\quad g-formula & -0.001 & 81.0 & 93.5 & 95.1 & 94.1 & 93.7 & 95.2 & 94.1 & 95.0 & 96.5 & 95.6 & 93.7 & 95.3 & 94.2 & 93.7 & 95.4 & 94.2 & 95.1 & 96.7 & 95.8 & 92.9 (90.9) \\
\addlinespace
\multicolumn{22}{l}{$(j,d)=(3,1)$} \\
\quad Unadjusted & -0.008 & 94.0 & 94.2 & 95.9 & 95.0 & 94.3 & 96.0 & 95.1 & 95.8 & 97.2 & 96.3 & 94.2 & 95.9 & 95.0 & 94.3 & 96.0 & 95.1 & 95.8 & 97.2 & 96.3 & 93.4 (92.2) \\
\quad ANCOVA1 & -0.001 & 80.8 & 93.6 & 95.0 & 94.2 & 93.8 & 95.0 & 94.3 & 95.1 & 96.5 & 95.7 & 93.6 & 95.0 & 94.2 & 93.8 & 95.0 & 94.3 & 95.1 & 96.5 & 95.7 & 92.5 (91.0) \\
\quad Overall-mean & -0.001 & 80.6 & 93.5 & 95.0 & 94.0 & 93.6 & 95.1 & 94.2 & 94.8 & 96.5 & 95.8 & 93.8 & 95.2 & 94.2 & 93.8 & 95.4 & 94.2 & 95.0 & 96.5 & 95.8 & 92.7 (91.0) \\
\quad g-formula & -0.001 & 80.5 & 93.5 & 94.9 & 94.0 & 93.5 & 95.0 & 94.0 & 94.8 & 96.6 & 95.5 & 93.5 & 95.0 & 94.2 & 93.5 & 95.1 & 94.2 & 95.2 & 96.8 & 95.7 & 92.7 (91.3) \\
\addlinespace
\multicolumn{22}{l}{$(j,d)=(4,1)$} \\
\quad Unadjusted & -0.008 & 94.0 & 94.2 & 95.9 & 95.0 & 94.3 & 96.0 & 95.1 & 95.8 & 97.2 & 96.3 & 94.2 & 95.9 & 95.0 & 94.3 & 96.0 & 95.1 & 95.8 & 97.2 & 96.3 & 93.4 (92.2) \\
\quad ANCOVA1 & -0.001 & 80.8 & 93.6 & 95.0 & 94.2 & 93.8 & 95.0 & 94.3 & 95.1 & 96.5 & 95.7 & 93.6 & 95.0 & 94.2 & 93.8 & 95.0 & 94.3 & 95.1 & 96.5 & 95.7 & 92.5 (91.0) \\
\quad Overall-mean & -0.001 & 80.6 & 93.5 & 95.0 & 94.0 & 93.6 & 95.1 & 94.2 & 94.8 & 96.5 & 95.8 & 93.8 & 95.2 & 94.2 & 93.8 & 95.4 & 94.2 & 95.0 & 96.5 & 95.8 & 92.7 (91.0) \\
\quad g-formula & -0.001 & 80.7 & 93.2 & 94.9 & 93.7 & 93.2 & 95.0 & 93.8 & 95.0 & 96.5 & 95.5 & 93.3 & 95.2 & 93.9 & 93.4 & 95.3 & 94.0 & 95.1 & 96.7 & 96.0 & 92.4 (90.8) \\
\addlinespace
\multicolumn{22}{l}{$(j,d)=(3,2)$} \\
\quad Unadjusted & -0.011 & 93.9 & 94.3 & 95.7 & 95.0 & 94.4 & 95.7 & 95.2 & 95.4 & 97.2 & 96.5 & 94.3 & 95.7 & 95.0 & 94.4 & 95.7 & 95.2 & 95.4 & 97.2 & 96.5 & 93.4 (91.4) \\
\quad ANCOVA1 & -0.000 & 83.5 & 94.2 & 96.0 & 95.1 & 94.3 & 96.2 & 95.3 & 96.0 & 97.4 & 96.8 & 94.2 & 96.0 & 95.1 & 94.3 & 96.2 & 95.3 & 96.0 & 97.4 & 96.8 & 93.8 (92.2) \\
\quad Overall-mean & -0.000 & 83.5 & 93.8 & 95.9 & 94.8 & 93.9 & 96.0 & 95.0 & 95.8 & 97.3 & 96.5 & 93.9 & 95.8 & 94.8 & 94.0 & 96.0 & 94.8 & 95.8 & 97.5 & 96.6 & 93.4 (92.0) \\
\quad g-formula & -0.000 & 83.8 & 93.9 & 95.8 & 94.8 & 94.0 & 96.1 & 95.0 & 95.7 & 97.4 & 96.6 & 93.7 & 96.2 & 94.8 & 94.0 & 96.2 & 95.0 & 95.8 & 97.4 & 96.6 & 93.4 (91.9) \\
\addlinespace
\multicolumn{22}{l}{$(j,d)=(4,2)$} \\
\quad Unadjusted & -0.011 & 93.9 & 94.3 & 95.7 & 95.0 & 94.4 & 95.7 & 95.2 & 95.4 & 97.2 & 96.5 & 94.3 & 95.7 & 95.0 & 94.4 & 95.7 & 95.2 & 95.4 & 97.2 & 96.5 & 93.4 (91.4) \\
\quad ANCOVA1 & -0.000 & 83.5 & 94.2 & 96.0 & 95.1 & 94.3 & 96.2 & 95.3 & 96.0 & 97.4 & 96.8 & 94.2 & 96.0 & 95.1 & 94.3 & 96.2 & 95.3 & 96.0 & 97.4 & 96.8 & 93.8 (92.2) \\
\quad Overall-mean & -0.000 & 83.5 & 93.8 & 95.9 & 94.8 & 93.9 & 96.0 & 95.0 & 95.8 & 97.3 & 96.5 & 93.9 & 95.8 & 94.8 & 94.0 & 96.0 & 94.8 & 95.8 & 97.5 & 96.6 & 93.4 (92.0) \\
\quad g-formula & -0.001 & 83.8 & 93.7 & 95.9 & 94.9 & 93.8 & 96.0 & 95.0 & 95.6 & 97.3 & 96.8 & 93.9 & 96.1 & 95.1 & 94.1 & 96.2 & 95.3 & 95.8 & 97.5 & 96.8 & 93.8 (92.5) \\
\addlinespace
\multicolumn{22}{l}{$(j,d)=(4,3)$} \\
\quad Unadjusted & -0.015 & 93.9 & 93.5 & 95.0 & 94.5 & 93.8 & 95.3 & 94.8 & 95.2 & 96.7 & 96.3 & 93.5 & 95.0 & 94.5 & 93.8 & 95.3 & 94.8 & 95.2 & 96.7 & 96.3 & 93.4 (91.8) \\
\quad ANCOVA1 & -0.003 & 82.0 & 93.1 & 95.0 & 94.4 & 93.5 & 95.3 & 94.7 & 95.2 & 96.9 & 96.6 & 93.1 & 95.0 & 94.4 & 93.5 & 95.3 & 94.7 & 95.2 & 96.9 & 96.6 & 92.5 (91.2) \\
\quad Overall-mean & -0.003 & 82.0 & 93.0 & 95.3 & 94.3 & 93.3 & 95.5 & 94.5 & 95.0 & 96.9 & 96.5 & 93.0 & 95.3 & 94.5 & 93.4 & 95.5 & 94.7 & 95.1 & 96.9 & 96.5 & 92.8 (91.2) \\
\quad g-formula & -0.003 & 82.0 & 93.0 & 95.5 & 94.5 & 93.2 & 95.8 & 94.8 & 95.2 & 97.0 & 96.5 & 93.2 & 95.5 & 94.7 & 93.6 & 95.8 & 94.8 & 95.2 & 96.7 & 96.5 & 93.0 (91.6) \\
\bottomrule
\end{tabular}}
\end{table}

\begin{table}[htbp]
\centering
\caption{Bias and empirical coverage (\%) at the nominal 95\% level for Scenario B under the simple exchangeable working correlation structure, based on $2{,}000$ replications with $I=32$ clusters. Model-robust variances account for uncertainty in $\overline{\bfX}_{0j}$ and are uncorrected (NC) or adjusted using the Mancl--DeRouen (MD) or Fay--Graubard (FG) correction. S and U denote smoothed and unsmoothed degrees of freedom, respectively. Numbers in $(\cdot)$ denote the empirical coverage of percentile intervals based on $500$ bootstrap resamples.}\label{tab:sim_b_simple}
\resizebox{\textwidth}{!}{
\begin{tabular}{lccccccccccccccccccccc}
\toprule
 &  & \multicolumn{20}{c}{Coverage (\%)} \\
\cmidrule(lr){3-22}
 &  &  & \multicolumn{9}{c}{Fixed standardization mean} & \multicolumn{9}{c}{Model-robust} &  \\
\cmidrule(lr){4-12}\cmidrule(lr){13-21}
Method & Bias & Model-based & NC$_{I-2}$ & MD$_{I-2}$ & FG$_{I-2}$ & NC$_{\mathrm{S}}$ & MD$_{\mathrm{S}}$ & FG$_{\mathrm{S}}$ & NC$_{\mathrm{U}}$ & MD$_{\mathrm{U}}$ & FG$_{\mathrm{U}}$ & NC$_{I-2}$ & MD$_{I-2}$ & FG$_{I-2}$ & NC$_{\mathrm{S}}$ & MD$_{\mathrm{S}}$ & FG$_{\mathrm{S}}$ & NC$_{\mathrm{U}}$ & MD$_{\mathrm{U}}$ & FG$_{\mathrm{U}}$ & Bootstrap \\
\midrule
\multicolumn{22}{l}{$(j,d)=(2,1)$} \\
\quad Unadjusted & 0.524 & 1.4 & 4.2 & 5.2 & 4.7 & 4.2 & 5.5 & 4.7 & 5.6 & 7.8 & 6.5 & 4.2 & 5.2 & 4.7 & 4.2 & 5.5 & 4.7 & 5.6 & 7.8 & 6.5 & 3.4 (2.8) \\
\quad ANCOVA1 & 0.001 & 76.4 & 94.2 & 96.0 & 94.8 & 94.2 & 96.0 & 95.0 & 95.8 & 97.0 & 96.3 & 94.2 & 96.0 & 94.8 & 94.2 & 96.0 & 95.0 & 95.8 & 97.0 & 96.3 & 93.0 (91.8) \\
\quad Overall-mean & 0.001 & 76.0 & 94.0 & 95.8 & 94.7 & 94.2 & 95.8 & 94.8 & 95.8 & 97.0 & 96.3 & 94.1 & 95.8 & 94.7 & 94.2 & 96.0 & 95.0 & 95.9 & 97.0 & 96.4 & 93.0 (92.2) \\
\quad g-formula & 0.000 & 76.8 & 94.2 & 96.0 & 94.8 & 94.3 & 96.0 & 94.9 & 95.8 & 97.1 & 96.3 & 94.3 & 96.1 & 95.0 & 94.3 & 96.2 & 95.0 & 95.8 & 97.2 & 96.4 & 93.3 (92.0) \\
\addlinespace
\multicolumn{22}{l}{$(j,d)=(3,1)$} \\
\quad Unadjusted & 0.524 & 1.4 & 4.2 & 5.2 & 4.7 & 4.2 & 5.5 & 4.7 & 5.6 & 7.8 & 6.5 & 4.2 & 5.2 & 4.7 & 4.2 & 5.5 & 4.7 & 5.6 & 7.8 & 6.5 & 3.4 (2.8) \\
\quad ANCOVA1 & 0.001 & 76.4 & 94.2 & 96.0 & 94.8 & 94.2 & 96.0 & 95.0 & 95.8 & 97.0 & 96.3 & 94.2 & 96.0 & 94.8 & 94.2 & 96.0 & 95.0 & 95.8 & 97.0 & 96.3 & 93.0 (91.8) \\
\quad Overall-mean & 0.001 & 76.0 & 94.0 & 95.8 & 94.7 & 94.2 & 95.8 & 94.8 & 95.8 & 97.0 & 96.3 & 94.1 & 95.8 & 94.7 & 94.2 & 96.0 & 95.0 & 95.9 & 97.0 & 96.4 & 93.0 (92.2) \\
\quad g-formula & 0.000 & 76.5 & 94.2 & 96.0 & 94.7 & 94.3 & 96.0 & 94.9 & 96.0 & 96.9 & 96.2 & 94.3 & 96.0 & 95.0 & 94.5 & 96.3 & 95.2 & 96.0 & 97.0 & 96.2 & 93.7 (91.8) \\
\addlinespace
\multicolumn{22}{l}{$(j,d)=(4,1)$} \\
\quad Unadjusted & 0.524 & 1.4 & 4.2 & 5.2 & 4.7 & 4.2 & 5.5 & 4.7 & 5.6 & 7.8 & 6.5 & 4.2 & 5.2 & 4.7 & 4.2 & 5.5 & 4.7 & 5.6 & 7.8 & 6.5 & 3.4 (2.8) \\
\quad ANCOVA1 & 0.001 & 76.4 & 94.2 & 96.0 & 94.8 & 94.2 & 96.0 & 95.0 & 95.8 & 97.0 & 96.3 & 94.2 & 96.0 & 94.8 & 94.2 & 96.0 & 95.0 & 95.8 & 97.0 & 96.3 & 93.0 (91.8) \\
\quad Overall-mean & 0.001 & 76.0 & 94.0 & 95.8 & 94.7 & 94.2 & 95.8 & 94.8 & 95.8 & 97.0 & 96.3 & 94.1 & 95.8 & 94.7 & 94.2 & 96.0 & 95.0 & 95.9 & 97.0 & 96.4 & 93.0 (92.2) \\
\quad g-formula & 0.001 & 76.3 & 94.2 & 95.9 & 94.7 & 94.2 & 96.0 & 94.8 & 95.8 & 97.0 & 96.3 & 94.4 & 95.8 & 94.8 & 94.5 & 96.0 & 94.9 & 95.8 & 97.2 & 96.3 & 93.7 (92.2) \\
\addlinespace
\multicolumn{22}{l}{$(j,d)=(3,2)$} \\
\quad Unadjusted & 0.515 & 14.2 & 20.1 & 25.1 & 23.2 & 20.8 & 25.8 & 24.0 & 26.1 & 31.8 & 29.8 & 20.1 & 25.1 & 23.2 & 20.8 & 25.8 & 24.0 & 26.1 & 31.8 & 29.8 & 19.2 (17.1) \\
\quad ANCOVA1 & -0.001 & 78.8 & 93.5 & 95.0 & 94.5 & 93.8 & 95.1 & 94.8 & 95.2 & 96.8 & 96.4 & 93.5 & 95.0 & 94.5 & 93.8 & 95.1 & 94.8 & 95.2 & 96.8 & 96.4 & 92.5 (91.2) \\
\quad Overall-mean & -0.001 & 78.7 & 93.0 & 95.0 & 94.2 & 93.3 & 95.3 & 94.5 & 95.0 & 96.8 & 96.0 & 93.2 & 95.0 & 94.3 & 93.5 & 95.5 & 94.5 & 95.0 & 96.8 & 96.2 & 92.2 (91.0) \\
\quad g-formula & -0.001 & 78.5 & 93.1 & 95.0 & 94.5 & 93.3 & 95.2 & 94.7 & 95.2 & 96.7 & 96.4 & 93.0 & 95.1 & 94.5 & 93.2 & 95.3 & 94.7 & 95.2 & 96.7 & 96.3 & 92.4 (90.9) \\
\addlinespace
\multicolumn{22}{l}{$(j,d)=(4,2)$} \\
\quad Unadjusted & 0.515 & 14.2 & 20.1 & 25.1 & 23.2 & 20.8 & 25.8 & 24.0 & 26.1 & 31.8 & 29.8 & 20.1 & 25.1 & 23.2 & 20.8 & 25.8 & 24.0 & 26.1 & 31.8 & 29.8 & 19.2 (17.1) \\
\quad ANCOVA1 & -0.001 & 78.8 & 93.5 & 95.0 & 94.5 & 93.8 & 95.1 & 94.8 & 95.2 & 96.8 & 96.4 & 93.5 & 95.0 & 94.5 & 93.8 & 95.1 & 94.8 & 95.2 & 96.8 & 96.4 & 92.5 (91.2) \\
\quad Overall-mean & -0.001 & 78.7 & 93.0 & 95.0 & 94.2 & 93.3 & 95.3 & 94.5 & 95.0 & 96.8 & 96.0 & 93.2 & 95.0 & 94.3 & 93.5 & 95.5 & 94.5 & 95.0 & 96.8 & 96.2 & 92.2 (91.0) \\
\quad g-formula & -0.000 & 79.0 & 92.8 & 95.0 & 94.2 & 92.8 & 95.3 & 94.3 & 95.3 & 96.7 & 96.2 & 93.0 & 95.2 & 94.3 & 93.1 & 95.3 & 94.5 & 95.2 & 96.6 & 96.1 & 92.2 (91.2) \\
\addlinespace
\multicolumn{22}{l}{$(j,d)=(4,3)$} \\
\quad Unadjusted & 0.512 & 34.1 & 42.1 & 47.4 & 47.1 & 43.0 & 48.6 & 47.9 & 49.0 & 55.9 & 55.4 & 42.1 & 47.4 & 47.1 & 43.0 & 48.6 & 47.9 & 49.0 & 55.9 & 55.4 & 40.6 (37.6) \\
\quad ANCOVA1 & 0.001 & 77.8 & 92.8 & 95.0 & 95.2 & 93.2 & 95.2 & 95.3 & 95.2 & 96.5 & 96.8 & 92.8 & 95.0 & 95.2 & 93.2 & 95.2 & 95.3 & 95.2 & 96.5 & 96.8 & 92.4 (90.8) \\
\quad Overall-mean & 0.001 & 78.0 & 92.8 & 94.8 & 94.8 & 93.2 & 95.0 & 95.2 & 94.8 & 96.4 & 96.6 & 92.8 & 94.8 & 95.0 & 93.3 & 95.1 & 95.2 & 94.9 & 96.5 & 96.7 & 92.3 (90.8) \\
\quad g-formula & 0.001 & 77.6 & 92.8 & 94.8 & 95.0 & 93.0 & 95.0 & 95.3 & 94.8 & 96.5 & 96.6 & 92.6 & 95.0 & 94.8 & 93.1 & 95.3 & 95.2 & 95.0 & 96.4 & 96.7 & 91.8 (90.8) \\
\bottomrule
\end{tabular}}
\end{table}

\begin{table}[htbp]
\centering
\caption{Bias and empirical coverage (\%) at the nominal 95\% level for Scenario C under the simple exchangeable working correlation structure, based on $2{,}000$ replications with $I=32$ clusters. Model-robust variances account for uncertainty in $\overline{\bfX}_{0j}$ and are uncorrected (NC) or adjusted using the Mancl--DeRouen (MD) or Fay--Graubard (FG) correction. S and U denote smoothed and unsmoothed degrees of freedom, respectively. Numbers in $(\cdot)$ denote the empirical coverage of percentile intervals based on $500$ bootstrap resamples.}\label{tab:sim_c_simple}
\resizebox{\textwidth}{!}{
\begin{tabular}{lccccccccccccccccccccc}
\toprule
 &  & \multicolumn{20}{c}{Coverage (\%)} \\
\cmidrule(lr){3-22}
 &  &  & \multicolumn{9}{c}{Fixed standardization mean} & \multicolumn{9}{c}{Model-robust} &  \\
\cmidrule(lr){4-12}\cmidrule(lr){13-21}
Method & Bias & Model-based & NC$_{I-2}$ & MD$_{I-2}$ & FG$_{I-2}$ & NC$_{\mathrm{S}}$ & MD$_{\mathrm{S}}$ & FG$_{\mathrm{S}}$ & NC$_{\mathrm{U}}$ & MD$_{\mathrm{U}}$ & FG$_{\mathrm{U}}$ & NC$_{I-2}$ & MD$_{I-2}$ & FG$_{I-2}$ & NC$_{\mathrm{S}}$ & MD$_{\mathrm{S}}$ & FG$_{\mathrm{S}}$ & NC$_{\mathrm{U}}$ & MD$_{\mathrm{U}}$ & FG$_{\mathrm{U}}$ & Bootstrap \\
\midrule
\multicolumn{22}{l}{$(j,d)=(2,1)$} \\
\quad Unadjusted & 0.794 & 0.6 & 0.4 & 0.5 & 0.9 & 0.5 & 0.5 & 0.9 & 0.6 & 0.7 & 4.0 & 0.4 & 0.5 & 0.9 & 0.5 & 0.5 & 0.9 & 0.6 & 0.7 & 4.0 & 0.3 (0.3) \\
\quad ANCOVA1 & -0.079 & 58.4 & 89.0 & 90.9 & 92.7 & 89.0 & 91.0 & 93.0 & 91.7 & 93.6 & 95.2 & 89.0 & 90.9 & 92.7 & 89.0 & 91.0 & 93.0 & 91.7 & 93.6 & 95.2 & 88.0 (85.7) \\
\quad Overall-mean & 0.259 & 7.8 & 18.4 & 21.2 & 19.1 & 18.6 & 21.4 & 19.2 & 22.1 & 25.9 & 23.2 & 36.6 & 41.1 & 38.5 & 37.0 & 41.5 & 38.9 & 43.1 & 47.9 & 45.2 & 33.7 (30.8) \\
\quad g-formula & -0.003 & 51.0 & 72.2 & 76.0 & 73.6 & 72.3 & 76.2 & 73.7 & 75.5 & 80.0 & 77.7 & 93.6 & 95.5 & 94.6 & 93.8 & 95.6 & 94.7 & 96.2 & 97.2 & 96.5 & 92.3 (90.5) \\
\addlinespace
\multicolumn{22}{l}{$(j,d)=(3,1)$} \\
\quad Unadjusted & 0.795 & 0.6 & 0.4 & 0.5 & 0.8 & 0.4 & 0.5 & 0.9 & 0.6 & 0.7 & 4.0 & 0.4 & 0.5 & 0.8 & 0.4 & 0.5 & 0.9 & 0.6 & 0.7 & 4.0 & 0.3 (0.3) \\
\quad ANCOVA1 & -0.077 & 58.5 & 89.0 & 90.9 & 93.0 & 89.2 & 91.2 & 93.1 & 91.8 & 93.8 & 95.2 & 89.0 & 90.9 & 93.0 & 89.2 & 91.2 & 93.1 & 91.8 & 93.8 & 95.2 & 88.2 (85.9) \\
\quad Overall-mean & 0.260 & 7.5 & 18.1 & 20.9 & 19.1 & 18.3 & 21.2 & 19.1 & 21.6 & 25.4 & 22.8 & 36.2 & 40.6 & 38.2 & 36.5 & 41.1 & 38.5 & 42.7 & 47.7 & 45.0 & 33.3 (30.4) \\
\quad g-formula & -0.001 & 45.4 & 64.8 & 68.8 & 66.3 & 64.8 & 69.0 & 66.6 & 68.9 & 73.2 & 70.7 & 93.0 & 94.3 & 93.5 & 93.4 & 94.8 & 94.0 & 95.2 & 96.4 & 95.8 & 92.3 (90.9) \\
\addlinespace
\multicolumn{22}{l}{$(j,d)=(4,1)$} \\
\quad Unadjusted & 0.797 & 0.5 & 0.4 & 0.5 & 0.8 & 0.4 & 0.5 & 0.9 & 0.6 & 0.7 & 4.0 & 0.4 & 0.5 & 0.8 & 0.4 & 0.5 & 0.9 & 0.6 & 0.7 & 4.0 & 0.3 (0.3) \\
\quad ANCOVA1 & -0.076 & 58.5 & 89.1 & 91.0 & 93.1 & 89.2 & 91.3 & 93.2 & 92.0 & 93.8 & 95.3 & 89.1 & 91.0 & 93.1 & 89.2 & 91.3 & 93.2 & 92.0 & 93.8 & 95.3 & 88.3 (86.1) \\
\quad Overall-mean & 0.262 & 7.2 & 17.8 & 20.5 & 18.9 & 17.9 & 20.6 & 18.9 & 21.2 & 24.9 & 22.3 & 35.6 & 40.2 & 37.5 & 36.0 & 40.5 & 38.0 & 42.4 & 47.2 & 44.5 & 32.9 (30.1) \\
\quad g-formula & -0.003 & 37.0 & 54.0 & 57.8 & 55.0 & 54.2 & 58.1 & 55.2 & 57.8 & 61.0 & 59.0 & 90.0 & 93.0 & 91.8 & 92.3 & 95.2 & 94.0 & 95.0 & 97.2 & 95.8 & 89.8 (88.0) \\
\addlinespace
\multicolumn{22}{l}{$(j,d)=(3,2)$} \\
\quad Unadjusted & 0.936 & 4.9 & 5.5 & 7.5 & 11.2 & 6.0 & 7.5 & 11.6 & 8.3 & 11.2 & 21.4 & 5.5 & 7.5 & 11.2 & 6.0 & 7.5 & 11.6 & 8.3 & 11.2 & 21.4 & 5.1 (3.8) \\
\quad ANCOVA1 & 0.072 & 59.6 & 92.1 & 94.0 & 95.8 & 92.5 & 94.2 & 95.9 & 94.2 & 95.5 & 97.8 & 92.1 & 94.0 & 95.8 & 92.5 & 94.2 & 95.9 & 94.2 & 95.5 & 97.8 & 91.9 (89.3) \\
\quad Overall-mean & 0.394 & 4.8 & 11.1 & 13.4 & 12.2 & 11.2 & 13.8 & 12.3 & 14.0 & 17.1 & 15.8 & 29.1 & 33.3 & 32.1 & 29.6 & 34.0 & 32.6 & 36.2 & 41.0 & 38.7 & 26.8 (24.3) \\
\quad g-formula & 0.002 & 43.4 & 61.0 & 65.0 & 63.9 & 61.7 & 65.7 & 64.3 & 65.6 & 69.7 & 68.2 & 92.5 & 94.2 & 93.2 & 93.0 & 94.7 & 94.0 & 95.2 & 96.7 & 95.8 & 91.8 (91.0) \\
\addlinespace
\multicolumn{22}{l}{$(j,d)=(4,2)$} \\
\quad Unadjusted & 0.938 & 4.8 & 5.5 & 7.3 & 11.2 & 5.8 & 7.5 & 11.3 & 8.2 & 11.1 & 21.4 & 5.5 & 7.3 & 11.2 & 5.8 & 7.5 & 11.3 & 8.2 & 11.1 & 21.4 & 5.0 (3.8) \\
\quad ANCOVA1 & 0.074 & 59.2 & 92.0 & 93.9 & 95.6 & 92.5 & 94.1 & 95.9 & 94.2 & 95.5 & 97.7 & 92.0 & 93.9 & 95.6 & 92.5 & 94.1 & 95.9 & 94.2 & 95.5 & 97.7 & 91.8 (89.2) \\
\quad Overall-mean & 0.396 & 4.5 & 10.8 & 13.2 & 12.1 & 11.1 & 13.4 & 12.2 & 13.7 & 16.9 & 15.2 & 28.8 & 33.0 & 31.8 & 29.1 & 33.4 & 32.2 & 35.8 & 40.6 & 38.0 & 26.1 (23.8) \\
\quad g-formula & -0.000 & 34.5 & 50.9 & 54.3 & 52.4 & 51.2 & 54.5 & 52.7 & 54.3 & 57.7 & 56.8 & 89.3 & 93.1 & 91.3 & 92.6 & 95.2 & 94.0 & 94.8 & 97.4 & 95.8 & 89.7 (87.8) \\
\addlinespace
\multicolumn{22}{l}{$(j,d)=(4,3)$} \\
\quad Unadjusted & 1.054 & 16.1 & 21.9 & 27.1 & 36.0 & 22.8 & 28.1 & 36.8 & 29.6 & 35.4 & 50.8 & 21.9 & 27.1 & 36.0 & 22.8 & 28.1 & 36.8 & 29.6 & 35.4 & 50.8 & 20.8 (18.9) \\
\quad ANCOVA1 & 0.206 & 47.9 & 86.7 & 89.3 & 92.5 & 87.2 & 89.8 & 93.0 & 90.3 & 92.7 & 96.3 & 86.7 & 89.3 & 92.5 & 87.2 & 89.8 & 93.0 & 90.3 & 92.7 & 96.3 & 86.5 (83.5) \\
\quad Overall-mean & 0.524 & 4.5 & 11.2 & 13.4 & 13.3 & 11.7 & 14.2 & 13.6 & 13.8 & 16.8 & 16.9 & 29.2 & 33.4 & 32.8 & 29.9 & 34.2 & 33.8 & 35.5 & 40.9 & 40.5 & 26.9 (24.8) \\
\quad g-formula & -0.005 & 34.7 & 49.9 & 53.3 & 53.4 & 50.3 & 54.2 & 54.0 & 53.9 & 57.3 & 57.6 & 89.6 & 92.9 & 91.4 & 92.3 & 95.5 & 94.2 & 95.3 & 97.3 & 96.1 & 89.4 (88.2) \\
\bottomrule
\end{tabular}}
\end{table}

\begin{table}[htbp]
\centering
\caption{Bias and empirical coverage (\%) at the nominal 95\% level for Scenario A under the nested exchangeable working correlation structure, based on $2{,}000$ replications with $I=32$ clusters. Model-robust variances account for uncertainty in $\overline{\bfX}_{0j}$ and are uncorrected (NC) or adjusted using the Mancl--DeRouen (MD) or Fay--Graubard (FG) correction. S and U denote smoothed and unsmoothed degrees of freedom, respectively. Numbers in $(\cdot)$ denote the empirical coverage of percentile intervals based on $500$ bootstrap resamples.}\label{tab:sim_a_nested}
\resizebox{\textwidth}{!}{
\begin{tabular}{lccccccccccccccccccccc}
\toprule
 &  & \multicolumn{20}{c}{Coverage (\%)} \\
\cmidrule(lr){3-22}
 &  &  & \multicolumn{9}{c}{Fixed standardization mean} & \multicolumn{9}{c}{Model-robust} &  \\
\cmidrule(lr){4-12}\cmidrule(lr){13-21}
Method & Bias & Model-based & NC$_{I-2}$ & MD$_{I-2}$ & FG$_{I-2}$ & NC$_{\mathrm{S}}$ & MD$_{\mathrm{S}}$ & FG$_{\mathrm{S}}$ & NC$_{\mathrm{U}}$ & MD$_{\mathrm{U}}$ & FG$_{\mathrm{U}}$ & NC$_{I-2}$ & MD$_{I-2}$ & FG$_{I-2}$ & NC$_{\mathrm{S}}$ & MD$_{\mathrm{S}}$ & FG$_{\mathrm{S}}$ & NC$_{\mathrm{U}}$ & MD$_{\mathrm{U}}$ & FG$_{\mathrm{U}}$ & Bootstrap \\
\midrule
\multicolumn{22}{l}{$(j,d)=(2,1)$} \\
\quad Unadjusted & -0.008 & 95.5 & 93.9 & 96.0 & 95.1 & 94.1 & 96.1 & 95.2 & 96.0 & 97.1 & 96.6 & 93.9 & 96.0 & 95.1 & 94.1 & 96.1 & 95.2 & 96.0 & 97.1 & 96.6 & 94.2 (93.4) \\
\quad ANCOVA1 & -0.001 & 94.4 & 93.4 & 95.1 & 93.8 & 93.5 & 95.1 & 93.8 & 95.1 & 96.1 & 95.7 & 93.4 & 95.1 & 93.8 & 93.5 & 95.1 & 93.8 & 95.1 & 96.1 & 95.7 & 92.8 (91.3) \\
\quad Overall-mean & -0.001 & 94.3 & 93.3 & 95.3 & 94.2 & 93.3 & 95.3 & 94.2 & 95.1 & 96.3 & 95.5 & 93.2 & 95.2 & 94.1 & 93.2 & 95.2 & 94.1 & 95.0 & 96.4 & 95.6 & 93.1 (91.7) \\
\quad g-formula & -0.001 & 94.2 & 93.2 & 95.1 & 93.8 & 93.2 & 95.2 & 93.8 & 95.0 & 96.2 & 95.3 & 93.3 & 95.1 & 94.0 & 93.3 & 95.1 & 94.0 & 95.0 & 96.3 & 95.4 & 92.8 (91.9) \\
\addlinespace
\multicolumn{22}{l}{$(j,d)=(3,1)$} \\
\quad Unadjusted & -0.008 & 95.5 & 93.9 & 96.0 & 95.1 & 94.1 & 96.1 & 95.2 & 96.0 & 97.1 & 96.6 & 93.9 & 96.0 & 95.1 & 94.1 & 96.1 & 95.2 & 96.0 & 97.1 & 96.6 & 94.2 (93.4) \\
\quad ANCOVA1 & -0.001 & 94.4 & 93.4 & 95.1 & 93.8 & 93.5 & 95.1 & 93.8 & 95.1 & 96.1 & 95.7 & 93.4 & 95.1 & 93.8 & 93.5 & 95.1 & 93.8 & 95.1 & 96.1 & 95.7 & 92.8 (91.3) \\
\quad Overall-mean & -0.001 & 94.3 & 93.3 & 95.3 & 94.2 & 93.3 & 95.3 & 94.2 & 95.1 & 96.3 & 95.5 & 93.2 & 95.2 & 94.1 & 93.2 & 95.2 & 94.1 & 95.0 & 96.4 & 95.6 & 93.1 (91.7) \\
\quad g-formula & -0.001 & 94.2 & 93.3 & 94.8 & 93.8 & 93.4 & 94.8 & 93.8 & 94.8 & 96.3 & 95.5 & 93.2 & 95.0 & 94.0 & 93.2 & 95.0 & 94.1 & 94.9 & 96.4 & 95.5 & 93.4 (91.8) \\
\addlinespace
\multicolumn{22}{l}{$(j,d)=(4,1)$} \\
\quad Unadjusted & -0.008 & 95.5 & 93.9 & 96.0 & 95.1 & 94.1 & 96.1 & 95.2 & 96.0 & 97.1 & 96.6 & 93.9 & 96.0 & 95.1 & 94.1 & 96.1 & 95.2 & 96.0 & 97.1 & 96.6 & 94.2 (93.4) \\
\quad ANCOVA1 & -0.001 & 94.4 & 93.4 & 95.1 & 93.8 & 93.5 & 95.1 & 93.8 & 95.1 & 96.1 & 95.7 & 93.4 & 95.1 & 93.8 & 93.5 & 95.1 & 93.8 & 95.1 & 96.1 & 95.7 & 92.8 (91.3) \\
\quad Overall-mean & -0.001 & 94.3 & 93.3 & 95.3 & 94.2 & 93.3 & 95.3 & 94.2 & 95.1 & 96.3 & 95.5 & 93.2 & 95.2 & 94.1 & 93.2 & 95.2 & 94.1 & 95.0 & 96.4 & 95.6 & 93.1 (91.7) \\
\quad g-formula & -0.001 & 93.8 & 93.1 & 94.8 & 93.7 & 93.1 & 94.8 & 93.7 & 94.8 & 96.2 & 95.1 & 93.0 & 95.0 & 93.8 & 93.0 & 95.0 & 93.9 & 94.9 & 96.3 & 95.3 & 93.1 (91.8) \\
\addlinespace
\multicolumn{22}{l}{$(j,d)=(3,2)$} \\
\quad Unadjusted & -0.011 & 95.3 & 94.1 & 95.6 & 95.0 & 94.2 & 95.7 & 95.1 & 95.4 & 97.0 & 96.4 & 94.1 & 95.6 & 95.0 & 94.2 & 95.7 & 95.1 & 95.4 & 97.0 & 96.4 & 94.3 (92.0) \\
\quad ANCOVA1 & -0.000 & 95.5 & 94.5 & 96.1 & 95.5 & 94.7 & 96.2 & 95.6 & 96.3 & 97.5 & 96.9 & 94.5 & 96.1 & 95.5 & 94.7 & 96.2 & 95.6 & 96.3 & 97.5 & 96.9 & 94.8 (93.6) \\
\quad Overall-mean & -0.000 & 95.2 & 94.5 & 96.2 & 95.3 & 94.5 & 96.2 & 95.5 & 96.2 & 97.6 & 97.0 & 94.4 & 96.2 & 95.4 & 94.5 & 96.2 & 95.5 & 96.2 & 97.6 & 97.0 & 93.5 (92.6) \\
\quad g-formula & -0.000 & 95.2 & 94.5 & 96.3 & 95.2 & 94.6 & 96.5 & 95.4 & 96.2 & 97.5 & 97.0 & 94.5 & 96.3 & 95.3 & 94.5 & 96.4 & 95.4 & 96.3 & 97.5 & 97.0 & 93.8 (92.5) \\
\addlinespace
\multicolumn{22}{l}{$(j,d)=(4,2)$} \\
\quad Unadjusted & -0.011 & 95.3 & 94.1 & 95.6 & 95.0 & 94.2 & 95.7 & 95.1 & 95.4 & 97.0 & 96.4 & 94.1 & 95.6 & 95.0 & 94.2 & 95.7 & 95.1 & 95.4 & 97.0 & 96.4 & 94.3 (92.0) \\
\quad ANCOVA1 & -0.000 & 95.5 & 94.5 & 96.1 & 95.5 & 94.7 & 96.2 & 95.6 & 96.3 & 97.5 & 96.9 & 94.5 & 96.1 & 95.5 & 94.7 & 96.2 & 95.6 & 96.3 & 97.5 & 96.9 & 94.8 (93.6) \\
\quad Overall-mean & -0.000 & 95.2 & 94.5 & 96.2 & 95.3 & 94.5 & 96.2 & 95.5 & 96.2 & 97.6 & 97.0 & 94.4 & 96.2 & 95.4 & 94.5 & 96.2 & 95.5 & 96.2 & 97.6 & 97.0 & 93.5 (92.6) \\
\quad g-formula & -0.001 & 95.3 & 94.2 & 96.2 & 95.2 & 94.3 & 96.3 & 95.2 & 96.2 & 97.5 & 96.9 & 94.5 & 96.1 & 95.2 & 94.5 & 96.1 & 95.4 & 96.1 & 97.5 & 96.8 & 93.9 (92.4) \\
\addlinespace
\multicolumn{22}{l}{$(j,d)=(4,3)$} \\
\quad Unadjusted & -0.015 & 95.2 & 93.5 & 95.1 & 94.6 & 93.7 & 95.2 & 94.8 & 95.2 & 96.3 & 96.1 & 93.5 & 95.1 & 94.6 & 93.7 & 95.2 & 94.8 & 95.2 & 96.3 & 96.1 & 94.5 (93.8) \\
\quad ANCOVA1 & -0.004 & 94.1 & 92.9 & 95.0 & 94.2 & 93.4 & 95.1 & 94.5 & 95.0 & 96.5 & 96.1 & 92.9 & 95.0 & 94.2 & 93.4 & 95.1 & 94.5 & 95.0 & 96.5 & 96.1 & 93.2 (91.6) \\
\quad Overall-mean & -0.003 & 94.2 & 92.8 & 95.0 & 94.1 & 93.0 & 95.2 & 94.5 & 95.0 & 96.7 & 96.0 & 92.8 & 95.0 & 94.0 & 93.1 & 95.2 & 94.5 & 95.0 & 96.7 & 96.0 & 92.4 (90.8) \\
\quad g-formula & -0.003 & 94.5 & 92.8 & 94.8 & 94.0 & 93.1 & 95.0 & 94.3 & 95.0 & 96.7 & 96.0 & 93.2 & 94.8 & 94.2 & 93.5 & 95.0 & 94.3 & 95.2 & 96.7 & 96.0 & 92.7 (91.1) \\
\bottomrule
\end{tabular}}
\end{table}

\begin{table}[htbp]
\centering
\caption{Bias and empirical coverage (\%) at the nominal 95\% level for Scenario B under the nested exchangeable working correlation structure, based on $2{,}000$ replications with $I=32$ clusters. Model-robust variances account for uncertainty in $\overline{\bfX}_{0j}$ and are uncorrected (NC) or adjusted using the Mancl--DeRouen (MD) or Fay--Graubard (FG) correction. S and U denote smoothed and unsmoothed degrees of freedom, respectively. Numbers in $(\cdot)$ denote the empirical coverage of percentile intervals based on $500$ bootstrap resamples.}\label{tab:sim_b_nested}
\resizebox{\textwidth}{!}{
\begin{tabular}{lccccccccccccccccccccc}
\toprule
 &  & \multicolumn{20}{c}{Coverage (\%)} \\
\cmidrule(lr){3-22}
 &  &  & \multicolumn{9}{c}{Fixed standardization mean} & \multicolumn{9}{c}{Model-robust} &  \\
\cmidrule(lr){4-12}\cmidrule(lr){13-21}
Method & Bias & Model-based & NC$_{I-2}$ & MD$_{I-2}$ & FG$_{I-2}$ & NC$_{\mathrm{S}}$ & MD$_{\mathrm{S}}$ & FG$_{\mathrm{S}}$ & NC$_{\mathrm{U}}$ & MD$_{\mathrm{U}}$ & FG$_{\mathrm{U}}$ & NC$_{I-2}$ & MD$_{I-2}$ & FG$_{I-2}$ & NC$_{\mathrm{S}}$ & MD$_{\mathrm{S}}$ & FG$_{\mathrm{S}}$ & NC$_{\mathrm{U}}$ & MD$_{\mathrm{U}}$ & FG$_{\mathrm{U}}$ & Bootstrap \\
\midrule
\multicolumn{22}{l}{$(j,d)=(2,1)$} \\
\quad Unadjusted & 0.531 & 2.8 & 3.4 & 4.5 & 3.8 & 3.5 & 4.5 & 3.9 & 4.8 & 6.6 & 5.2 & 3.4 & 4.5 & 3.8 & 3.5 & 4.5 & 3.9 & 4.8 & 6.6 & 5.2 & 2.8 (2.4) \\
\quad ANCOVA1 & 0.000 & 95.2 & 94.5 & 96.2 & 95.0 & 94.5 & 96.2 & 95.0 & 96.0 & 97.0 & 96.4 & 94.5 & 96.2 & 95.0 & 94.5 & 96.2 & 95.0 & 96.0 & 97.0 & 96.4 & 93.4 (91.8) \\
\quad Overall-mean & 0.001 & 95.0 & 94.3 & 95.9 & 94.7 & 94.5 & 95.9 & 94.7 & 95.8 & 97.1 & 96.5 & 94.4 & 96.0 & 94.7 & 94.4 & 96.0 & 94.7 & 95.8 & 97.0 & 96.3 & 93.8 (91.8) \\
\quad g-formula & 0.000 & 95.2 & 94.3 & 96.2 & 94.8 & 94.3 & 96.2 & 94.8 & 96.0 & 97.0 & 96.6 & 94.5 & 96.2 & 94.8 & 94.5 & 96.2 & 94.8 & 96.0 & 97.0 & 96.5 & 93.3 (91.9) \\
\addlinespace
\multicolumn{22}{l}{$(j,d)=(3,1)$} \\
\quad Unadjusted & 0.531 & 2.8 & 3.4 & 4.5 & 3.8 & 3.5 & 4.5 & 3.9 & 4.8 & 6.6 & 5.2 & 3.4 & 4.5 & 3.8 & 3.5 & 4.5 & 3.9 & 4.8 & 6.6 & 5.2 & 2.8 (2.4) \\
\quad ANCOVA1 & 0.000 & 95.2 & 94.5 & 96.2 & 95.0 & 94.5 & 96.2 & 95.0 & 96.0 & 97.0 & 96.4 & 94.5 & 96.2 & 95.0 & 94.5 & 96.2 & 95.0 & 96.0 & 97.0 & 96.4 & 93.4 (91.8) \\
\quad Overall-mean & 0.001 & 95.0 & 94.3 & 95.9 & 94.7 & 94.5 & 95.9 & 94.7 & 95.8 & 97.1 & 96.5 & 94.4 & 96.0 & 94.7 & 94.4 & 96.0 & 94.7 & 95.8 & 97.0 & 96.3 & 93.8 (91.8) \\
\quad g-formula & 0.000 & 95.0 & 94.3 & 96.0 & 94.8 & 94.3 & 96.0 & 94.8 & 96.0 & 97.0 & 96.5 & 94.5 & 96.0 & 94.8 & 94.5 & 96.0 & 94.8 & 96.0 & 96.8 & 96.5 & 93.8 (92.0) \\
\addlinespace
\multicolumn{22}{l}{$(j,d)=(4,1)$} \\
\quad Unadjusted & 0.531 & 2.8 & 3.4 & 4.5 & 3.8 & 3.5 & 4.5 & 3.9 & 4.8 & 6.6 & 5.2 & 3.4 & 4.5 & 3.8 & 3.5 & 4.5 & 3.9 & 4.8 & 6.6 & 5.2 & 2.8 (2.4) \\
\quad ANCOVA1 & 0.000 & 95.2 & 94.5 & 96.2 & 95.0 & 94.5 & 96.2 & 95.0 & 96.0 & 97.0 & 96.4 & 94.5 & 96.2 & 95.0 & 94.5 & 96.2 & 95.0 & 96.0 & 97.0 & 96.4 & 93.4 (91.8) \\
\quad Overall-mean & 0.001 & 95.0 & 94.3 & 95.9 & 94.7 & 94.5 & 95.9 & 94.7 & 95.8 & 97.1 & 96.5 & 94.4 & 96.0 & 94.7 & 94.4 & 96.0 & 94.7 & 95.8 & 97.0 & 96.3 & 93.8 (91.8) \\
\quad g-formula & 0.001 & 95.2 & 94.5 & 96.1 & 95.0 & 94.5 & 96.1 & 95.0 & 96.1 & 97.0 & 96.5 & 94.5 & 96.2 & 95.2 & 94.6 & 96.2 & 95.2 & 96.2 & 96.8 & 96.5 & 93.8 (92.1) \\
\addlinespace
\multicolumn{22}{l}{$(j,d)=(3,2)$} \\
\quad Unadjusted & 0.521 & 18.8 & 18.7 & 22.9 & 20.8 & 19.0 & 23.3 & 21.4 & 23.8 & 29.4 & 26.6 & 18.7 & 22.9 & 20.8 & 19.0 & 23.3 & 21.4 & 23.8 & 29.4 & 26.6 & 18.6 (16.2) \\
\quad ANCOVA1 & -0.001 & 94.8 & 93.6 & 95.3 & 94.7 & 93.8 & 95.5 & 94.7 & 95.3 & 96.7 & 96.3 & 93.6 & 95.3 & 94.7 & 93.8 & 95.5 & 94.7 & 95.3 & 96.7 & 96.3 & 92.9 (91.5) \\
\quad Overall-mean & -0.001 & 95.0 & 94.0 & 95.5 & 94.6 & 94.0 & 95.5 & 94.8 & 95.3 & 96.7 & 96.1 & 94.0 & 95.5 & 94.6 & 94.0 & 95.5 & 94.7 & 95.3 & 96.7 & 96.2 & 93.2 (91.7) \\
\quad g-formula & -0.001 & 94.8 & 94.0 & 95.3 & 95.0 & 94.1 & 95.5 & 95.0 & 95.2 & 96.8 & 96.3 & 94.1 & 95.5 & 94.9 & 94.1 & 95.5 & 95.0 & 95.5 & 96.9 & 96.0 & 93.4 (91.5) \\
\addlinespace
\multicolumn{22}{l}{$(j,d)=(4,2)$} \\
\quad Unadjusted & 0.521 & 18.8 & 18.7 & 22.9 & 20.8 & 19.0 & 23.3 & 21.4 & 23.8 & 29.4 & 26.6 & 18.7 & 22.9 & 20.8 & 19.0 & 23.3 & 21.4 & 23.8 & 29.4 & 26.6 & 18.6 (16.2) \\
\quad ANCOVA1 & -0.001 & 94.8 & 93.6 & 95.3 & 94.7 & 93.8 & 95.5 & 94.7 & 95.3 & 96.7 & 96.3 & 93.6 & 95.3 & 94.7 & 93.8 & 95.5 & 94.7 & 95.3 & 96.7 & 96.3 & 92.9 (91.5) \\
\quad Overall-mean & -0.001 & 95.0 & 94.0 & 95.5 & 94.6 & 94.0 & 95.5 & 94.8 & 95.3 & 96.7 & 96.1 & 94.0 & 95.5 & 94.6 & 94.0 & 95.5 & 94.7 & 95.3 & 96.7 & 96.2 & 93.2 (91.7) \\
\quad g-formula & -0.001 & 94.8 & 93.7 & 95.5 & 94.6 & 93.8 & 95.5 & 94.7 & 95.5 & 97.0 & 96.2 & 93.8 & 95.5 & 94.8 & 93.9 & 95.6 & 94.9 & 95.5 & 97.0 & 96.2 & 93.3 (91.5) \\
\addlinespace
\multicolumn{22}{l}{$(j,d)=(4,3)$} \\
\quad Unadjusted & 0.518 & 41.7 & 40.4 & 45.3 & 43.8 & 41.1 & 45.9 & 44.8 & 47.1 & 53.5 & 52.0 & 40.4 & 45.3 & 43.8 & 41.1 & 45.9 & 44.8 & 47.1 & 53.5 & 52.0 & 39.5 (36.1) \\
\quad ANCOVA1 & 0.001 & 94.2 & 93.2 & 95.0 & 94.5 & 93.7 & 95.5 & 94.7 & 95.3 & 96.8 & 96.5 & 93.2 & 95.0 & 94.5 & 93.7 & 95.5 & 94.7 & 95.3 & 96.8 & 96.5 & 93.1 (91.2) \\
\quad Overall-mean & 0.001 & 94.0 & 93.4 & 95.0 & 94.2 & 93.7 & 95.2 & 94.5 & 95.2 & 96.8 & 96.3 & 93.5 & 95.0 & 94.3 & 93.7 & 95.2 & 94.6 & 95.2 & 96.8 & 96.3 & 93.2 (91.2) \\
\quad g-formula & 0.001 & 94.2 & 93.1 & 95.1 & 94.4 & 93.5 & 95.1 & 94.7 & 95.3 & 96.7 & 96.2 & 93.0 & 95.2 & 94.4 & 93.3 & 95.3 & 94.7 & 95.3 & 96.8 & 96.3 & 92.9 (90.9) \\
\bottomrule
\end{tabular}}
\end{table}

\begin{table}[htbp]
\centering
\caption{Bias and empirical coverage (\%) at the nominal 95\% level for Scenario C under the nested exchangeable working correlation structure, based on $2{,}000$ replications with $I=32$ clusters. Model-robust variances account for uncertainty in $\overline{\bfX}_{0j}$ and are uncorrected (NC) or adjusted using the Mancl--DeRouen (MD) or Fay--Graubard (FG) correction. S and U denote smoothed and unsmoothed degrees of freedom, respectively. Numbers in $(\cdot)$ denote the empirical coverage of percentile intervals based on $500$ bootstrap resamples.}\label{tab:sim_c_nested}
\resizebox{\textwidth}{!}{
\begin{tabular}{lccccccccccccccccccccc}
\toprule
 &  & \multicolumn{20}{c}{Coverage (\%)} \\
\cmidrule(lr){3-22}
 &  &  & \multicolumn{9}{c}{Fixed standardization mean} & \multicolumn{9}{c}{Model-robust} &  \\
\cmidrule(lr){4-12}\cmidrule(lr){13-21}
Method & Bias & Model-based & NC$_{I-2}$ & MD$_{I-2}$ & FG$_{I-2}$ & NC$_{\mathrm{S}}$ & MD$_{\mathrm{S}}$ & FG$_{\mathrm{S}}$ & NC$_{\mathrm{U}}$ & MD$_{\mathrm{U}}$ & FG$_{\mathrm{U}}$ & NC$_{I-2}$ & MD$_{I-2}$ & FG$_{I-2}$ & NC$_{\mathrm{S}}$ & MD$_{\mathrm{S}}$ & FG$_{\mathrm{S}}$ & NC$_{\mathrm{U}}$ & MD$_{\mathrm{U}}$ & FG$_{\mathrm{U}}$ & Bootstrap \\
\midrule
\multicolumn{22}{l}{$(j,d)=(2,1)$} \\
\quad Unadjusted & 0.807 & 0.8 & 0.5 & 0.5 & 0.5 & 0.5 & 0.5 & 0.5 & 0.5 & 0.6 & 1.8 & 0.5 & 0.5 & 0.5 & 0.5 & 0.5 & 0.5 & 0.5 & 0.6 & 1.8 & 0.3 (0.3) \\
\quad ANCOVA1 & -0.067 & 90.8 & 90.2 & 92.4 & 91.2 & 90.2 & 92.4 & 91.2 & 92.8 & 95.1 & 93.7 & 90.2 & 92.4 & 91.2 & 90.2 & 92.4 & 91.2 & 92.8 & 95.1 & 93.7 & 89.2 (86.7) \\
\quad Overall-mean & 0.260 & 16.4 & 16.1 & 18.6 & 16.9 & 16.1 & 18.6 & 16.9 & 18.8 & 21.9 & 19.8 & 34.0 & 37.9 & 36.0 & 34.1 & 37.9 & 36.0 & 40.0 & 44.5 & 41.8 & 31.5 (28.9) \\
\quad g-formula & -0.002 & 72.5 & 71.2 & 74.3 & 72.3 & 71.2 & 74.4 & 72.3 & 74.2 & 77.8 & 75.7 & 93.3 & 95.0 & 93.9 & 93.3 & 95.0 & 94.0 & 96.0 & 96.8 & 96.3 & 92.0 (90.2) \\
\addlinespace
\multicolumn{22}{l}{$(j,d)=(3,1)$} \\
\quad Unadjusted & 0.808 & 0.8 & 0.5 & 0.5 & 0.5 & 0.5 & 0.5 & 0.5 & 0.5 & 0.6 & 1.8 & 0.5 & 0.5 & 0.5 & 0.5 & 0.5 & 0.5 & 0.5 & 0.6 & 1.8 & 0.3 (0.3) \\
\quad ANCOVA1 & -0.066 & 90.8 & 90.3 & 92.5 & 91.2 & 90.3 & 92.5 & 91.2 & 92.8 & 95.2 & 93.8 & 90.3 & 92.5 & 91.2 & 90.3 & 92.5 & 91.2 & 92.8 & 95.2 & 93.8 & 89.2 (86.9) \\
\quad Overall-mean & 0.261 & 16.2 & 15.7 & 18.4 & 16.5 & 15.7 & 18.4 & 16.5 & 18.4 & 21.7 & 19.4 & 33.8 & 37.5 & 35.2 & 33.8 & 37.5 & 35.3 & 39.6 & 44.2 & 41.0 & 31.2 (28.6) \\
\quad g-formula & -0.000 & 65.1 & 64.0 & 67.9 & 65.5 & 64.2 & 68.0 & 65.7 & 67.8 & 71.4 & 69.2 & 93.0 & 94.2 & 93.8 & 93.3 & 94.5 & 94.0 & 95.2 & 96.0 & 95.7 & 92.0 (90.4) \\
\addlinespace
\multicolumn{22}{l}{$(j,d)=(4,1)$} \\
\quad Unadjusted & 0.810 & 0.7 & 0.4 & 0.5 & 0.5 & 0.4 & 0.5 & 0.5 & 0.5 & 0.6 & 1.7 & 0.4 & 0.5 & 0.5 & 0.4 & 0.5 & 0.5 & 0.5 & 0.6 & 1.7 & 0.3 (0.3) \\
\quad ANCOVA1 & -0.064 & 91.0 & 90.3 & 92.7 & 91.5 & 90.3 & 92.8 & 91.5 & 92.8 & 95.2 & 93.8 & 90.3 & 92.7 & 91.5 & 90.3 & 92.8 & 91.5 & 92.8 & 95.2 & 93.8 & 89.3 (87.3) \\
\quad Overall-mean & 0.263 & 15.8 & 15.5 & 18.0 & 16.1 & 15.5 & 18.1 & 16.1 & 18.1 & 21.2 & 18.9 & 33.3 & 36.9 & 34.7 & 33.4 & 37.0 & 34.7 & 39.2 & 43.6 & 40.6 & 30.6 (28.2) \\
\quad g-formula & -0.002 & 54.1 & 52.6 & 55.9 & 54.1 & 52.6 & 55.9 & 54.1 & 55.9 & 58.7 & 57.4 & 89.8 & 93.2 & 91.8 & 91.2 & 94.6 & 93.0 & 94.8 & 97.2 & 96.2 & 89.7 (88.0) \\
\addlinespace
\multicolumn{22}{l}{$(j,d)=(3,2)$} \\
\quad Unadjusted & 0.947 & 7.0 & 4.9 & 7.3 & 9.3 & 5.2 & 7.6 & 9.6 & 8.1 & 10.8 & 15.7 & 4.9 & 7.3 & 9.3 & 5.2 & 7.6 & 9.6 & 8.1 & 10.8 & 15.7 & 4.5 (3.6) \\
\quad ANCOVA1 & 0.080 & 90.7 & 90.6 & 92.5 & 92.0 & 90.7 & 92.5 & 92.2 & 92.5 & 93.9 & 93.5 & 90.6 & 92.5 & 92.0 & 90.7 & 92.5 & 92.2 & 92.5 & 93.9 & 93.5 & 90.0 (88.6) \\
\quad Overall-mean & 0.395 & 9.8 & 9.0 & 10.7 & 9.8 & 9.1 & 11.1 & 9.9 & 11.0 & 13.4 & 12.2 & 26.1 & 30.1 & 28.0 & 26.4 & 30.6 & 28.5 & 33.0 & 37.2 & 35.1 & 24.0 (21.9) \\
\quad g-formula & 0.002 & 61.0 & 59.5 & 63.0 & 60.9 & 59.7 & 63.2 & 61.1 & 63.2 & 66.6 & 65.0 & 92.7 & 93.9 & 93.3 & 93.0 & 94.2 & 93.7 & 95.0 & 96.5 & 96.0 & 91.8 (90.5) \\
\addlinespace
\multicolumn{22}{l}{$(j,d)=(4,2)$} \\
\quad Unadjusted & 0.949 & 6.8 & 4.8 & 7.0 & 9.2 & 5.0 & 7.5 & 9.6 & 8.0 & 10.7 & 15.4 & 4.8 & 7.0 & 9.2 & 5.0 & 7.5 & 9.6 & 8.0 & 10.7 & 15.4 & 4.4 (3.5) \\
\quad ANCOVA1 & 0.082 & 90.5 & 90.5 & 92.3 & 92.0 & 90.5 & 92.4 & 92.0 & 92.5 & 93.8 & 93.3 & 90.5 & 92.3 & 92.0 & 90.5 & 92.4 & 92.0 & 92.5 & 93.8 & 93.3 & 90.0 (88.2) \\
\quad Overall-mean & 0.397 & 9.7 & 8.8 & 10.4 & 9.5 & 9.0 & 10.6 & 9.7 & 10.8 & 13.2 & 12.1 & 26.0 & 29.8 & 27.3 & 26.1 & 30.1 & 27.8 & 32.5 & 37.0 & 34.9 & 23.4 (21.6) \\
\quad g-formula & 0.000 & 48.4 & 47.5 & 51.1 & 49.5 & 47.8 & 51.5 & 49.6 & 51.5 & 54.3 & 52.8 & 89.3 & 93.2 & 91.7 & 91.5 & 94.7 & 93.5 & 95.0 & 97.3 & 96.2 & 89.7 (88.1) \\
\addlinespace
\multicolumn{22}{l}{$(j,d)=(4,3)$} \\
\quad Unadjusted & 1.062 & 19.4 & 22.8 & 27.6 & 32.5 & 23.4 & 28.6 & 33.2 & 30.4 & 36.1 & 45.1 & 22.8 & 27.6 & 32.5 & 23.4 & 28.6 & 33.2 & 30.4 & 36.1 & 45.1 & 21.4 (19.1) \\
\quad ANCOVA1 & 0.212 & 80.1 & 81.5 & 85.5 & 85.0 & 82.0 & 85.9 & 85.7 & 85.8 & 89.4 & 89.5 & 81.5 & 85.5 & 85.0 & 82.0 & 85.9 & 85.7 & 85.8 & 89.4 & 89.5 & 81.7 (79.8) \\
\quad Overall-mean & 0.526 & 8.6 & 8.4 & 10.4 & 9.6 & 8.6 & 10.7 & 9.8 & 10.4 & 12.6 & 11.8 & 26.1 & 29.1 & 28.1 & 26.5 & 29.9 & 28.4 & 32.0 & 36.5 & 34.8 & 24.4 (22.2) \\
\quad g-formula & -0.003 & 48.1 & 47.7 & 50.6 & 49.5 & 48.0 & 51.0 & 49.9 & 50.6 & 54.4 & 53.0 & 89.5 & 93.0 & 91.0 & 91.1 & 94.8 & 93.4 & 95.1 & 97.5 & 96.6 & 89.5 (88.2) \\
\bottomrule
\end{tabular}}
\end{table}

\begin{table}[t]
    \centering
    \caption{Exposure duration $d$ and patient recruitment in the TSOS trial. Numbers in $(\cdot)$ denote patient counts for each sequence and period.}
    \setlength{\tabcolsep}{5pt}
    \renewcommand{\arraystretch}{1.1}
    \begin{tabular}{@{}cc*{5}{c}c@{}}
        \toprule
        & & \multicolumn{5}{c}{Recruitment period} & \\
        \cmidrule(lr){3-7}
        Sequence & No.\ of centers & 1 & 2 & 3 & 4 & 5 & Total patients \\
        \midrule
        1 & 6 & 0 (29) & 1 (31) & 2 (23) & 3 (31) & 4 (17) & 131 \\
        2 & 6 & 0 (35) & 0 (33) & 1 (24) & 2 (27) & 3 (25) & 144 \\
        3 & 7 & 0 (42) & 0 (39) & 0 (33) & 1 (33) & 2 (31) & 178 \\
        4 & 6 & 0 (37) & 0 (26) & 0 (38) & 0 (58) & 1 (23) & 182 \\
        \midrule
        Total & 25 & 143 & 129 & 118 & 149 & 96 & 635 \\
        \bottomrule
    \end{tabular}
\end{table}

\begin{table}[htbp]
\centering
\caption{Empirical coverage (\%) at the nominal 95\% level for Scenario C under the simple exchangeable working correlation structure, with 20\% expected missingness for the outcome $Y_{ijk}$ under MAR. Results are based on all $2{,}000$ replications with $I=32$ clusters and $50$ imputations per replication. Model-robust variances account for uncertainty in $\overline{\bfX}_{0j}$ and are uncorrected (NC) or adjusted using the Mancl--DeRouen (MD) or Fay--Graubard (FG) correction. S and U denote the smoothed and unsmoothed degrees of freedom, respectively, averaged across imputations. All intervals use the Barnard--Rubin small-sample adjustment (see Section~\ref{sec:supp_sim_mi} for more details).}\label{tab:mi_c_outcome_simple_exch}
\setlength{\tabcolsep}{2pt}
\resizebox{\textwidth}{!}{%
\begin{tabular}{@{}l*{19}{c}@{}}
\toprule
 & \multicolumn{19}{c}{Coverage (\%)} \\
\cmidrule(lr){2-20}
 &  & \multicolumn{9}{c}{Fixed standardization mean} & \multicolumn{9}{c}{Model-robust} \\
\cmidrule(lr){3-11}\cmidrule(lr){12-20}
Method & Model-based & NC$_{I-2}$ & MD$_{I-2}$ & FG$_{I-2}$ & NC$_{\mathrm{S}}$ & MD$_{\mathrm{S}}$ & FG$_{\mathrm{S}}$ & NC$_{\mathrm{U}}$ & MD$_{\mathrm{U}}$ & FG$_{\mathrm{U}}$ & NC$_{I-2}$ & MD$_{I-2}$ & FG$_{I-2}$ & NC$_{\mathrm{S}}$ & MD$_{\mathrm{S}}$ & FG$_{\mathrm{S}}$ & NC$_{\mathrm{U}}$ & MD$_{\mathrm{U}}$ & FG$_{\mathrm{U}}$ \\
\midrule
\multicolumn{20}{l}{$(j,d)=(2,1)$} \\
\quad Unadjusted & 0.7 & 0.7 & 0.8 & 1.5 & 0.7 & 0.9 & 1.6 & 0.9 & 1.6 & 7.0 & 0.7 & 0.8 & 1.5 & 0.7 & 0.9 & 1.6 & 0.9 & 1.6 & 7.0 \\
\quad ANCOVA1 & 62.6 & 90.3 & 92.3 & 93.9 & 90.4 & 92.5 & 93.9 & 93.4 & 95.0 & 96.7 & 90.3 & 92.3 & 93.9 & 90.4 & 92.5 & 93.9 & 93.4 & 95.0 & 96.7 \\
\quad Overall-mean & 7.4 & 18.6 & 22.6 & 19.8 & 18.8 & 22.6 & 20.0 & 24.1 & 28.2 & 25.2 & 36.9 & 41.2 & 38.5 & 37.3 & 41.6 & 38.9 & 45.2 & 50.8 & 47.8 \\
\quad g-formula & 54.7 & 74.2 & 78.6 & 75.9 & 74.7 & 78.8 & 76.3 & 79.8 & 83.7 & 81.3 & 94.0 & 95.4 & 94.5 & 94.2 & 95.5 & 94.8 & 96.7 & 97.7 & 97.0 \\
\addlinespace
\multicolumn{20}{l}{$(j,d)=(3,1)$} \\
\quad Unadjusted & 0.6 & 0.6 & 0.8 & 1.5 & 0.7 & 0.9 & 1.5 & 0.9 & 1.6 & 6.9 & 0.6 & 0.8 & 1.5 & 0.7 & 0.9 & 1.5 & 0.9 & 1.6 & 6.9 \\
\quad ANCOVA1 & 62.9 & 90.4 & 92.4 & 93.9 & 90.6 & 92.8 & 94.0 & 93.5 & 95.2 & 96.8 & 90.4 & 92.4 & 93.9 & 90.6 & 92.8 & 94.0 & 93.5 & 95.2 & 96.8 \\
\quad Overall-mean & 7.2 & 18.1 & 22.1 & 19.6 & 18.5 & 22.6 & 19.7 & 23.7 & 27.9 & 24.9 & 36.5 & 40.8 & 38.0 & 36.9 & 41.1 & 38.4 & 44.8 & 50.5 & 47.1 \\
\quad g-formula & 48.9 & 69.5 & 74.2 & 72.0 & 70.2 & 74.5 & 72.2 & 75.7 & 79.4 & 77.0 & 94.4 & 96.0 & 95.3 & 95.0 & 96.6 & 95.8 & 97.7 & 98.4 & 98.1 \\
\addlinespace
\multicolumn{20}{l}{$(j,d)=(4,1)$} \\
\quad Unadjusted & 0.6 & 0.6 & 0.8 & 1.5 & 0.7 & 0.8 & 1.5 & 0.9 & 1.6 & 6.8 & 0.6 & 0.8 & 1.5 & 0.7 & 0.8 & 1.5 & 0.9 & 1.6 & 6.8 \\
\quad ANCOVA1 & 63.0 & 90.6 & 92.5 & 94.0 & 90.7 & 92.8 & 94.0 & 93.5 & 95.3 & 96.8 & 90.6 & 92.5 & 94.0 & 90.7 & 92.8 & 94.0 & 93.5 & 95.3 & 96.8 \\
\quad Overall-mean & 7.2 & 17.8 & 21.6 & 19.1 & 17.9 & 22.1 & 19.4 & 23.4 & 27.6 & 24.6 & 35.7 & 39.9 & 37.6 & 36.4 & 40.6 & 37.9 & 44.5 & 49.7 & 46.7 \\
\quad g-formula & 37.7 & 56.5 & 60.0 & 57.2 & 56.9 & 60.5 & 57.5 & 61.8 & 65.3 & 63.3 & 91.1 & 94.5 & 92.8 & 94.2 & 96.9 & 95.6 & 97.3 & 98.8 & 97.7 \\
\addlinespace
\multicolumn{20}{l}{$(j,d)=(3,2)$} \\
\quad Unadjusted & 5.3 & 5.8 & 7.4 & 11.2 & 5.9 & 7.6 & 11.5 & 9.8 & 13.1 & 27.9 & 5.8 & 7.4 & 11.2 & 5.9 & 7.6 & 11.5 & 9.8 & 13.1 & 27.9 \\
\quad ANCOVA1 & 63.7 & 92.5 & 94.1 & 95.8 & 92.8 & 94.2 & 96.0 & 94.7 & 96.4 & 98.0 & 92.5 & 94.1 & 95.8 & 92.8 & 94.2 & 96.0 & 94.7 & 96.4 & 98.0 \\
\quad Overall-mean & 5.1 & 12.2 & 14.9 & 13.9 & 12.5 & 15.2 & 14.2 & 16.5 & 20.2 & 18.8 & 29.8 & 33.5 & 31.7 & 30.3 & 34.1 & 32.2 & 37.8 & 43.7 & 42.0 \\
\quad g-formula & 47.2 & 66.2 & 69.8 & 68.1 & 67.2 & 70.3 & 68.6 & 71.2 & 75.4 & 74.5 & 93.6 & 95.2 & 94.3 & 94.0 & 95.9 & 95.2 & 97.1 & 98.5 & 97.8 \\
\addlinespace
\multicolumn{20}{l}{$(j,d)=(4,2)$} \\
\quad Unadjusted & 5.3 & 5.7 & 7.3 & 10.9 & 5.8 & 7.5 & 11.3 & 9.7 & 12.8 & 27.8 & 5.7 & 7.3 & 10.9 & 5.8 & 7.5 & 11.3 & 9.7 & 12.8 & 27.8 \\
\quad ANCOVA1 & 63.3 & 92.5 & 94.0 & 95.6 & 92.6 & 94.2 & 96.0 & 94.6 & 96.2 & 98.0 & 92.5 & 94.0 & 95.6 & 92.6 & 94.2 & 96.0 & 94.6 & 96.2 & 98.0 \\
\quad Overall-mean & 5.0 & 12.2 & 14.6 & 13.7 & 12.3 & 14.9 & 13.9 & 16.4 & 19.8 & 18.2 & 29.3 & 32.9 & 31.2 & 29.9 & 33.7 & 31.9 & 37.4 & 43.4 & 41.3 \\
\quad g-formula & 35.6 & 51.6 & 55.2 & 53.0 & 52.2 & 56.0 & 53.9 & 57.3 & 60.7 & 59.5 & 91.0 & 94.2 & 92.6 & 94.3 & 96.6 & 95.6 & 97.2 & 98.5 & 97.7 \\
\addlinespace
\multicolumn{20}{l}{$(j,d)=(4,3)$} \\
\quad Unadjusted & 16.2 & 21.1 & 25.9 & 34.5 & 21.7 & 27.0 & 35.5 & 31.8 & 38.8 & 56.2 & 21.1 & 25.9 & 34.5 & 21.7 & 27.0 & 35.5 & 31.8 & 38.8 & 56.2 \\
\quad ANCOVA1 & 49.4 & 84.8 & 87.8 & 91.8 & 85.3 & 88.6 & 92.7 & 90.5 & 92.8 & 96.5 & 84.8 & 87.8 & 91.8 & 85.3 & 88.6 & 92.7 & 90.5 & 92.8 & 96.5 \\
\quad Overall-mean & 4.4 & 11.8 & 13.9 & 14.0 & 11.9 & 14.2 & 14.5 & 16.2 & 20.8 & 21.1 & 29.2 & 33.8 & 32.8 & 30.0 & 34.4 & 33.6 & 38.5 & 44.0 & 43.0 \\
\quad g-formula & 35.4 & 49.6 & 53.8 & 53.9 & 50.4 & 54.9 & 54.8 & 55.9 & 60.7 & 61.1 & 90.3 & 94.2 & 92.4 & 94.3 & 96.7 & 95.7 & 97.7 & 98.8 & 98.0 \\
\bottomrule
\end{tabular}}
\end{table}

\begin{table}[htbp]
\centering
\caption{Empirical coverage (\%) at the nominal 95\% level for Scenario C under the nested exchangeable working correlation structure, with 20\% expected missingness for the outcome $Y_{ijk}$ under MAR. Results are based on all $2{,}000$ replications with $I=32$ clusters and $50$ imputations per replication. Model-robust variances account for uncertainty in $\overline{\bfX}_{0j}$ and are uncorrected (NC) or adjusted using the Mancl--DeRouen (MD) or Fay--Graubard (FG) correction. S and U denote the smoothed and unsmoothed degrees of freedom, respectively, averaged across imputations. All intervals use the Barnard--Rubin small-sample adjustment (see Section~\ref{sec:supp_sim_mi} for more details).}\label{tab:mi_c_outcome_nested_exch}
\setlength{\tabcolsep}{2pt}
\resizebox{\textwidth}{!}{%
\begin{tabular}{@{}l*{19}{c}@{}}
\toprule
 & \multicolumn{19}{c}{Coverage (\%)} \\
\cmidrule(lr){2-20}
 &  & \multicolumn{9}{c}{Fixed standardization mean} & \multicolumn{9}{c}{Model-robust} \\
\cmidrule(lr){3-11}\cmidrule(lr){12-20}
Method & Model-based & NC$_{I-2}$ & MD$_{I-2}$ & FG$_{I-2}$ & NC$_{\mathrm{S}}$ & MD$_{\mathrm{S}}$ & FG$_{\mathrm{S}}$ & NC$_{\mathrm{U}}$ & MD$_{\mathrm{U}}$ & FG$_{\mathrm{U}}$ & NC$_{I-2}$ & MD$_{I-2}$ & FG$_{I-2}$ & NC$_{\mathrm{S}}$ & MD$_{\mathrm{S}}$ & FG$_{\mathrm{S}}$ & NC$_{\mathrm{U}}$ & MD$_{\mathrm{U}}$ & FG$_{\mathrm{U}}$ \\
\midrule
\multicolumn{20}{l}{$(j,d)=(2,1)$} \\
\quad Unadjusted & 1.0 & 0.5 & 0.5 & 1.0 & 0.5 & 0.7 & 1.0 & 0.7 & 1.2 & 3.6 & 0.5 & 0.5 & 1.0 & 0.5 & 0.7 & 1.0 & 0.7 & 1.2 & 3.6 \\
\quad ANCOVA1 & 91.5 & 91.1 & 93.0 & 92.2 & 91.1 & 93.1 & 92.2 & 94.5 & 96.0 & 95.1 & 91.1 & 93.0 & 92.2 & 91.1 & 93.1 & 92.2 & 94.5 & 96.0 & 95.1 \\
\quad Overall-mean & 15.3 & 16.0 & 19.2 & 17.2 & 16.0 & 19.2 & 17.2 & 20.7 & 23.2 & 21.7 & 34.7 & 38.4 & 36.2 & 34.7 & 38.5 & 36.2 & 42.4 & 48.6 & 45.1 \\
\quad g-formula & 74.1 & 73.0 & 76.6 & 74.6 & 73.1 & 76.7 & 74.6 & 77.3 & 80.2 & 78.4 & 94.4 & 95.2 & 94.7 & 94.4 & 95.3 & 94.7 & 96.2 & 97.4 & 96.9 \\
\addlinespace
\multicolumn{20}{l}{$(j,d)=(3,1)$} \\
\quad Unadjusted & 1.0 & 0.5 & 0.5 & 1.0 & 0.5 & 0.6 & 1.0 & 0.7 & 1.2 & 3.6 & 0.5 & 0.5 & 1.0 & 0.5 & 0.6 & 1.0 & 0.7 & 1.2 & 3.6 \\
\quad ANCOVA1 & 91.5 & 91.1 & 93.2 & 92.2 & 91.1 & 93.2 & 92.2 & 94.5 & 96.0 & 95.2 & 91.1 & 93.2 & 92.2 & 91.1 & 93.2 & 92.2 & 94.5 & 96.0 & 95.2 \\
\quad Overall-mean & 15.2 & 15.7 & 18.6 & 16.9 & 15.7 & 18.7 & 17.0 & 20.3 & 22.9 & 21.3 & 34.4 & 38.0 & 35.9 & 34.5 & 38.0 & 35.9 & 42.1 & 48.2 & 44.8 \\
\quad g-formula & 68.6 & 68.0 & 71.6 & 69.2 & 68.0 & 71.6 & 69.2 & 72.9 & 76.5 & 74.1 & 94.5 & 95.9 & 95.2 & 94.8 & 96.3 & 95.3 & 97.5 & 98.4 & 97.8 \\
\addlinespace
\multicolumn{20}{l}{$(j,d)=(4,1)$} \\
\quad Unadjusted & 0.9 & 0.4 & 0.5 & 0.9 & 0.5 & 0.5 & 0.9 & 0.7 & 1.2 & 3.6 & 0.4 & 0.5 & 0.9 & 0.5 & 0.5 & 0.9 & 0.7 & 1.2 & 3.6 \\
\quad ANCOVA1 & 91.6 & 91.2 & 93.2 & 92.3 & 91.2 & 93.2 & 92.3 & 94.5 & 96.0 & 95.2 & 91.2 & 93.2 & 92.3 & 91.2 & 93.2 & 92.3 & 94.5 & 96.0 & 95.2 \\
\quad Overall-mean & 14.8 & 15.3 & 18.4 & 16.4 & 15.3 & 18.4 & 16.4 & 19.7 & 22.5 & 21.1 & 33.9 & 37.5 & 35.4 & 33.9 & 37.5 & 35.4 & 41.7 & 47.4 & 44.0 \\
\quad g-formula & 54.8 & 53.9 & 57.6 & 55.5 & 53.9 & 57.6 & 55.5 & 59.1 & 62.3 & 60.2 & 91.5 & 94.3 & 92.6 & 92.8 & 95.8 & 94.5 & 97.0 & 98.6 & 97.9 \\
\addlinespace
\multicolumn{20}{l}{$(j,d)=(3,2)$} \\
\quad Unadjusted & 6.6 & 5.5 & 7.1 & 8.8 & 5.5 & 7.3 & 9.2 & 9.0 & 12.9 & 20.6 & 5.5 & 7.1 & 8.8 & 5.5 & 7.3 & 9.2 & 9.0 & 12.9 & 20.6 \\
\quad ANCOVA1 & 91.8 & 90.9 & 93.1 & 92.5 & 91.1 & 93.2 & 92.7 & 94.0 & 95.9 & 95.4 & 90.9 & 93.1 & 92.5 & 91.1 & 93.2 & 92.7 & 94.0 & 95.9 & 95.4 \\
\quad Overall-mean & 10.1 & 10.0 & 11.8 & 11.1 & 10.0 & 12.0 & 11.2 & 13.5 & 15.8 & 14.7 & 27.5 & 31.2 & 29.2 & 27.9 & 31.6 & 29.3 & 35.9 & 40.1 & 38.1 \\
\quad g-formula & 63.8 & 62.7 & 66.1 & 64.2 & 62.9 & 66.3 & 64.4 & 68.0 & 72.1 & 70.2 & 93.8 & 95.0 & 94.5 & 94.0 & 95.4 & 94.7 & 97.2 & 98.1 & 97.6 \\
\addlinespace
\multicolumn{20}{l}{$(j,d)=(4,2)$} \\
\quad Unadjusted & 6.6 & 5.4 & 7.1 & 8.7 & 5.5 & 7.3 & 9.0 & 9.0 & 12.8 & 20.4 & 5.4 & 7.1 & 8.7 & 5.5 & 7.3 & 9.0 & 9.0 & 12.8 & 20.4 \\
\quad ANCOVA1 & 91.6 & 90.8 & 92.9 & 92.4 & 90.9 & 93.1 & 92.6 & 93.8 & 95.8 & 95.2 & 90.8 & 92.9 & 92.4 & 90.9 & 93.1 & 92.6 & 93.8 & 95.8 & 95.2 \\
\quad Overall-mean & 9.8 & 9.8 & 11.6 & 10.7 & 9.8 & 11.8 & 10.9 & 13.3 & 15.7 & 14.4 & 27.0 & 30.5 & 28.8 & 27.5 & 31.1 & 29.0 & 35.2 & 39.8 & 37.6 \\
\quad g-formula & 49.5 & 49.2 & 52.6 & 50.9 & 49.4 & 52.8 & 51.0 & 53.8 & 56.9 & 55.3 & 90.8 & 94.0 & 92.6 & 93.0 & 95.7 & 94.4 & 97.4 & 98.7 & 98.0 \\
\addlinespace
\multicolumn{20}{l}{$(j,d)=(4,3)$} \\
\quad Unadjusted & 19.2 & 21.6 & 26.6 & 31.2 & 22.4 & 27.4 & 32.6 & 32.8 & 40.1 & 49.8 & 21.6 & 26.6 & 31.2 & 22.4 & 27.4 & 32.6 & 32.8 & 40.1 & 49.8 \\
\quad ANCOVA1 & 79.9 & 81.4 & 84.9 & 84.5 & 82.0 & 85.4 & 85.2 & 86.2 & 90.0 & 90.1 & 81.4 & 84.9 & 84.5 & 82.0 & 85.4 & 85.2 & 86.2 & 90.0 & 90.1 \\
\quad Overall-mean & 8.3 & 8.6 & 10.2 & 9.4 & 8.8 & 10.7 & 9.7 & 12.2 & 15.8 & 14.4 & 26.1 & 31.0 & 29.0 & 27.2 & 31.6 & 29.9 & 35.6 & 40.2 & 38.2 \\
\quad g-formula & 48.4 & 47.4 & 50.6 & 49.2 & 47.8 & 51.4 & 49.8 & 52.8 & 56.5 & 55.1 & 90.3 & 93.8 & 92.0 & 92.7 & 96.4 & 94.7 & 97.8 & 98.8 & 98.4 \\
\bottomrule
\end{tabular}}
\end{table}

\begin{table}[htbp]
\centering
\caption{Empirical coverage (\%) at the nominal 95\% level for Scenario C under the simple exchangeable working correlation structure, with 20\% expected missingness for the baseline covariate $X_{ijk,3}$ under MAR. Results are based on all $2{,}000$ replications with $I=32$ clusters and $50$ imputations per replication. Model-robust variances account for uncertainty in $\overline{\bfX}_{0j}$ and are uncorrected (NC) or adjusted using the Mancl--DeRouen (MD) or Fay--Graubard (FG) correction. S and U denote the smoothed and unsmoothed degrees of freedom, respectively, averaged across imputations. All intervals use the Barnard--Rubin small-sample adjustment (see Section~\ref{sec:supp_sim_mi} for more details).}\label{tab:mi_c_covariate_simple_exch}
\setlength{\tabcolsep}{2pt}
\resizebox{\textwidth}{!}{%
\begin{tabular}{@{}l*{19}{c}@{}}
\toprule
 & \multicolumn{19}{c}{Coverage (\%)} \\
\cmidrule(lr){2-20}
 &  & \multicolumn{9}{c}{Fixed standardization mean} & \multicolumn{9}{c}{Model-robust} \\
\cmidrule(lr){3-11}\cmidrule(lr){12-20}
Method & Model-based & NC$_{I-2}$ & MD$_{I-2}$ & FG$_{I-2}$ & NC$_{\mathrm{S}}$ & MD$_{\mathrm{S}}$ & FG$_{\mathrm{S}}$ & NC$_{\mathrm{U}}$ & MD$_{\mathrm{U}}$ & FG$_{\mathrm{U}}$ & NC$_{I-2}$ & MD$_{I-2}$ & FG$_{I-2}$ & NC$_{\mathrm{S}}$ & MD$_{\mathrm{S}}$ & FG$_{\mathrm{S}}$ & NC$_{\mathrm{U}}$ & MD$_{\mathrm{U}}$ & FG$_{\mathrm{U}}$ \\
\midrule
\multicolumn{20}{l}{$(j,d)=(2,1)$} \\
\quad Unadjusted & 0.6 & 0.7 & 0.9 & 1.6 & 0.7 & 0.9 & 1.6 & 0.9 & 1.6 & 6.9 & 0.7 & 0.9 & 1.6 & 0.7 & 0.9 & 1.6 & 0.9 & 1.6 & 6.9 \\
\quad ANCOVA1 & 64.6 & 91.5 & 93.2 & 94.2 & 91.5 & 93.3 & 94.7 & 94.7 & 96.0 & 96.9 & 91.5 & 93.2 & 94.2 & 91.5 & 93.3 & 94.7 & 94.7 & 96.0 & 96.9 \\
\quad Overall-mean & 7.1 & 17.9 & 21.7 & 19.4 & 18.3 & 22.0 & 19.7 & 23.6 & 28.4 & 24.8 & 35.5 & 39.8 & 37.0 & 35.9 & 40.5 & 37.6 & 44.0 & 49.7 & 46.8 \\
\quad g-formula & 54.4 & 76.1 & 79.5 & 77.5 & 76.4 & 79.7 & 77.9 & 81.2 & 84.5 & 82.2 & 94.1 & 95.3 & 94.8 & 94.4 & 95.5 & 95.2 & 96.7 & 97.7 & 96.9 \\
\addlinespace
\multicolumn{20}{l}{$(j,d)=(3,1)$} \\
\quad Unadjusted & 0.5 & 0.6 & 0.9 & 1.5 & 0.7 & 0.9 & 1.6 & 0.9 & 1.6 & 6.8 & 0.6 & 0.9 & 1.5 & 0.7 & 0.9 & 1.6 & 0.9 & 1.6 & 6.8 \\
\quad ANCOVA1 & 64.8 & 91.5 & 93.3 & 94.8 & 91.6 & 93.4 & 95.0 & 94.8 & 96.0 & 97.0 & 91.5 & 93.3 & 94.8 & 91.6 & 93.4 & 95.0 & 94.8 & 96.0 & 97.0 \\
\quad Overall-mean & 7.0 & 17.8 & 21.2 & 19.1 & 17.9 & 21.8 & 19.4 & 23.2 & 28.1 & 24.2 & 34.9 & 39.5 & 36.5 & 35.2 & 39.8 & 36.9 & 43.8 & 49.4 & 46.3 \\
\quad g-formula & 51.2 & 70.0 & 73.4 & 71.3 & 70.2 & 73.7 & 71.7 & 75.3 & 79.5 & 77.4 & 94.4 & 96.2 & 95.0 & 95.2 & 96.9 & 96.0 & 97.8 & 98.5 & 98.1 \\
\addlinespace
\multicolumn{20}{l}{$(j,d)=(4,1)$} \\
\quad Unadjusted & 0.5 & 0.5 & 0.9 & 1.5 & 0.7 & 0.9 & 1.6 & 0.9 & 1.6 & 6.6 & 0.5 & 0.9 & 1.5 & 0.7 & 0.9 & 1.6 & 0.9 & 1.6 & 6.6 \\
\quad ANCOVA1 & 65.0 & 91.6 & 93.3 & 95.0 & 91.8 & 93.7 & 95.0 & 94.9 & 96.0 & 97.2 & 91.6 & 93.3 & 95.0 & 91.8 & 93.7 & 95.0 & 94.9 & 96.0 & 97.2 \\
\quad Overall-mean & 6.9 & 17.6 & 21.1 & 18.8 & 17.8 & 21.2 & 19.1 & 22.8 & 27.7 & 23.8 & 34.8 & 38.9 & 36.1 & 34.9 & 39.5 & 36.4 & 43.5 & 48.9 & 45.9 \\
\quad g-formula & 39.1 & 57.9 & 61.4 & 59.2 & 58.0 & 61.7 & 59.5 & 63.1 & 67.5 & 65.1 & 91.3 & 94.5 & 93.2 & 94.4 & 97.0 & 95.7 & 97.5 & 98.9 & 98.0 \\
\addlinespace
\multicolumn{20}{l}{$(j,d)=(3,2)$} \\
\quad Unadjusted & 5.3 & 5.5 & 7.2 & 11.2 & 5.7 & 7.3 & 11.5 & 9.1 & 13.1 & 27.5 & 5.5 & 7.2 & 11.2 & 5.7 & 7.3 & 11.5 & 9.1 & 13.1 & 27.5 \\
\quad ANCOVA1 & 63.0 & 92.2 & 93.7 & 95.6 & 92.7 & 94.0 & 95.9 & 94.8 & 96.0 & 97.8 & 92.2 & 93.7 & 95.6 & 92.7 & 94.0 & 95.9 & 94.8 & 96.0 & 97.8 \\
\quad Overall-mean & 4.8 & 12.0 & 14.5 & 13.6 & 12.3 & 14.8 & 13.9 & 15.9 & 19.8 & 18.1 & 28.5 & 32.9 & 31.2 & 29.1 & 33.9 & 32.2 & 37.7 & 42.9 & 41.2 \\
\quad g-formula & 49.3 & 66.3 & 69.9 & 68.3 & 67.1 & 70.4 & 68.7 & 72.1 & 75.4 & 74.6 & 94.0 & 95.2 & 94.8 & 94.5 & 96.2 & 95.4 & 97.3 & 98.5 & 97.7 \\
\addlinespace
\multicolumn{20}{l}{$(j,d)=(4,2)$} \\
\quad Unadjusted & 5.2 & 5.5 & 7.0 & 11.0 & 5.5 & 7.3 & 11.3 & 9.0 & 13.0 & 27.4 & 5.5 & 7.0 & 11.0 & 5.5 & 7.3 & 11.3 & 9.0 & 13.0 & 27.4 \\
\quad ANCOVA1 & 62.6 & 92.0 & 93.7 & 95.5 & 92.4 & 94.0 & 95.8 & 94.8 & 95.9 & 97.8 & 92.0 & 93.7 & 95.5 & 92.4 & 94.0 & 95.8 & 94.8 & 95.9 & 97.8 \\
\quad Overall-mean & 4.7 & 11.7 & 14.3 & 13.2 & 12.2 & 14.6 & 13.7 & 15.5 & 19.4 & 17.8 & 28.1 & 32.4 & 30.8 & 28.6 & 33.1 & 31.6 & 37.2 & 42.4 & 40.5 \\
\quad g-formula & 38.5 & 52.9 & 55.9 & 54.4 & 53.3 & 56.8 & 54.9 & 58.4 & 61.8 & 60.9 & 90.7 & 94.0 & 92.6 & 94.2 & 96.9 & 95.5 & 97.7 & 98.9 & 98.1 \\
\addlinespace
\multicolumn{20}{l}{$(j,d)=(4,3)$} \\
\quad Unadjusted & 15.8 & 20.9 & 25.6 & 33.9 & 21.7 & 26.4 & 35.3 & 30.9 & 38.7 & 55.0 & 20.9 & 25.6 & 33.9 & 21.7 & 26.4 & 35.3 & 30.9 & 38.7 & 55.0 \\
\quad ANCOVA1 & 48.4 & 84.7 & 87.4 & 91.8 & 85.0 & 88.1 & 92.5 & 90.0 & 92.7 & 96.8 & 84.7 & 87.4 & 91.8 & 85.0 & 88.1 & 92.5 & 90.0 & 92.7 & 96.8 \\
\quad Overall-mean & 4.5 & 10.9 & 13.2 & 13.5 & 11.2 & 13.8 & 13.9 & 15.2 & 19.1 & 19.6 & 28.3 & 32.6 & 32.0 & 29.1 & 33.5 & 32.9 & 37.2 & 42.9 & 42.6 \\
\quad g-formula & 36.2 & 51.1 & 55.1 & 55.4 & 52.0 & 56.0 & 56.0 & 57.6 & 61.4 & 62.4 & 91.2 & 94.3 & 93.0 & 94.5 & 97.2 & 96.1 & 97.9 & 99.0 & 98.3 \\
\bottomrule
\end{tabular}}
\end{table}

\begin{table}[htbp]
\centering
\caption{Empirical coverage (\%) at the nominal 95\% level for Scenario C under the nested exchangeable working correlation structure, with 20\% expected missingness for the baseline covariate $X_{ijk,3}$ under MAR. Results are based on all $2{,}000$ replications with $I=32$ clusters and $50$ imputations per replication. Model-robust variances account for uncertainty in $\overline{\bfX}_{0j}$ and are uncorrected (NC) or adjusted using the Mancl--DeRouen (MD) or Fay--Graubard (FG) correction. S and U denote the smoothed and unsmoothed degrees of freedom, respectively, averaged across imputations. All intervals use the Barnard--Rubin small-sample adjustment (see Section~\ref{sec:supp_sim_mi} for more details).}\label{tab:mi_c_covariate_nested_exch}
\setlength{\tabcolsep}{2pt}
\resizebox{\textwidth}{!}{%
\begin{tabular}{@{}l*{19}{c}@{}}
\toprule
 & \multicolumn{19}{c}{Coverage (\%)} \\
\cmidrule(lr){2-20}
 &  & \multicolumn{9}{c}{Fixed standardization mean} & \multicolumn{9}{c}{Model-robust} \\
\cmidrule(lr){3-11}\cmidrule(lr){12-20}
Method & Model-based & NC$_{I-2}$ & MD$_{I-2}$ & FG$_{I-2}$ & NC$_{\mathrm{S}}$ & MD$_{\mathrm{S}}$ & FG$_{\mathrm{S}}$ & NC$_{\mathrm{U}}$ & MD$_{\mathrm{U}}$ & FG$_{\mathrm{U}}$ & NC$_{I-2}$ & MD$_{I-2}$ & FG$_{I-2}$ & NC$_{\mathrm{S}}$ & MD$_{\mathrm{S}}$ & FG$_{\mathrm{S}}$ & NC$_{\mathrm{U}}$ & MD$_{\mathrm{U}}$ & FG$_{\mathrm{U}}$ \\
\midrule
\multicolumn{20}{l}{$(j,d)=(2,1)$} \\
\quad Unadjusted & 0.9 & 0.2 & 0.7 & 1.0 & 0.2 & 0.7 & 1.0 & 0.8 & 1.1 & 3.3 & 0.2 & 0.7 & 1.0 & 0.2 & 0.7 & 1.0 & 0.8 & 1.1 & 3.3 \\
\quad ANCOVA1 & 92.0 & 91.6 & 93.5 & 92.8 & 91.6 & 93.5 & 92.9 & 94.9 & 96.3 & 95.8 & 91.6 & 93.5 & 92.8 & 91.6 & 93.5 & 92.9 & 94.9 & 96.3 & 95.8 \\
\quad Overall-mean & 15.5 & 16.3 & 18.7 & 17.2 & 16.3 & 18.8 & 17.2 & 19.7 & 23.2 & 21.4 & 33.8 & 38.5 & 36.0 & 33.8 & 38.6 & 36.0 & 42.5 & 46.7 & 44.5 \\
\quad g-formula & 74.4 & 73.2 & 76.7 & 74.5 & 73.2 & 76.8 & 74.5 & 78.3 & 81.2 & 79.5 & 94.4 & 95.4 & 94.8 & 94.5 & 95.5 & 94.9 & 96.7 & 97.5 & 97.2 \\
\addlinespace
\multicolumn{20}{l}{$(j,d)=(3,1)$} \\
\quad Unadjusted & 0.7 & 0.2 & 0.7 & 1.0 & 0.2 & 0.7 & 1.0 & 0.8 & 1.1 & 3.2 & 0.2 & 0.7 & 1.0 & 0.2 & 0.7 & 1.0 & 0.8 & 1.1 & 3.2 \\
\quad ANCOVA1 & 92.2 & 91.8 & 93.8 & 93.0 & 91.9 & 93.8 & 93.0 & 95.0 & 96.4 & 95.7 & 91.8 & 93.8 & 93.0 & 91.9 & 93.8 & 93.0 & 95.0 & 96.4 & 95.7 \\
\quad Overall-mean & 15.2 & 16.0 & 18.4 & 16.8 & 16.0 & 18.4 & 16.9 & 19.4 & 22.7 & 20.8 & 33.5 & 37.9 & 35.3 & 33.5 & 37.9 & 35.3 & 42.1 & 46.5 & 44.2 \\
\quad g-formula & 69.9 & 68.3 & 72.0 & 69.8 & 68.3 & 72.0 & 69.8 & 73.6 & 77.4 & 74.8 & 94.7 & 96.3 & 95.6 & 94.9 & 96.7 & 95.9 & 97.9 & 98.5 & 98.2 \\
\addlinespace
\multicolumn{20}{l}{$(j,d)=(4,1)$} \\
\quad Unadjusted & 0.7 & 0.2 & 0.6 & 1.0 & 0.2 & 0.7 & 1.0 & 0.7 & 1.1 & 3.1 & 0.2 & 0.6 & 1.0 & 0.2 & 0.7 & 1.0 & 0.7 & 1.1 & 3.1 \\
\quad ANCOVA1 & 92.3 & 92.0 & 93.8 & 93.1 & 92.0 & 93.8 & 93.1 & 95.2 & 96.5 & 95.5 & 92.0 & 93.8 & 93.1 & 92.0 & 93.8 & 93.1 & 95.2 & 96.5 & 95.5 \\
\quad Overall-mean & 14.8 & 15.5 & 17.9 & 16.5 & 15.5 & 18.0 & 16.5 & 18.9 & 22.4 & 20.3 & 33.1 & 37.6 & 34.8 & 33.1 & 37.7 & 34.8 & 41.6 & 46.2 & 43.5 \\
\quad g-formula & 56.0 & 55.4 & 58.4 & 56.3 & 55.4 & 58.5 & 56.3 & 60.7 & 64.2 & 62.2 & 91.6 & 94.5 & 92.8 & 92.8 & 95.9 & 94.7 & 97.2 & 98.9 & 98.0 \\
\addlinespace
\multicolumn{20}{l}{$(j,d)=(3,2)$} \\
\quad Unadjusted & 6.5 & 5.3 & 6.7 & 9.0 & 5.5 & 7.1 & 9.5 & 8.9 & 12.8 & 20.2 & 5.3 & 6.7 & 9.0 & 5.5 & 7.1 & 9.5 & 8.9 & 12.8 & 20.2 \\
\quad ANCOVA1 & 91.0 & 91.0 & 92.8 & 92.3 & 91.1 & 93.0 & 92.5 & 93.3 & 95.2 & 94.8 & 91.0 & 92.8 & 92.3 & 91.1 & 93.0 & 92.5 & 93.3 & 95.2 & 94.8 \\
\quad Overall-mean & 10.2 & 9.8 & 11.8 & 10.9 & 10.1 & 12.0 & 11.0 & 13.2 & 15.7 & 14.4 & 26.9 & 30.8 & 28.8 & 27.1 & 31.1 & 28.8 & 35.1 & 39.1 & 37.1 \\
\quad g-formula & 64.3 & 64.1 & 67.3 & 65.8 & 64.5 & 67.5 & 66.1 & 69.3 & 72.4 & 70.8 & 93.8 & 95.2 & 94.5 & 94.3 & 95.5 & 94.8 & 97.0 & 98.0 & 97.7 \\
\addlinespace
\multicolumn{20}{l}{$(j,d)=(4,2)$} \\
\quad Unadjusted & 6.5 & 5.2 & 6.7 & 9.0 & 5.4 & 7.1 & 9.4 & 8.8 & 12.6 & 20.1 & 5.2 & 6.7 & 9.0 & 5.4 & 7.1 & 9.4 & 8.8 & 12.6 & 20.1 \\
\quad ANCOVA1 & 90.8 & 90.9 & 92.7 & 92.2 & 91.0 & 92.8 & 92.3 & 93.3 & 95.2 & 94.7 & 90.9 & 92.7 & 92.2 & 91.0 & 92.8 & 92.3 & 93.3 & 95.2 & 94.7 \\
\quad Overall-mean & 10.0 & 9.7 & 11.6 & 10.7 & 9.8 & 11.7 & 10.8 & 13.0 & 15.4 & 14.3 & 26.5 & 30.2 & 28.2 & 26.8 & 30.5 & 28.5 & 34.6 & 38.6 & 36.6 \\
\quad g-formula & 50.7 & 50.0 & 53.5 & 51.8 & 50.2 & 53.9 & 52.0 & 55.4 & 59.2 & 57.0 & 90.5 & 93.8 & 92.6 & 93.0 & 96.0 & 94.5 & 97.5 & 98.9 & 98.1 \\
\addlinespace
\multicolumn{20}{l}{$(j,d)=(4,3)$} \\
\quad Unadjusted & 18.9 & 21.6 & 25.9 & 30.9 & 22.4 & 26.6 & 32.4 & 31.9 & 39.5 & 49.2 & 21.6 & 25.9 & 30.9 & 22.4 & 26.6 & 32.4 & 31.9 & 39.5 & 49.2 \\
\quad ANCOVA1 & 78.6 & 80.5 & 84.5 & 84.2 & 81.2 & 85.2 & 85.0 & 86.1 & 90.1 & 90.3 & 80.5 & 84.5 & 84.2 & 81.2 & 85.2 & 85.0 & 86.1 & 90.1 & 90.3 \\
\quad Overall-mean & 8.5 & 8.6 & 10.1 & 9.7 & 9.2 & 10.4 & 10.0 & 11.8 & 14.7 & 13.6 & 25.9 & 29.6 & 27.7 & 26.3 & 30.3 & 28.4 & 33.9 & 38.7 & 36.5 \\
\quad g-formula & 49.5 & 48.7 & 51.7 & 50.4 & 49.4 & 52.1 & 50.9 & 53.9 & 57.6 & 56.4 & 91.0 & 94.3 & 92.8 & 93.2 & 96.5 & 95.2 & 97.8 & 98.9 & 98.3 \\
\bottomrule
\end{tabular}}
\end{table}

\begin{table}[htbp]
\centering
\caption{Empirical coverage (\%) at the nominal 95\% level for Scenario C under the simple exchangeable working correlation structure, with 20\% expected missingness for each of $Y_{ijk}$ and $X_{ijk,3}$ under MAR. Results are based on $1{,}996$ of the $2{,}000$ replications with $I=32$ clusters and $50$ imputations per replication. Model-robust variances account for uncertainty in $\overline{\bfX}_{0j}$ and are uncorrected (NC) or adjusted using the Mancl--DeRouen (MD) or Fay--Graubard (FG) correction. S and U denote the smoothed and unsmoothed degrees of freedom, respectively, averaged across imputations. All intervals use the Barnard--Rubin small-sample adjustment (see Section~\ref{sec:supp_sim_mi} for more details).}\label{tab:mi_c_joint_simple_exch}
\setlength{\tabcolsep}{2pt}
\resizebox{\textwidth}{!}{%
\begin{tabular}{@{}l*{19}{c}@{}}
\toprule
 & \multicolumn{19}{c}{Coverage (\%)} \\
\cmidrule(lr){2-20}
 &  & \multicolumn{9}{c}{Fixed standardization mean} & \multicolumn{9}{c}{Model-robust} \\
\cmidrule(lr){3-11}\cmidrule(lr){12-20}
Method & Model-based & NC$_{I-2}$ & MD$_{I-2}$ & FG$_{I-2}$ & NC$_{\mathrm{S}}$ & MD$_{\mathrm{S}}$ & FG$_{\mathrm{S}}$ & NC$_{\mathrm{U}}$ & MD$_{\mathrm{U}}$ & FG$_{\mathrm{U}}$ & NC$_{I-2}$ & MD$_{I-2}$ & FG$_{I-2}$ & NC$_{\mathrm{S}}$ & MD$_{\mathrm{S}}$ & FG$_{\mathrm{S}}$ & NC$_{\mathrm{U}}$ & MD$_{\mathrm{U}}$ & FG$_{\mathrm{U}}$ \\
\midrule
\multicolumn{20}{l}{$(j,d)=(2,1)$} \\
\quad Unadjusted & 0.7 & 0.7 & 0.9 & 1.6 & 0.7 & 1.0 & 1.6 & 1.1 & 1.7 & 7.0 & 0.7 & 0.9 & 1.6 & 0.7 & 1.0 & 1.6 & 1.1 & 1.7 & 7.0 \\
\quad ANCOVA1 & 66.1 & 91.7 & 93.3 & 94.6 & 91.8 & 93.4 & 94.7 & 94.4 & 96.3 & 97.2 & 91.7 & 93.3 & 94.6 & 91.8 & 93.4 & 94.7 & 94.4 & 96.3 & 97.2 \\
\quad Overall-mean & 8.1 & 19.4 & 22.9 & 20.5 & 19.8 & 23.2 & 20.8 & 25.1 & 29.8 & 26.4 & 36.5 & 41.6 & 38.5 & 37.1 & 42.1 & 39.1 & 46.9 & 51.5 & 49.0 \\
\quad g-formula & 58.7 & 77.2 & 79.9 & 77.9 & 77.5 & 80.5 & 78.3 & 81.7 & 84.9 & 83.4 & 94.3 & 95.7 & 95.2 & 94.7 & 95.9 & 95.3 & 96.9 & 97.6 & 97.2 \\
\addlinespace
\multicolumn{20}{l}{$(j,d)=(3,1)$} \\
\quad Unadjusted & 0.6 & 0.7 & 0.9 & 1.5 & 0.7 & 1.0 & 1.6 & 1.1 & 1.6 & 6.9 & 0.7 & 0.9 & 1.5 & 0.7 & 1.0 & 1.6 & 1.1 & 1.6 & 6.9 \\
\quad ANCOVA1 & 66.6 & 91.8 & 93.4 & 94.8 & 91.9 & 93.5 & 94.8 & 94.5 & 96.4 & 97.2 & 91.8 & 93.4 & 94.8 & 91.9 & 93.5 & 94.8 & 94.5 & 96.4 & 97.2 \\
\quad Overall-mean & 8.0 & 19.0 & 22.5 & 20.4 & 19.3 & 22.8 & 20.5 & 25.0 & 29.4 & 25.8 & 35.8 & 41.2 & 38.2 & 36.4 & 41.7 & 38.6 & 46.2 & 51.2 & 48.6 \\
\quad g-formula & 54.5 & 72.0 & 75.1 & 72.9 & 72.1 & 75.5 & 73.3 & 76.9 & 80.7 & 78.6 & 94.6 & 96.3 & 95.4 & 95.4 & 97.0 & 96.2 & 97.9 & 98.5 & 98.0 \\
\addlinespace
\multicolumn{20}{l}{$(j,d)=(4,1)$} \\
\quad Unadjusted & 0.6 & 0.7 & 0.9 & 1.5 & 0.7 & 0.9 & 1.6 & 1.0 & 1.6 & 6.8 & 0.7 & 0.9 & 1.5 & 0.7 & 0.9 & 1.6 & 1.0 & 1.6 & 6.8 \\
\quad ANCOVA1 & 66.8 & 91.8 & 93.4 & 94.8 & 92.1 & 93.7 & 94.9 & 94.7 & 96.4 & 97.2 & 91.8 & 93.4 & 94.8 & 92.1 & 93.7 & 94.9 & 94.7 & 96.4 & 97.2 \\
\quad Overall-mean & 7.7 & 18.7 & 22.1 & 19.8 & 19.0 & 22.5 & 20.2 & 24.6 & 28.9 & 25.7 & 35.4 & 40.8 & 37.6 & 35.7 & 41.1 & 38.1 & 45.5 & 50.8 & 48.3 \\
\quad g-formula & 42.0 & 58.8 & 61.7 & 59.7 & 59.1 & 62.1 & 60.1 & 64.5 & 68.3 & 66.5 & 91.8 & 94.5 & 93.1 & 94.5 & 97.0 & 95.7 & 97.6 & 98.8 & 98.2 \\
\addlinespace
\multicolumn{20}{l}{$(j,d)=(3,2)$} \\
\quad Unadjusted & 5.5 & 5.8 & 7.2 & 11.2 & 6.0 & 7.7 & 11.7 & 9.6 & 13.3 & 28.4 & 5.8 & 7.2 & 11.2 & 6.0 & 7.7 & 11.7 & 9.6 & 13.3 & 28.4 \\
\quad ANCOVA1 & 65.3 & 92.2 & 94.1 & 95.4 & 92.5 & 94.2 & 95.6 & 94.8 & 95.8 & 98.0 & 92.2 & 94.1 & 95.4 & 92.5 & 94.2 & 95.6 & 94.8 & 95.8 & 98.0 \\
\quad Overall-mean & 6.0 & 12.7 & 15.0 & 14.3 & 12.8 & 15.5 & 14.5 & 17.3 & 21.2 & 19.8 & 29.9 & 33.9 & 32.3 & 30.4 & 34.4 & 32.8 & 38.2 & 43.6 & 41.3 \\
\quad g-formula & 51.9 & 68.3 & 71.4 & 69.8 & 68.8 & 72.1 & 70.4 & 73.5 & 76.7 & 76.6 & 94.1 & 95.6 & 94.8 & 94.7 & 96.3 & 95.7 & 97.6 & 98.3 & 97.9 \\
\addlinespace
\multicolumn{20}{l}{$(j,d)=(4,2)$} \\
\quad Unadjusted & 5.5 & 5.6 & 7.1 & 11.1 & 5.9 & 7.6 & 11.6 & 9.6 & 13.1 & 28.1 & 5.6 & 7.1 & 11.1 & 5.9 & 7.6 & 11.6 & 9.6 & 13.1 & 28.1 \\
\quad ANCOVA1 & 65.1 & 92.1 & 94.0 & 95.4 & 92.3 & 94.2 & 95.6 & 94.8 & 95.8 & 97.9 & 92.1 & 94.0 & 95.4 & 92.3 & 94.2 & 95.6 & 94.8 & 95.8 & 97.9 \\
\quad Overall-mean & 5.7 & 12.7 & 14.8 & 14.1 & 12.7 & 15.2 & 14.3 & 17.0 & 20.9 & 19.5 & 29.6 & 33.5 & 31.6 & 30.1 & 34.1 & 32.4 & 37.7 & 43.4 & 41.0 \\
\quad g-formula & 40.5 & 54.1 & 57.4 & 55.7 & 54.8 & 57.8 & 56.2 & 60.3 & 63.3 & 62.9 & 90.7 & 94.0 & 92.6 & 94.3 & 96.9 & 95.7 & 97.6 & 98.8 & 98.0 \\
\addlinespace
\multicolumn{20}{l}{$(j,d)=(4,3)$} \\
\quad Unadjusted & 16.3 & 21.1 & 26.0 & 34.2 & 22.0 & 26.9 & 35.4 & 31.8 & 39.1 & 56.2 & 21.1 & 26.0 & 34.2 & 22.0 & 26.9 & 35.4 & 31.8 & 39.1 & 56.2 \\
\quad ANCOVA1 & 51.0 & 84.7 & 87.5 & 91.8 & 85.2 & 88.0 & 92.4 & 90.9 & 92.7 & 96.7 & 84.7 & 87.5 & 91.8 & 85.2 & 88.0 & 92.4 & 90.9 & 92.7 & 96.7 \\
\quad Overall-mean & 4.8 & 11.7 & 14.4 & 14.5 & 12.1 & 15.4 & 15.4 & 17.0 & 21.4 & 21.2 & 30.0 & 33.2 & 32.7 & 30.8 & 34.1 & 33.4 & 38.2 & 43.4 & 42.5 \\
\quad g-formula & 38.8 & 52.4 & 55.6 & 55.7 & 53.2 & 56.6 & 56.5 & 59.2 & 63.1 & 63.3 & 91.0 & 94.4 & 92.9 & 94.6 & 96.9 & 95.9 & 97.7 & 99.0 & 98.2 \\
\bottomrule
\end{tabular}}
\end{table}

\begin{table}[htbp]
\centering
\caption{Empirical coverage (\%) at the nominal 95\% level for Scenario C under the nested exchangeable working correlation structure, with 20\% expected missingness for each of $Y_{ijk}$ and $X_{ijk,3}$ under MAR. Results are based on $1{,}996$ of the $2{,}000$ replications with $I=32$ clusters and $50$ imputations per replication. Model-robust variances account for uncertainty in $\overline{\bfX}_{0j}$ and are uncorrected (NC) or adjusted using the Mancl--DeRouen (MD) or Fay--Graubard (FG) correction. S and U denote the smoothed and unsmoothed degrees of freedom, respectively, averaged across imputations. All intervals use the Barnard--Rubin small-sample adjustment (see Section~\ref{sec:supp_sim_mi} for more details).}\label{tab:mi_c_joint_nested_exch}
\setlength{\tabcolsep}{2pt}
\resizebox{\textwidth}{!}{%
\begin{tabular}{@{}l*{19}{c}@{}}
\toprule
 & \multicolumn{19}{c}{Coverage (\%)} \\
\cmidrule(lr){2-20}
 &  & \multicolumn{9}{c}{Fixed standardization mean} & \multicolumn{9}{c}{Model-robust} \\
\cmidrule(lr){3-11}\cmidrule(lr){12-20}
Method & Model-based & NC$_{I-2}$ & MD$_{I-2}$ & FG$_{I-2}$ & NC$_{\mathrm{S}}$ & MD$_{\mathrm{S}}$ & FG$_{\mathrm{S}}$ & NC$_{\mathrm{U}}$ & MD$_{\mathrm{U}}$ & FG$_{\mathrm{U}}$ & NC$_{I-2}$ & MD$_{I-2}$ & FG$_{I-2}$ & NC$_{\mathrm{S}}$ & MD$_{\mathrm{S}}$ & FG$_{\mathrm{S}}$ & NC$_{\mathrm{U}}$ & MD$_{\mathrm{U}}$ & FG$_{\mathrm{U}}$ \\
\midrule
\multicolumn{20}{l}{$(j,d)=(2,1)$} \\
\quad Unadjusted & 1.2 & 0.5 & 0.7 & 1.0 & 0.5 & 0.8 & 1.1 & 1.0 & 1.4 & 3.6 & 0.5 & 0.7 & 1.0 & 0.5 & 0.8 & 1.1 & 1.0 & 1.4 & 3.6 \\
\quad ANCOVA1 & 92.1 & 91.8 & 93.6 & 92.8 & 91.8 & 93.6 & 92.8 & 95.0 & 96.5 & 95.6 & 91.8 & 93.6 & 92.8 & 91.8 & 93.6 & 92.8 & 95.0 & 96.5 & 95.6 \\
\quad Overall-mean & 17.1 & 17.1 & 19.6 & 18.2 & 17.1 & 19.6 & 18.2 & 21.7 & 24.8 & 22.8 & 35.7 & 39.6 & 37.1 & 35.7 & 39.6 & 37.1 & 44.2 & 48.9 & 46.2 \\
\quad g-formula & 75.9 & 75.1 & 77.4 & 75.9 & 75.1 & 77.4 & 75.9 & 78.6 & 81.4 & 80.0 & 95.1 & 95.6 & 95.3 & 95.2 & 95.7 & 95.3 & 96.8 & 97.7 & 97.1 \\
\addlinespace
\multicolumn{20}{l}{$(j,d)=(3,1)$} \\
\quad Unadjusted & 1.2 & 0.5 & 0.7 & 0.9 & 0.5 & 0.7 & 1.0 & 0.9 & 1.2 & 3.6 & 0.5 & 0.7 & 0.9 & 0.5 & 0.7 & 1.0 & 0.9 & 1.2 & 3.6 \\
\quad ANCOVA1 & 92.2 & 91.8 & 93.7 & 92.8 & 91.8 & 93.7 & 92.8 & 95.1 & 96.6 & 95.7 & 91.8 & 93.7 & 92.8 & 91.8 & 93.7 & 92.8 & 95.1 & 96.6 & 95.7 \\
\quad Overall-mean & 16.7 & 16.7 & 19.5 & 17.7 & 16.8 & 19.5 & 17.8 & 21.0 & 24.5 & 22.5 & 35.1 & 39.2 & 36.8 & 35.1 & 39.2 & 36.8 & 43.7 & 48.3 & 45.7 \\
\quad g-formula & 70.6 & 70.2 & 73.1 & 71.4 & 70.3 & 73.1 & 71.5 & 75.2 & 77.9 & 76.2 & 94.6 & 96.4 & 95.5 & 94.8 & 96.6 & 95.7 & 97.8 & 98.5 & 98.0 \\
\addlinespace
\multicolumn{20}{l}{$(j,d)=(4,1)$} \\
\quad Unadjusted & 1.2 & 0.5 & 0.7 & 0.9 & 0.5 & 0.7 & 0.9 & 0.9 & 1.2 & 3.6 & 0.5 & 0.7 & 0.9 & 0.5 & 0.7 & 0.9 & 0.9 & 1.2 & 3.6 \\
\quad ANCOVA1 & 92.1 & 91.9 & 93.9 & 93.0 & 91.9 & 93.9 & 93.0 & 95.2 & 96.6 & 95.8 & 91.9 & 93.9 & 93.0 & 91.9 & 93.9 & 93.0 & 95.2 & 96.6 & 95.8 \\
\quad Overall-mean & 16.1 & 16.4 & 19.2 & 17.1 & 16.4 & 19.3 & 17.2 & 20.7 & 24.0 & 22.1 & 34.6 & 38.8 & 36.2 & 34.7 & 38.8 & 36.2 & 43.2 & 47.9 & 45.2 \\
\quad g-formula & 57.8 & 56.8 & 60.1 & 57.7 & 56.9 & 60.1 & 57.8 & 62.5 & 65.4 & 63.6 & 92.0 & 94.6 & 93.2 & 93.3 & 96.1 & 94.9 & 97.4 & 98.9 & 98.2 \\
\addlinespace
\multicolumn{20}{l}{$(j,d)=(3,2)$} \\
\quad Unadjusted & 6.8 & 5.5 & 7.1 & 8.9 & 5.8 & 7.4 & 9.4 & 8.9 & 13.2 & 20.3 & 5.5 & 7.1 & 8.9 & 5.8 & 7.4 & 9.4 & 8.9 & 13.2 & 20.3 \\
\quad ANCOVA1 & 91.3 & 91.2 & 93.0 & 92.7 & 91.4 & 93.1 & 92.8 & 93.8 & 95.8 & 95.4 & 91.2 & 93.0 & 92.7 & 91.4 & 93.1 & 92.8 & 93.8 & 95.8 & 95.4 \\
\quad Overall-mean & 10.9 & 10.6 & 12.6 & 11.8 & 10.7 & 12.7 & 12.0 & 14.4 & 16.6 & 15.4 & 27.6 & 31.6 & 29.6 & 27.9 & 31.8 & 29.9 & 35.9 & 40.8 & 38.7 \\
\quad g-formula & 65.5 & 65.1 & 68.3 & 66.7 & 65.4 & 68.6 & 67.0 & 71.0 & 73.6 & 72.6 & 94.1 & 95.3 & 94.8 & 94.5 & 95.5 & 95.0 & 97.2 & 98.4 & 97.9 \\
\addlinespace
\multicolumn{20}{l}{$(j,d)=(4,2)$} \\
\quad Unadjusted & 6.8 & 5.5 & 7.1 & 8.9 & 5.8 & 7.3 & 9.3 & 8.9 & 13.1 & 20.2 & 5.5 & 7.1 & 8.9 & 5.8 & 7.3 & 9.3 & 8.9 & 13.1 & 20.2 \\
\quad ANCOVA1 & 91.0 & 91.0 & 93.0 & 92.6 & 91.3 & 93.0 & 92.7 & 93.6 & 95.6 & 95.2 & 91.0 & 93.0 & 92.6 & 91.3 & 93.0 & 92.7 & 93.6 & 95.6 & 95.2 \\
\quad Overall-mean & 10.8 & 10.3 & 12.3 & 11.2 & 10.5 & 12.5 & 11.6 & 14.1 & 16.4 & 15.3 & 27.3 & 31.1 & 28.9 & 27.5 & 31.5 & 29.3 & 35.5 & 40.2 & 38.0 \\
\quad g-formula & 52.0 & 51.6 & 54.5 & 53.6 & 51.9 & 54.9 & 54.0 & 56.8 & 59.9 & 58.3 & 90.4 & 93.8 & 92.7 & 92.9 & 95.9 & 94.5 & 97.5 & 98.8 & 98.3 \\
\addlinespace
\multicolumn{20}{l}{$(j,d)=(4,3)$} \\
\quad Unadjusted & 19.3 & 22.1 & 26.5 & 31.1 & 22.6 & 27.3 & 32.4 & 33.2 & 40.3 & 49.6 & 22.1 & 26.5 & 31.1 & 22.6 & 27.3 & 32.4 & 33.2 & 40.3 & 49.6 \\
\quad ANCOVA1 & 79.3 & 81.1 & 84.1 & 84.1 & 81.6 & 84.9 & 84.8 & 86.3 & 90.1 & 90.2 & 81.1 & 84.1 & 84.1 & 81.6 & 84.9 & 84.8 & 86.3 & 90.1 & 90.2 \\
\quad Overall-mean & 9.2 & 9.3 & 10.9 & 10.2 & 9.6 & 11.1 & 10.6 & 13.0 & 15.6 & 14.6 & 26.3 & 30.5 & 28.7 & 26.9 & 31.4 & 29.6 & 35.5 & 39.9 & 37.9 \\
\quad g-formula & 49.9 & 49.6 & 52.7 & 51.6 & 50.3 & 53.4 & 52.2 & 55.8 & 59.2 & 57.7 & 90.9 & 94.2 & 92.7 & 93.2 & 96.4 & 95.1 & 97.7 & 98.8 & 98.2 \\
\bottomrule
\end{tabular}}
\end{table}

\clearpage
\singlespacing
\bibliographystyle{plainnat} 
\bibliography{reference}